\documentclass[prx,twocolumn,reprint,superscriptaddress,floatfix]{revtex4-2}

\usepackage{xcolor}
\usepackage{amssymb}
\usepackage{amsmath}
\usepackage{graphicx}
\graphicspath{{./}{../}}
\usepackage{gensymb}
\usepackage{siunitx}

\usepackage[colorlinks=true,citecolor=blue,linkcolor=blue,urlcolor=blue]{hyperref}

\begin{document}

\title{Few-photon scattering with time-modulated emitters in structured waveguides}

\author{Joan Agust\'i}
\email{joan.agusti@csic.es}
\affiliation{Quantum Advanced Research Center (QuARC), CSIC, Calle Serrano 113b, 28006 Madrid, Spain}
\affiliation{Institute of Fundamental Physics (IFF), CSIC, Calle Serrano 113b, 28006 Madrid, Spain}

\author{Tom\'as Levy-Yeyati}
\affiliation{Quantum Advanced Research Center (QuARC), CSIC, Calle Serrano 113b, 28006 Madrid, Spain}
\affiliation{Institute of Fundamental Physics (IFF), CSIC, Calle Serrano 113b, 28006 Madrid, Spain}

\author{Victor Rueskov Christiansen}
\affiliation{Center for Hybrid Quantum Networks (Hy-Q), Niels Bohr Institute, University of Copenhagen, Jagtvej 55A, DK-2200 Copenhagen, Denmark}

\author{Tom\'as Ramos}
\affiliation{Quantum Advanced Research Center (QuARC), CSIC, Calle Serrano 113b, 28006 Madrid, Spain}
\affiliation{Institute of Fundamental Physics (IFF), CSIC, Calle Serrano 113b, 28006 Madrid, Spain}

\author{\'Alvaro G\'omez-Le\'on}
\affiliation{Quantum Advanced Research Center (QuARC), CSIC, Calle Serrano 113b, 28006 Madrid, Spain}
\affiliation{Institute of Fundamental Physics (IFF), CSIC, Calle Serrano 113b, 28006 Madrid, Spain}

\author{Alejandro Gonz\'alez-Tudela}
\email{a.gonzalez.tudela@csic.es}
\affiliation{Quantum Advanced Research Center (QuARC), CSIC, Calle Serrano 113b, 28006 Madrid, Spain}
\affiliation{Institute of Fundamental Physics (IFF), CSIC, Calle Serrano 113b, 28006 Madrid, Spain}

\date{\today}

\begin{abstract}
Photon scattering from quantum emitters in structured waveguides, i.e., waveguides with a non-trivial energy dispersion, is a powerful way to generate non-classical states of light, although energy conservation constrains the photonic correlations that can be obtained. Periodically modulating a system parameter in time provides a controllable way of overcoming these restrictions, since it enables the emitter to interact simultaneously with different parts of the photonic spectrum. However, understanding which photonic states become accessible requires a theory that accounts for the interplay between the time modulation and the structured photonic spectrum. Here, we develop such a theory: an exact single- and two-photon scattering framework for modulated emitters, valid for any number of emitters, momentum-dependent coupling, and waveguide dispersion. As an illustration, we apply it to a coupled-cavity array with nearest-neighbor hopping and unveil several phenomena emerging from this interplay. At the single-photon level, we show that time modulation gives access to bound states both in and out of the continuum that are inaccessible in static settings, and provides a knob to tune the reflectivity and directionality of the scattering. At the two-photon level, we find that the finite bandwidth of the waveguide opens a window of modulation frequencies in which photon pairs are frequency converted while single photons cannot be. Finally, we show how to combine these phenomena to engineer reconfigurable single-photon frequency multiplexers and deterministic passive controlled-phase gates, relaxing the hardware requirements of existing proposals. Our work provides the basis to understand and exploit time modulation in structured waveguide QED for engineering quantum states of light.
\end{abstract}

\maketitle

\section{Introduction}\label{Sec:Introduction}

Interactions between individual photons are a central resource for photonic quantum technologies~\cite{kimble2008quantum,obrien2007optical}. Waveguide quantum electrodynamics (wQED), i.e., quantum emitters coupled to one-dimensional propagating photons, provides a natural setting for engineering such interactions~\cite{sheremet2023waveguide,chang2018colloquium,gonzalez2024light}, because the photonic confinement enhances the light-matter coupling and the emitter saturation makes its response non-linear, i.e., different for single and many photons~\cite{lejeannic2022dynamical,hansen2024non}. Although such setups have already been used to propose and demonstrate deterministic photonic gates~\cite{chang2007single,ralph2015photon,tiecke2014nanophotonic,hacker2016photon,schrinski2021passive,levy2025passive,pettersson2026gate,nielsen2026photon} and non-classical states of light~\cite{hoi2012generation,lindner2009proposal,gonzalez2017efficient,prasad2020correlating,uppu2020scalable,ferreira2024deterministic}, in static settings energy conservation limits what these setups can achieve. For example, in a scattering configuration, energy conservation fixes the total energy of the photons scattered off the emitters and, at the same time, effective photon-photon interactions are enhanced only around the natural resonance of the emitters.

Periodically modulating in time certain physical parameters, such as the emitters' transition frequency, provides a controllable way of lifting these limitations. Under such a modulation, the emitters can exchange energy with the waveguide photons in multiples of the modulation frequency, giving rise to a set of frequency channels usually called sidebands~\cite{silveri2017quantum}. In waveguides with a linear energy dispersion, which feature a flat spectral density for which the Markov approximation is exact, the modulation just redistributes photons coherently among the different sidebands. However, many wQED implementations~\cite{scigliuzzo2022controlling,kim2021quantum,sundaresan2019interacting,liu2017quantum,ferreira2021collapse,zhang2023superconducting,mirhosseini2018superconducting,goban2014atom,arcari2014near,hood2016atom,run2026intra,krinner2018spontaneous,stewart2020dynamics,kim2025super} are structured, that is, their spectral density has a finite bandwidth and a non-trivial frequency dependence. As a consequence, the emitters can interact simultaneously with propagating sideband photons that fall inside the band, or outside the band, where the photons remain localized around the emitters, or even close to the band edges, where the Markov approximation is known to fail.

So far, time modulation and structured spectral densities have only been studied separately in few-photon scattering problems. For static settings, exact few-photon scattering matrices are known for both linear~\cite{shen2007strongly,shen2009switch,shi2011two,rephaeli2011few,shi2015multiphoton,vlasiuk2023two} and structured~\cite{zhou2008controllable,shi2009lehmann,longo2010few} dispersions. For time-modulated emitters, scattering has been studied at the single-photon~\cite{li2026single,lukin2020spectrally,redchenko2023tunable,huang2026collective} and few-photon~\cite{pletyukhov2017scattering,trivedi2020analytic,ilin2023frequency,vyatkin2023resonant} levels, but generally assuming flat spectral densities, whereas the works that combine time modulation with structured waveguides~\cite{kofman2001universal,calajo2017control,chen2025photon,liu2025floquet} address spontaneous emission and photon-mediated couplings rather than scattering. Thus, a scattering framework that treats the modulation exactly, retains the emitter saturation, and keeps the full frequency dependence of the environment is still missing.

Here, we develop such a framework and use it to discover non-trivial individual and collective phenomena emerging from the interplay between time modulation and structured waveguides. We also show how to harness the resulting control for applications. By combining the Floquet-Sambe representation~\cite{shirley1965solution,sambe1973steady} with the Lippmann-Schwinger equation, we derive single- and two-photon scattering matrices that are exact in the modulation amplitude and valid for any number of emitters, a momentum-dependent coupling, and photonic dispersion. The only approximation we perform is in neglecting the terms that do not conserve the number of excitations. As an illustration, we apply this framework to the scattering from one and two emitters locally coupled to a coupled-cavity array (CCA) waveguide with nearest-neighbor hopping. At the single-photon level, time modulation enables interference between sidebands with different effective decay rates, which yields Fano spectral features and gives access to otherwise inaccessible bound states in and out of the continuum~\cite{dicke1954coherence,guerin2016subradiance,asenjo2017exponential,kim2025super,albrecht2019subradiant,zanner2022coherent}. At the two-photon level, modulations that are fast compared to the effective decay rates rescale the linear and non-linear scattering responses, whereas slow modulations can suppress the non-linear response at a finite modulation amplitude with the emitter still efficiently reflecting photons. Moreover, there is a window of modulation frequencies in which the emitter converts the frequency of photon pairs but not of single photons, and in which two emitters steer the direction of the converted pairs. Finally, to illustrate the potential applications of this control, we show how combining fast modulations with non-local couplings~\cite{yang2026many,kannan2023demand,joshi2023resonance,kockum2021quantum} or with pairs of local emitters one can obtain effective chiral, multi-mode wQED scenarios~\cite{Vega2025topologicalmulti}, where the directionality of the light-matter couplings is controlled dynamically. Using this scenario, we propose both a reconfigurable single-photon frequency multiplexer and deterministic controlled-phase gates for co-~\cite{levy2025passive} and counter-propagating~\cite{schrinski2021passive,levy2026engineering} photons, which relax the waveguide hardware requirements of existing proposals.

The manuscript is organized as follows. In Sec.~\ref{Sec:FloquetScatteringStructured}, we introduce the model and the Floquet scattering formalism. In Secs.~\ref{Sec:SinglePhoton} and~\ref{Sec:TwoPhoton}, we study the single- and two-photon responses of locally coupled emitters, respectively. In Sec.~\ref{Sec:Implementations}, we show how to obtain an effective chiral, multi-mode wQED scenario using the sidebands that are resonant with the photonic band. Then, we use the resulting control to design the frequency multiplexer, which performs beam-splitter operations between the sideband frequencies of a single photon, and the deterministic controlled-phase gates for two photons. We conclude in Sec.~\ref{Sec:Outlook} by summarizing the results and pointing to future research directions. The appendices contain the derivations and the numerical benchmarks, and the codes that reproduce the figures are available in Ref.~\cite{agusti2026codes}.

\section{Floquet scattering in structured waveguides}
\label{Sec:FloquetScatteringStructured}
In this section, we first introduce in Sec.~\ref{sec:model_H} the structured wQED model that we use throughout the manuscript. Then, in Sec.~\ref{sec:model_floquet}, we map its time-dependent Hamiltonian into a time-independent one using the Floquet-Sambe representation~\cite{shirley1965solution,sambe1973steady}, and write the general form of the scattering matrix on which the following sections are built.

\begin{figure}[t]
    \centering
    \includegraphics[width=1\linewidth]{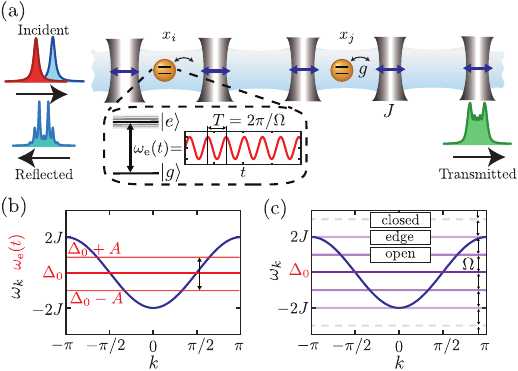}
	\caption{Periodically modulated emitters in a coupled-cavity array. (a) Two-level emitters at positions $x_j$ couple with strength $g$ to cavities with hopping $J$, and their transition frequency $\omega_{\rm e}(t)$ oscillates around $\Delta_0$ with period $T=2\pi/\Omega$ (inset). An incident photon is scattered into transmitted and reflected sidebands. (b) Photonic dispersion relation $\omega_k$ of the CCA (blue) and time-modulated emitters (red), which oscillate between $\Delta_0\pm A$. (c) In the modulation frame, the emitter couples to the waveguide at the sidebands $\Delta_0+m\Omega$ (purple), with weights $|\alpha_m|^2$. We label the sidebands inside the band as “open'', those at the band edge as “edge'', and those in the band gap as “closed''.}
    \label{Fig_1:Setup}
\end{figure}

\subsection{Model}\label{sec:model_H}

The wQED model that we consider to develop the framework is depicted in Fig.~\ref{Fig_1:Setup}(a): $N$ emitters with time-modulated transition frequencies coupled to a one-dimensional waveguide with a general energy dispersion $\omega_c+\omega_k$, where $\omega_c$ is an overall waveguide frequency that we take as the energy reference of the problem. In a frame rotating at $\omega_c$ and taking $\hbar=1$, the free waveguide Hamiltonian reads
\begin{equation}\label{Eq:Hwg_momentum}
    H_{\rm wg}=\int_{-\pi}^{\pi}\mathrm{d}k\,\omega_k\,a_k^\dagger a_k\,,
\end{equation}
with $[a_k, a_{k'}^\dagger]=\delta(k-k')$ and the momentum $k$ over the first Brillouin zone, given in units of the inverse lattice constant. For scattering purposes, it is convenient to separate the photons into right- and left-propagating ones, which we label as $\nu=R, L$, respectively, according to the sign of their group velocity $v_g(k)=\partial_k\omega_k$. At a given frequency $\omega$ inside the band, we denote the momentum of the mode propagating in direction $\nu$ as $k_\nu(\omega)$, obtained by inverting $\omega_k$, and the associated density of states as $\rho_\nu(\omega)=1/|v_g[k_\nu(\omega)]|$.

For the numerical results of Secs.~\ref{Sec:SinglePhoton}--\ref{Sec:Implementations}, we particularize the waveguide to the CCA depicted in Fig.~\ref{Fig_1:Setup}(a), with nearest-neighbor hopping $J$~\cite{scigliuzzo2022controlling,kim2021quantum,sundaresan2019interacting,liu2017quantum}. In that case, the energy dispersion reads $\omega_k=-2J\cos{(k)}$, shown in Fig.~\ref{Fig_1:Setup}(b), which features a single propagating band in the frequency window $\mathcal{B}=(-2J,2J)$. The group velocity of this waveguide reads $v_g(k)=2J\sin{(k)}$, so that the right- (left-)propagating photons are those with $k>0$ ($k<0$), and the associated density of states of the right- and left-propagating photons is
\begin{equation}\label{Eq:DOS_CCA}
    \rho_\nu(\omega)=\frac{\Theta(2J-|\omega|)}{\sqrt{4J^2-\omega^2}},
\end{equation}
\noindent where the Heaviside function $\Theta$ restricts propagation to the band. The density of states is thus minimal at the band center and diverges at the Van Hove singularities at the band edges $\omega=\pm2J$~\cite{van1953singularity}, where non-Markovian effects are strong and the emitters induce bound states outside the band~\cite{shi2016bound,calajo2016atom,gonzalez2017markovian}.

For the emitters, we use a minimal two-level description, with a common bare transition frequency $\omega_0$ and positions $x_1<\dots<x_N$. We assume that the transition frequency of each emitter is modulated in time, so that in the frame rotating at $\omega_c$ it reads $\omega_{{\rm e},j}(t)=\Delta_0+f_j(t)$, with $\Delta_0=\omega_0-\omega_c$ and a zero-mean periodic modulation $f_j(t)=f_j(t+T)$ of common period $T=2\pi/\Omega$, shown in the inset of Fig.~\ref{Fig_1:Setup}(a). Thus, the emitters' Hamiltonian reads
\begin{equation}\label{Eq:Qubits_TimeDependent_Hamiltonian}
    H_{\rm e}(t)=\sum_{j=1}^{N}\omega_{{\rm e},j}(t)\,\sigma_j^+\sigma_j^-,
\end{equation}
where $\sigma_j^+=|e_j\rangle\langle g_j|$ and $\sigma_j^-=|g_j\rangle\langle e_j|$, with $|g_j\rangle$ and $|e_j\rangle$ being the ground and excited states of emitter $j$. For most of the manuscript, we assume a single-tone modulation, $f_j(t)=A_j\sin{(\Omega t+\phi_j)}$, with amplitude $A_j$ and phase $\phi_j$, except in Secs.~\ref{Sec:Rails} and~\ref{Sec:coCZ}, where we use a two-tone modulation. With a single tone, the transition frequency of emitter $j$ oscillates between $\Delta_0-A_j$ and $\Delta_0+A_j$, as seen in Fig.~\ref{Fig_1:Setup}(b).

For the light-matter interaction Hamiltonian, we only consider the terms that conserve the number of excitations, an approximation whose validity we discuss at the end of this subsection, and thus it is given by
\begin{equation}\label{Eq:InteractionHamiltonian_Lab}
    H_{\rm int}=\sum_{j=1}^{N}\int_{-\pi}^{\pi}\mathrm{d}k\left(\mathcal{G}_j(k)\,\sigma_j^+a_k+\mathrm{h.c.}\right),
\end{equation}
where $\mathcal{G}_j(k)=g(k)e^{ikx_j}/\sqrt{2\pi}$ is the coupling of the $j$-th emitter to the waveguide mode with momentum $k$. For the standard local emitter-waveguide coupling, like the one depicted in Fig.~\ref{Fig_1:Setup}(a), $g(k)=g$. However, we keep $g(k)$ general to include directional couplings, which can be engineered in many platforms~\cite{ramos2016non,guimond2020unidirectional,gheeraert2020programmable,yang2026many,kannan2023demand,joshi2023resonance,lodahl2017chiral,almanakly2026driven,skirlo2014multimode,skirlo2015experimental,owens2022chiral,vega2023topological} and will become relevant in Sec.~\ref{Sec:Implementations}.

For some derivations, it is instructive to express the light-matter coupling as a function of frequency and propagation direction instead of momentum, which we do by defining $g_\nu(\omega)\equiv g[k_\nu(\omega)]$. With this definition, one can introduce a frequency- and direction-dependent rate
\begin{equation}\label{eq:Gamma_def}
\Gamma_\nu(\omega)\equiv2\pi\mathcal{J}_\nu(\omega)=\rho_\nu(\omega)|g_\nu(\omega)|^2,
\end{equation}
which is directly proportional to the directional spectral density $\mathcal{J}_\nu(\omega)$, and which coincides at $\omega=\Delta_0$ with the decay rate obtained from Fermi's golden rule or the Markov approximation. We denote by $\Gamma(\omega)\equiv\Gamma_R(\omega)+\Gamma_L(\omega)$ the total rate, and by $\Gamma_\nu\equiv\Gamma_\nu(\Delta_0)$ and $\Gamma\equiv\Gamma(\Delta_0)$ their Markov values. Thus, $\Gamma_R=\Gamma_L=\Gamma/2$ for a bidirectional coupling, whereas $\Gamma_R=\Gamma$ and $\Gamma_L=0$ for a chiral one~\footnote{Whenever $\Delta_0$ lies outside the band, where $\Gamma=0$, we use the band-center decay rate $\Gamma_0\equiv\Gamma(0)$ as the unit of frequency; for a bidirectional emitter in a CCA, $\Gamma_0=|g|^2/J$.}.

To see how the sideband processes emerge, it is instructive to remove the time dependence of Eq.~\eqref{Eq:Qubits_TimeDependent_Hamiltonian} with the transformation $U_{\rm mod}=\exp[i\sum_j\theta_j(t)\sigma_j^+\sigma_j^-]$, where $\theta_j(t)=\int_0^t\mathrm{d}\tau f_j(\tau)$. In this modulation frame, the emitters' Hamiltonian becomes static, $H_{\rm e}=\Delta_0\sum_j\sigma_j^+\sigma_j^-$, and the time dependence is transferred to the emitter operators, $\sigma_j^\pm\to\sigma_j^\pm e^{\pm i\theta_j(t)}$. Since $f_j(t)$ has zero mean, $\theta_j(t)$ is periodic and we can expand $e^{i\theta_j(t)}=\sum_m\alpha_{j,m}e^{im\Omega t}$~\cite{goldman2014periodically,eckardt2015frequency}, where the Fourier coefficient $\alpha_{j,m}=T^{-1}\int_0^T\mathrm{d}\tau\,e^{i\theta_j(\tau)-im\Omega\tau}$ is the amplitude with which emitter $j$ absorbs or emits at the $m$-th sideband, $\omega=\Delta_0+m\Omega$. The interaction of Eq.~\eqref{Eq:InteractionHamiltonian_Lab} then becomes
\begin{equation}\label{Eq:InteractionHamiltonian_RWA}
    H_{\rm int}(t)=\sum_{m}\sum_{j=1}^{N}\int_{-\pi}^{\pi}\mathrm{d}k\left(\mathcal{G}_{j,m}(k)\,\sigma_j^+a_k\,e^{im\Omega t}+\mathrm{h.c.}\right),
\end{equation}
with $\mathcal{G}_{j,m}(k)=\alpha_{j,m}\mathcal{G}_j(k)$. In the modulation frame, each emitter thus couples simultaneously to the waveguide at a ladder of sidebands with frequencies $\Delta_0+m\Omega$, each weighted by $\alpha_{j,m}$, as depicted in Fig.~\ref{Fig_1:Setup}(c). Because $|e^{i\theta_j(t)}|=1$, Parseval's identity for the Fourier series of $e^{i\theta_j(t)}$~\cite{silveri2017quantum} gives $\sum_l\alpha_{j,n-l}\alpha^*_{j,m-l}=\delta_{n,m}$, and in particular $\sum_m|\alpha_{j,m}|^2=1$, so that the modulation redistributes the coupling among the sidebands without changing its total weight. Unless stated otherwise, we use single-tone modulations where the Jacobi-Anger expansion gives the explicit form $\alpha_{j,m}=(-i)^mJ_m(\xi_j)e^{im\phi_j}$, up to an $m$-independent phase that drops out of the scattering, and where $J_m$ is the Bessel function of the first kind. In that situation, the modulation depth, defined as $\xi_j=A_j/\Omega$, determines how many sidebands are populated. Since $J_{-m}=(-1)^mJ_m$, a single-tone modulation couples the emitter with equal weight to the up-converted ($m>0$) and down-converted ($m<0$) sidebands, as in Fig.~\ref{Fig_1:Setup}(c). For several emitters, the collective response depends on the relative modulation phase through sums of products of the coefficients $\alpha_{j,m}$ of different emitters~\cite{ilin2023frequency}, as we discuss in Sec.~\ref{Sec:SinglePhoton_N2}.

In structured waveguides, the position of each sideband frequency with respect to the photonic band leads to very different behavior. When a sideband frequency lies deep inside the band, which we label as an open sideband, the emitters couple to propagating photons, which yields individual and collective decay rates. When a sideband frequency lies outside the band, which we label as a closed sideband, the emitters couple to photons localized around them, which yields Lamb shifts and coherent interactions between emitters. Finally, when a sideband frequency lies close to a band edge, the emitter response becomes strongly non-Markovian.

Summing up, the total Hamiltonian in the modulation frame reads
\begin{equation}\label{Eq:Hamiltonian_mod_frame}
    H(t)=H_{\rm wg}+\Delta_0\sum_j\sigma_j^+\sigma_j^-+H_{\rm int}(t),
\end{equation}
where the only remaining time dependence is in the factors $e^{im\Omega t}$ of $H_{\rm int}(t)$. Having understood at which frequencies the interaction Hamiltonian is resonant, we can now assess when it is justified to neglect the excitation non-conserving terms, $\sigma_j^+a_k^\dagger$ and $\sigma_j^-a_k$, in the initial interaction Hamiltonian of Eq.~\eqref{Eq:InteractionHamiltonian_Lab}. These terms can only become resonant through a red sideband of order $|m|\sim2\omega_0/\Omega$, whose weight $|\alpha_{j,m}|^2$ is negligible for moderate modulation depths, $\xi_j\ll|m|$. For example, for superconducting circuits ($\omega_0/2\pi\sim5$~GHz, $\Omega/2\pi\sim100$~MHz)~\cite{krantz2019quantum} this requires $|m|\sim10^2$, and for optical emitters ($\omega_0/2\pi\sim300$~THz, $\Omega/2\pi\sim1$~GHz)~\cite{lodahl2015interfacing} $|m|\sim10^5$. Besides, in certain platforms, such as matter-wave emitters~\cite{stewart2020dynamics,kim2025super} or balanced-coupling superconducting circuits~\cite{sank2025balanced}, the excitation-conserving interaction of Eq.~\eqref{Eq:InteractionHamiltonian_Lab} is exact by construction. For these reasons, from now on we work with the Hamiltonian of Eq.~\eqref{Eq:Hamiltonian_mod_frame}, for which the total number of excitations is conserved, so that the scattering problem can be solved in each excitation sector separately.

\subsection{Floquet scattering formalism}\label{sec:model_floquet}
Periodic modulation breaks the conservation of the photon energy, so that the standard static scattering construction of Refs.~\cite{shen2009switch,shen2007strongly,shi2011two,shi2015multiphoton} cannot be applied directly. We therefore use the Floquet-Sambe representation~\cite{shirley1965solution,sambe1973steady, grifoni1998driven}, which maps the time-periodic problem onto a time-independent one in the enlarged Hilbert space $\mathcal{H}_{\rm phys}\otimes\mathcal{H}_{\rm F}$. Here, $\mathcal{H}_{\rm phys}$ is the Hilbert space of the emitters and the waveguide, and $\mathcal{H}_{\rm F}$ is spanned by the states $|n\rangle_{\rm F}$, each associated with the $n$-th harmonic $e^{in\Omega t}$ and labeling what we call the $n$-th Floquet sector. As we show in Appendix~\ref{SecApp:Sambe}, the resulting Floquet Hamiltonian in this enlarged Hilbert space is
\begin{equation}\label{Eq:Floquet_Hamiltonian}
\begin{split}
    &H^{\rm F}=\left[\Delta_0\sum_j\sigma_j^+\sigma_j^-+
    \int_{-\pi}^{\pi}\mathrm{d}k\,\omega_ka_k^\dagger a_k\right]\otimes\mathbb{I}_{\rm F}\\
    &+\sum_n n\Omega\,\mathbb{I}_{\rm phys} \otimes |n\rangle_{\rm F}\langle n|\\
    &+\sum_{m,n}\sum_{j=1}^N\int_{-\pi}^{\pi}\mathrm{d}k\,
    \Big(\mathcal{G}_{j,m}(k)\sigma_j^+a_k\otimes|n+m\rangle_{\rm F}\langle n|+\text{h.c.}\Big),
\end{split}
\end{equation}
where the first term replicates the static system in each Floquet sector, the second term offsets the energy of sector $n$ by $n\Omega$, and the third term couples sectors separated by $m$, so that the modulation acts as a hopping along a synthetic Floquet lattice~\cite{gomez2013floquet}.

Since $H^{\rm F}$ is time independent, the Lippmann-Schwinger formalism applies with the role of the energy played by the quasi-energy $\varepsilon$, i.e., the eigenvalue of $H^{\rm F}$~\cite{taylor2012scattering,pletyukhov2017scattering,trivedi2020analytic}. As we derive in Appendix~\ref{SecApp:Scattering}, for an input in Floquet sector $n=0$ and an output in sector $n$, the scattering matrix reads
\begin{equation}\label{Eq:Scattering_Operator_n}
    \mathcal{S}^{(n)}(\varepsilon_i)=\delta_{n,0}-2\pi i\,\delta(\varepsilon_f-\varepsilon_i)\,T^{(n)}(\varepsilon_i),
\end{equation}
with the transition operator $T^{(n)}(\varepsilon_i)=\langle n|_{\rm F}[H^{\rm F}_{\rm int}+H^{\rm F}_{\rm int}G(\varepsilon_i)H^{\rm F}_{\rm int}]|0\rangle_{\rm F}$. Here, $H^{\rm F}_{\rm int}$ is the last term of Eq.~\eqref{Eq:Floquet_Hamiltonian} and $G(\varepsilon)=(\varepsilon-H^{\rm F}+i\eta)^{-1}$, with $\eta\rightarrow0^+$, is the retarded Green's function. With $\varepsilon_i=E_i$ and $\varepsilon_f=E_f+n\Omega$, where $E_i$ and $E_f$ are the total photon energies of the input and output states, the delta function imposes quasi-energy conservation, $E_i=E_f+n\Omega$, so that $n$ labels the number of modulation quanta $\Omega$ that the photons exchange with the modulation. An incident photon can therefore leave, both in transmission and in reflection, at any frequency shifted from its input frequency by a multiple of $\Omega$, which we also call a sideband. For a finite band, only open sidebands carry outgoing photons, whereas closed sidebands do not propagate but still enter the scattering through the Green's function. Choosing the input sector $n=0$ entails no loss of generality, because only relative changes of the Floquet index are physical.

\section{Floquet single-photon scattering}\label{Sec:SinglePhoton}
In this section, we first particularize the general scattering matrix of Eq.~\eqref{Eq:Scattering_Operator_n} to the single-photon case in Sec.~\ref{subsec:SinglePhoton}. Then, we use the resulting expression to show how the photonic band reshapes the response of one emitter in Sec.~\ref{Sec:SinglePhoton_N1} and of two emitters in Sec.~\ref{Sec:SinglePhoton_N2}.

\subsection{Single-photon scattering matrix}\label{subsec:SinglePhoton}
We consider as input a single photon of frequency $\omega$ propagating in direction $\nu\in\{R, L\}$. After the modulation field exchanges $n$ quanta with the initial photon, the outgoing photon has frequency $\omega'=\omega-n\Omega$ and direction $\nu'$. As we derive in Appendix~\ref{SecApp:SinglePhoton_Scattering}, the single-photon scattering matrix reads
\begin{equation}\label{Eq:Single_Scattering_n}
\begin{split}
    \mathcal{S}^{(n)}_{\nu'\nu}(\omega)=&\delta_{\nu'\nu}\delta_{n,0}
    -2\pi i\sqrt{\rho_{\nu'}(\omega-n\Omega)\rho_\nu(\omega)}\\
    &\times\hat{\boldsymbol{\mathcal{G}}}_{n,\nu'}^\dagger(\omega-n\Omega)
    \hat{\mathbf{G}}_1(\omega)
    \hat{\boldsymbol{\mathcal{G}}}_{\nu}(\omega)\,,
\end{split}
\end{equation}
which holds for arbitrary photon dispersion, emitter number, and directionality of the coupling. All the hatted objects act on the single-excitation emitter-Floquet space spanned by $|e_j;m\rangle\equiv\sigma_j^+|G;0\rangle\otimes|m\rangle_{\rm F}$, i.e., emitter $j$ excited in Floquet sector $m$, where $|G;0\rangle$ denotes all the emitters in their ground state and the waveguide in vacuum. The single-excitation Green's function in this space, $[\hat{\mathbf G}_{1,j'j}(\varepsilon)]_{m'm}=\langle e_{j'};m'|G(\varepsilon)|e_j;m\rangle$, which enters Eq.~\eqref{Eq:Single_Scattering_n} evaluated at the frequency of the incoming photon, $\varepsilon=\omega$, is $\hat{\mathbf{G}}_1(\varepsilon)=[\varepsilon-\hat{\mathbf{H}}_{\rm eff}(\varepsilon)]^{-1}$, with an effective Floquet Hamiltonian obtained by eliminating the waveguide photons,
\begin{equation}\label{Eq:Heff_main}
\begin{split}
    \langle e_j;m|\hat{\mathbf{H}}_{\rm eff}(\varepsilon)|e_l;v\rangle=&(\Delta_0+m\Omega)\,\delta_{jl}\delta_{mv}\\
    &+\sum_u\int_{-\pi}^{\pi}\mathrm{d}k\,\frac{\mathcal{G}_{j,m-u}(k)\,\mathcal{G}^*_{l,v-u}(k)}{\varepsilon-u\Omega-\omega_k+i\eta}\,.
\end{split}
\end{equation}
The first term contains the Floquet energies of the emitters. The second term is the Floquet self-energy $\hat{\mathbf{\Sigma}}(\varepsilon)$, which describes how emitter $j$ in sector $m$ emits a photon that propagates through the waveguide in an intermediate sector $u$, where the photon has frequency $\varepsilon-u\Omega$, until emitter $l$ reabsorbs it and ends in sector $v$. Thus, each intermediate sector $u$ probes the photonic spectrum at a different frequency, and the self-energy encodes all the effects of the structured waveguide: (i) its elements that are diagonal in both indices give the frequency shift and decay rate of each emitter, (ii) those between different emitters give their photon-mediated interactions and collective decay, and (iii) those between different Floquet sectors mix the sidebands. The input and output coupling vectors have components $[\hat{\boldsymbol{\mathcal G}}_\nu(\omega)]_{j,m}=\mathcal G_{j,m}[k_\nu(\omega)]$ and $[\hat{\boldsymbol{\mathcal G}}_{n,\nu'}(\omega')]_{j,m}=\mathcal G_{j,m-n}[k_{\nu'}(\omega')]$, respectively. Since $\mathcal{G}_{j,m}\propto\alpha_{j,m}$, the coefficients $\alpha_{j,m}$ and $\alpha^*_{j,m-n}$ are the amplitudes for emitter $j$ to enter and leave the $m$-th intermediate Floquet sector. For a right-moving photon, $\nu=R$, the transmission and reflection amplitudes into sideband $n$ are
\begin{align}\label{eq:tranRef}
 t^{(n)}(\omega)&=\mathcal{S}^{(n)}_{RR}(\omega)\,,\\
 r^{(n)}(\omega)&=\mathcal{S}^{(n)}_{LR}(\omega)\,,
\end{align}
with $|t^{(n)}|^2$ and $|r^{(n)}|^2$ being the probabilities that the photon leaves forward or backward with frequency $\omega-n\Omega$.

In the numerical calculations, we truncate the Floquet space to the sectors with $|m|\leq M$, i.e., to $N_{\rm F}=2M+1$ sectors, so that $\hat{\mathbf G}_1$ becomes an $(N N_{\rm F})\times(N N_{\rm F})$ matrix, and we increase $M$ until the results converge. In Appendix~\ref{SecApp:Numerics}, we cross-check these results against another method, the numerical solution of the time-dependent Schrödinger equation, which keeps the full dispersion and the explicit time dependence of the modulation.

\subsection{Single emitter}\label{Sec:SinglePhoton_N1}

\begin{figure}[t]
    \centering
    \includegraphics[width=\linewidth]{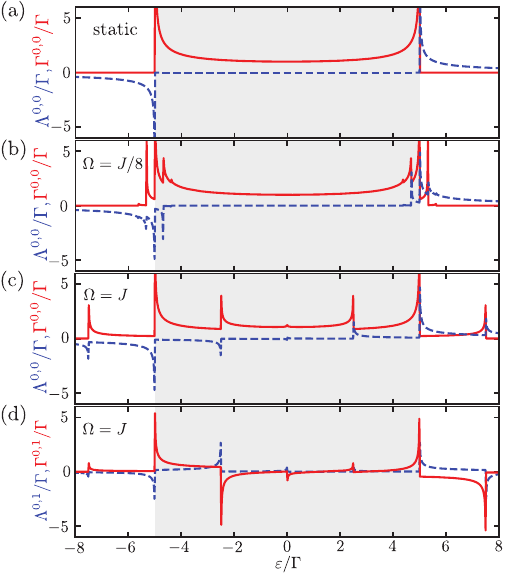}
	\caption{Self-energy of a single emitter coupled to a CCA as a function of the quasi-energy $\varepsilon$: dissipative (solid red) and dispersive (dashed blue) parts. (a) Static emitter, $\Gamma(\varepsilon)$ and $\Lambda(\varepsilon)$. (b), (c) Elastic element, $\Gamma^{0,0}(\varepsilon)$ and $\Lambda^{0,0}(\varepsilon)$, for $\Omega=J/8$ and $\Omega=J$, respectively. (d) Off-diagonal element, $\Gamma^{0,+1}(\varepsilon)$ and $\Lambda^{0,+1}(\varepsilon)$, for $\Omega=J$, plotted without the phase $-i$ of $\alpha_{+1}$. Parameters: single-tone modulation with $\xi=1$, $J=2.5\Gamma$, and Floquet truncation $M=4$.}\label{Fig2:Self_Energy_N1}
\end{figure}
In this section, we first analyze the interplay between the Floquet sidebands and the finite bandwidth for a single emitter placed at $x_1=0$. As shown in the previous subsection, the single-photon scattering response is ultimately governed by the Floquet self-energy operator $\hat{\mathbf{\Sigma}}$, defined by the second term of Eq.~\eqref{Eq:Heff_main}. For a single emitter, this operator has elements $\Sigma^{m,v}(\varepsilon)\equiv\langle e_1;v|\hat{\mathbf{\Sigma}}(\varepsilon)|e_1;m\rangle$, i.e., the amplitudes for the emitter to go from Floquet sector $m$ to sector $v$, which read
\begin{equation}\label{Eq:Self_energy_N1}
    \Sigma^{m,v}(\varepsilon)=\sum_u\alpha^*_{m-u}\alpha_{v-u}\Sigma(\varepsilon-u\Omega)\,.
\end{equation}
This expression shows that the Floquet self-energy is a coherent superposition of copies of the self-energy of the static emitter, $\Sigma(\varepsilon)=\int_{\mathcal B}\mathrm{d}\omega\,\sum_\nu\mathcal J_\nu(\omega)/(\varepsilon-\omega+i\eta)\equiv\Lambda(\varepsilon)-i\Gamma(\varepsilon)/2$, each shifted by a multiple of the modulation frequency. Here, $\Lambda(\varepsilon)$ is the Lamb shift and $\Gamma(\varepsilon)$ the decay rate of Eq.~\eqref{eq:Gamma_def}, and we denote by $\Lambda^{m,v}$ and $\Gamma^{m,v}$ the corresponding contributions to $\Sigma^{m,v}$, obtained by replacing $\Sigma$ by $\Lambda$ and by $\Gamma$ in Eq.~\eqref{Eq:Self_energy_N1}, respectively. Since $\Sigma^{m+u,v+u}(\varepsilon)=\Sigma^{m,v}(\varepsilon-u\Omega)$, the complete matrix follows from its row $m=0$.

In Fig.~\ref{Fig2:Self_Energy_N1}, we analyze the quasi-energy dependence of the dissipative (solid red) and dispersive (dashed blue) parts of several self-energy elements for different modulation configurations. For reference, we plot in Fig.~\ref{Fig2:Self_Energy_N1}(a) the static situation corresponding to $A=\xi=0$, which matches the expected CCA result~\cite{gonzalez2017markovian}, that is, the self-energy is purely dissipative [dispersive] inside [outside] the band and diverges at the band edges $\varepsilon=\pm 2J$. Figures~\ref{Fig2:Self_Energy_N1}(b) and~\ref{Fig2:Self_Energy_N1}(c) show the same two parts of the elastic element $\Sigma^{0,0}$, in which the photon keeps its incident frequency, fixing $\xi=1$ but choosing $\Omega=J/8$ and $\Omega=J$, respectively. According to Eq.~\eqref{Eq:Self_energy_N1}, the modulation replaces $\Sigma$ by the weighted average $\Sigma^{0,0}(\varepsilon)=\sum_u|\alpha_{u}|^2\Sigma(\varepsilon-u\Omega)$, so that each band edge reappears at $\varepsilon=\pm2J+u\Omega$ with weight $|\alpha_{u}|^2$. For the slow modulation of Fig.~\ref{Fig2:Self_Energy_N1}(b), all the relevant sidebands are open and far from the band edges, and the self-energy barely differs from the static one. For $\Omega=J$ in Fig.~\ref{Fig2:Self_Energy_N1}(c), the shifted band edges fall at $\pm J$, inside the band, and at $\pm3J$, outside it. Then, $\Gamma^{0,0}$ remains finite beyond the static band, mainly up to $|\varepsilon|=2J+\Omega$, because the emitter can still decay through an open sideband. Furthermore, $\Lambda^{0,0}$ becomes finite inside the band, because the closed sidebands still shift the emitter energy, except at the band center where the shifts of the sidebands $u$ and $-u$ cancel by symmetry. Note that the shifted band edges of the first sidebands move toward the band center as $\Omega$ increases and reach it at $\Omega=2J$, where the self-energy diverges at the emitter resonance; this will be the origin of the Fano spectral features in scattering that we discuss below. Finally, Fig.~\ref{Fig2:Self_Energy_N1}(d) shows $\Gamma^{0,+1}$ and $\Lambda^{0,+1}$ for $\Omega=J$, plotted without the constant phase $-i$ of $\alpha_{+1}$ so that both are real. This off-diagonal element couples the elastic sector to its neighbor $m=1$; we do not show $\Sigma^{0,-1}$ because, for a band that is symmetric about its center, a single-tone modulation gives $\Sigma^{0,-1}(\varepsilon)=[\Sigma^{0,+1}(-\varepsilon)]^*$. Since $\sum_u\alpha^*_{m-u}\alpha_{v-u}=\delta_{m,v}$, the contributions of the different sidebands to an off-diagonal element cancel whenever all the sidebands probe the same $\Sigma$, and at lowest order in the modulation depth $\Sigma^{0,\pm1}(\varepsilon)\simeq\alpha^*_0\alpha_{\pm1}[\Sigma(\varepsilon)-\Sigma(\varepsilon\mp\Omega)]$. Different sectors therefore couple only through the frequency dependence of the waveguide, most strongly near the shifted band edges, where $\Sigma$ varies the most. This coupling survives for closed sidebands, which cannot emit a photon but still contribute to the dispersive part $\Lambda^{0,+1}$; the same dispersive contribution of the closed sidebands mediates the interactions between emitters that we exploit in Secs.~\ref{Sec:SinglePhoton_N2} and~\ref{Sec:Implementations}.

In the Markovian regime, that is, when every sideband with appreciable weight is open, far from the band edges, the emitter experiences approximately the same density of states and the Floquet self-energy of Eq.~\eqref{Eq:Self_energy_N1} can be approximated by $\Sigma^{m,v}(\varepsilon)\approx-i\frac{\Gamma}{2}\delta_{m,v}$, where we absorb the static Lamb shift into $\Delta_0$. Inserting this expression in Eq.~\eqref{Eq:Single_Scattering_n}, we can obtain the Markovian transmission and reflection amplitudes defined in Eq.~\eqref{eq:tranRef}. In that scenario, and assuming that we are in the sideband-resolved regime, $\Omega\gg\Gamma$, a photon with frequency close to $\Delta_0+m\Omega$ excites only the resonant sideband $m$, and the reflection amplitude of a bidirectional emitter becomes
\begin{equation}\label{Eq:r_SR}
    r^{(n)}(\omega)\simeq-\frac{i(\Gamma/2)\,\alpha^*_{m-n}\alpha_m}{\omega-(\Delta_0+m\Omega)+i\Gamma/2},
\end{equation}
with the transmission amplitude $t^{(n)}=\delta_{n,0}+r^{(n)}$. Each output sideband thus inherits the Lorentzian profile of the static emitter, of width $\Gamma$, weighted by $\alpha^*_{m-n}\alpha_m$. In particular, for a single-tone modulation, a bidirectional emitter reflects a resonant photon, $\omega=\Delta_0$, elastically with probability $J_0^4(\xi)$ and converts it into sideband $n\neq0$ with probability $J_0^2(\xi)J_n^2(\xi)$ in each direction.

\begin{figure}[t]
	\centering
	\includegraphics[width=\linewidth]{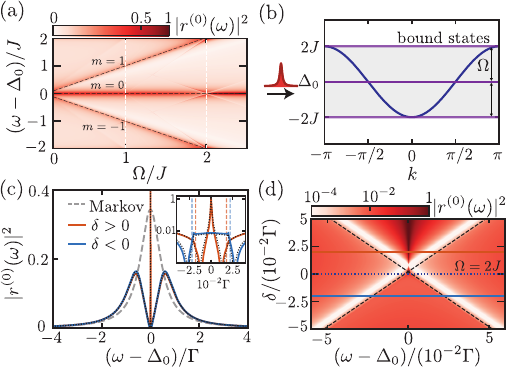}
	\caption{Single-photon scattering from one modulated emitter in a bidirectional CCA. (a) Elastic reflection probability $|r^{(0)}(\omega)|^2$ as a function of the incident frequency and $\Omega/J$, with the Markovian resonances $m=0,\pm1$ (black dashed) and $\Omega=J,2J$ (white dashed). (b) Incident single-photon pulse resonant with $\Delta_0$, whose first sidebands lie at the band edges for $\Omega=2J$. (c) Elastic reflection probability for $\Omega=2J+\delta$, $\delta=\pm0.02\Gamma$ (orange and blue), compared with the Markovian result of Eq.~\eqref{Eq:r_SR} (gray dashed), and in the three-sector model of Eq.~\eqref{App_Eq:Fano_three_sector} (black dotted). The inset zooms on the band center, with the sideband bound states (vertical dashed). (d) Elastic reflection probability as a function of the incident frequency and $\delta=\Omega-2J$, with the bound states (black dashed), $\Omega=2J$ (dark-blue dotted), and the cuts of (c). In all panels, $\Delta_0=0$, $J=10\Gamma$, and $\xi=1$.}
	\label{Fig4:SinglePhoton_Structured}
\end{figure}

In structured waveguides, these Markovian results become strongly modified by both the finite bandwidth and the non-trivial frequency dependence of the waveguide spectrum. To show this effective modification, we plot in Fig.~\ref{Fig4:SinglePhoton_Structured}(a) the elastic reflection probability $|r^{(0)}(\omega)|^2$ of a single emitter as a function of the incident frequency $\omega$ and the modulation frequency $\Omega/J$, for $\Delta_0=0$, $\xi=1$, and $J=10\Gamma$. In the regime $\Gamma\ll\Omega\ll2J$, the reflection is a sum of independent resonances at the frequencies $\omega=\Delta_0+m\Omega$ (dashed black lines), as predicted by Eq.~\eqref{Eq:r_SR}, with peak values $J_m^4(\xi)$. For the parameters chosen, only the resonances of the central ($m=0$) and first ($m=\pm1$) sidebands are clearly visible, due to the vanishing weight of the higher-order Bessel functions. The first deviations from this picture appear at $\Omega=J$ (left dashed white line), where the second sidebands of a resonant photon, at $\omega=\pm2\Omega$, reach the band edges. At $\Omega=2J$ (right dashed white line), the first sidebands of a resonant photon are exactly at the band edges, as sketched in Fig.~\ref{Fig4:SinglePhoton_Structured}(b), which yields strongly non-Markovian features due to the hybridization of these sidebands with the divergent density of states and the bound states that appear close to the band edges.

To better illustrate these non-Markovian features, we plot in Fig.~\ref{Fig4:SinglePhoton_Structured}(c) the elastic reflection probability around the resonance $\omega=\Delta_0$ when the modulation frequency is slightly detuned from the band-edge condition, $\Omega=2J+\delta$, with $\delta=0.02\Gamma$ (orange line) and $\delta=-0.02\Gamma$ (blue line), and the same parameters as in Fig.~\ref{Fig4:SinglePhoton_Structured}(a). For both detunings, the elastic reflection splits into two maxima and nearly vanishes around the band center, deviating significantly from the Lorentzian resonance predicted by the Markov approximation (dashed gray line). Within this dip there is a much narrower structure, which we show in the inset of Fig.~\ref{Fig4:SinglePhoton_Structured}(c) and, as a function of both $\omega$ and $\delta$, in the contour plot of Fig.~\ref{Fig4:SinglePhoton_Structured}(d). For $\delta>0$, there is a narrow peak of complete reflection at $\omega=\Delta_0$ surrounded by two transparency points placed symmetrically around it, whereas for $\delta<0$ only the transparency points survive.

Both the narrow reflection peak and the transparency points can be explained as a Fano interference between the propagating photons of the elastic sector and the emitter-photon bound states of the $m=\pm1$ sectors, as we show in Appendix~\ref{SecApp:Fano}. There, we obtain an effective model by truncating $[\hat{\mathbf G}_1(\omega)]_{mv}$ to the sectors $m,v=0,\pm1$, which reproduces the reflection probability of Fig.~\ref{Fig4:SinglePhoton_Structured}(c), as shown by the black dotted lines. By further projecting out the $m=\pm1$ sectors, we also obtain approximate analytical expressions for the position of the transparency points and, when $\delta>0$, for the linewidth of the narrow reflection peak. Within that effective model, the transparency points come from the bound states of the $m=\pm1$ sectors. At $\Omega=2J$ and to leading order in the modulation depth, these bound states lie at $\omega-\Delta_0=\mp\omega_b$, with
\begin{equation}\label{Eq:Fano_transparency}
    \omega_b\simeq\frac{J_0^4(\xi)\Gamma^2}{16J},
\end{equation}
and for a finite detuning $|\delta|\ll J$ the transparency points follow them at $\omega-\Delta_0\simeq\pm(\omega_b-\delta)$.

Within the same model, we can also obtain the linewidth of the narrow reflection peak. When $\delta>0$, the first sidebands are closed, so that a photon near the band center cannot be converted into a propagating photon at another frequency. The $u=\pm1$ terms of $\Sigma^{0,0}$ are then real Lamb shifts of opposite sign that cancel at the band center, and the emitter reflects the photon completely, as a static emitter on resonance. In that regime, expanding the self-energies around the band center gives the linewidth of the narrow reflection peak,
\begin{equation}\label{Eq:Fano_linewidth}
    \Gamma_c\simeq2\left[\frac{J_0(\xi)}{J_1(\xi)}\right]^2\big(\sqrt{\delta}-\sqrt{\omega_b}\big)^2\sqrt{\frac{\delta}{J}},
\end{equation}
which is valid when $\Gamma_c\ll |\delta-\omega_b|$. This linewidth is bounded by the width of the elastic sector, $J_0^2(\xi)\Gamma$, and closes as $\delta\rightarrow\omega_b$. For $\delta<0$, the first sidebands are open, so that the same $u=\pm1$ terms become large decay rates into slow photons at the band edges, and the resulting frequency conversion reduces the elastic reflection, removing the narrow peak. Equations~\eqref{Eq:Fano_transparency} and~\eqref{Eq:Fano_linewidth} are leading-order results in the modulation depth: for $\xi=1$, as in Fig.~\ref{Fig4:SinglePhoton_Structured}, they capture the dependence on $\delta$ only qualitatively, and the exact transparency points lie closer to the resonance and the peak is narrower than predicted (see Appendix~\ref{SecApp:Fano}).

Overall, these results show that the modulation frequency controls both the transparency points and the bandwidth of the reflection peak, so that a single modulated emitter acts as a narrowband mirror with a bandwidth tunable over several orders of magnitude below $\Gamma$.

\subsection{Two emitters}\label{Sec:SinglePhoton_N2}
\begin{figure}[t]
	\centering
	\includegraphics[width=\linewidth]{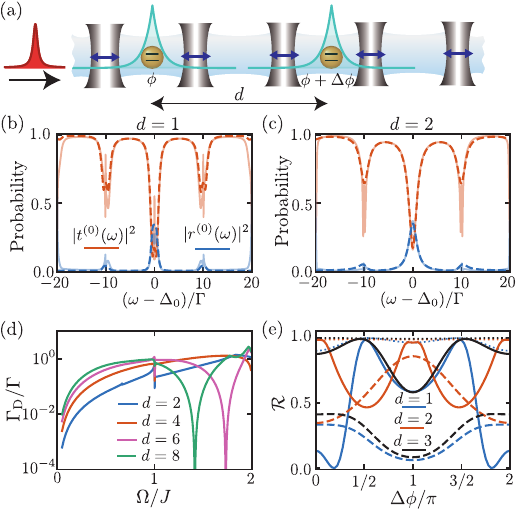}
	\caption{Collective single-photon scattering from two modulated emitters in a bidirectional CCA. (a) Two emitters $d$ sites apart, each dressed by the bound state of its closed sidebands (cyan). (b),(c) Elastic transmission and reflection probabilities, $|t^{(0)}(\omega)|^2$ (orange) and $|r^{(0)}(\omega)|^2$ (blue), defined below Eq.~\eqref{Eq:Single_Scattering_n}, for identical modulations, (b) $d=1$ and (c) $d=2$, $\Omega=10\Gamma$, and $J/\Gamma=5\times10^4$ (dashed) or $10$ (light solid). (d) Decay rate $\Gamma_D$ of the quasi-dark resonance as a function of $\Omega/J$ for even $d$, at fixed $\Omega=10\Gamma$. (e) Elastic reflection probability $\mathcal R$ of a pulse centered at $\Delta_0$ as a function of the relative modulation phase $\Delta\phi$, for $d=1$ (blue), $d=2$ (orange), and $d=3$ (black), $\Omega=0.5J$ (dashed), $2.2J$ (solid), and $3J$ (dotted), $J=5\Gamma$, and $\sigma_\omega=0.1\Gamma$. In all panels, $\Delta_0=0$ and $\xi=1$.}
	\label{Fig_5:SinglePhoton_N2}
\end{figure}
When several emitters are coupled to the waveguide and dynamically modulated, the sidebands not only renormalize the individual decay rates and Lamb shifts of the emitters, but each sideband also mediates a different interaction between them. This is captured by the collective Floquet self-energies,
\begin{equation}\label{Eq:Floquet_self_energy_N2}
    \Sigma^{m,v}_{j,l}(\varepsilon)=\sum_u\alpha^*_{j,m-u}\alpha_{l,v-u}\mathcal K_{jl}^{(u)}(\varepsilon),
\end{equation}
with the kernel
\begin{equation}\label{Eq:Kernel_N2}
    \mathcal K_{jl}^{(u)}(\varepsilon)=\int_{\mathcal{B}}\mathrm{d}\omega\,\frac{\sum_\nu\mathcal{J}_\nu(\omega)e^{ik_\nu(\omega)(x_l-x_j)}}{\varepsilon-(\omega+u\Omega)+i\eta},
\end{equation}
which reduces to the static self-energy $\Sigma(\varepsilon-u\Omega)$ of Eq.~\eqref{Eq:Self_energy_N1} for $j=l$, and where we define $d$ as the emitter's separation in lattice sites units. Between different emitters, the open sidebands mediate collective decay, each sideband with its own momentum $k(\varepsilon-u\Omega)$ and enhanced close to the band edges, whereas the closed sidebands mediate a coherent exchange through the photons localized around the emitters, as we sketch in Fig.~\ref{Fig_5:SinglePhoton_N2}(a).

To illustrate this sideband-mediated coupling, we plot in Figs.~\ref{Fig_5:SinglePhoton_N2}(b) and~\ref{Fig_5:SinglePhoton_N2}(c) the elastic transmission $|t^{(0)}(\omega)|^2$ (orange) and reflection $|r^{(0)}(\omega)|^2$ (blue) probabilities of two identically modulated emitters, $\Delta\phi=0$, as a function of the incident frequency, for separations $d=1$ and $d=2$, respectively, with $\Delta_0=0$, $\xi=1$, and $\Omega=10\Gamma$. In each panel, the dashed lines correspond to a waveguide with a bandwidth much larger than any other energy scale, $J=5\times10^4\Gamma$, for which the response is captured by the Markovian approximation, and the light solid lines to a structured waveguide with $J=10\Gamma$, for which $\Omega=J$. The two sets of lines differ most at the frequencies where a sideband of the incident photon reaches a band edge, $\omega-u\Omega=\pm2J$. In the Markovian regime, the spectra consist of a central resonance at $\omega=\Delta_0$ and two replicas at the first sidebands, $\omega=\Delta_0\pm\Omega$, as for a single emitter, but the shape of each resonance now depends on the separation through the propagation phase $e^{ik_0d}$ that a photon of momentum $k_0=k(\Delta_0)=\pi/2$ accumulates between the emitters. For $d=1$ [Fig.~\ref{Fig_5:SinglePhoton_N2}(b)], this phase is $i$, so that the emitters interact only through a coherent exchange of strength $\Gamma/2$ while each keeps its individual decay rate $\Gamma$; the resonance thus splits into a doublet separated by approximately $\Gamma$, which is barely resolved. For $d=2$ [Fig.~\ref{Fig_5:SinglePhoton_N2}(c)], the Bragg condition $k_0d=\pi$ makes the interaction purely dissipative, which yields a superradiant state of decay rate $2\Gamma$ and a dark state, i.e., a bound state in the continuum. Since the two emitters are modulated identically, this dark state remains completely decoupled from the waveguide, and each resonance is a single Lorentzian of width $2\Gamma$. Making this dark state accessible requires different modulations or a structured waveguide, as we show next. 

The first way of making the dark state accessible, which is available already in waveguides with a linear dispersion, is a modulation asymmetry between the emitters, for example, a relative modulation phase~\cite{ilin2023frequency}. The Bragg condition protects the dark state only if the two emitters share the same modulation and all the Floquet sidebands share the same propagation phase. Relaxing either requirement makes the dark state decay. With different modulations, a photon produced by one emitter reaches the other in a different Floquet frame, so that the exchange between the elastic sectors of the two emitters is reduced by the overlap of their modulations, $\sum_w\alpha^*_{1,w}\alpha_{2,w}=J_0(\xi_{12})$. Here, $\xi_{12}e^{i\phi_{12}}=\xi_2e^{i\phi_2}-\xi_1e^{i\phi_1}$ measures the modulation mismatch, with $\xi_{12}=2\xi|\sin{(\Delta\phi/2)}|$ for equal modulation depths and a relative phase $\Delta\phi=\phi_2-\phi_1$. In the Markovian and sideband-resolved regime, the dark state then acquires the decay rate
\begin{equation}\label{Eq:Dark_Width}
    \Gamma_D=\Gamma[1-J_0(\xi_{12})]\simeq\frac{\Gamma\xi_{12}^2}{4},
\end{equation}
while the superradiant state narrows to $\Gamma[1+J_0(\xi_{12})]\le2\Gamma$. This renormalization of the collective coupling by $J_0(\xi_{12})$ has recently been observed for two superconducting qubits in front of a mirror~\cite{huang2026collective}.

The second way, which is specific to structured waveguides, requires no modulation asymmetry: the dark state becomes accessible naturally because the sidebands no longer share the same propagation phase. To show it, we plot in Fig.~\ref{Fig_5:SinglePhoton_N2}(d), in logarithmic scale, the decay rate $\Gamma_D$ of the dark state as a function of $\Omega/J$ for the even separations $d=2,4,6,$ and $8$ (see legend), obtained from the corresponding eigenvalue of $\hat{\mathbf{H}}_{\rm eff}(\varepsilon=\Delta_0)$ for two identically modulated emitters with $\Delta_0=0$, $\xi=1$, and a fixed $\Omega=10\Gamma$. For identical modulations, the elastic block of Eq.~\eqref{Eq:Floquet_self_energy_N2} couples the emitters through $\Sigma^{0,0}_{1,2}=\sum_u|\alpha_{u}|^2\mathcal K^{(u)}_{12}$, i.e., through an average over sidebands. A photon exchanged through the open sideband $u$ propagates with momentum $k_u=k(\Delta_0-u\Omega)$ instead of $k_0$, so that its phase deviates from the Bragg condition by $(k_u-k_0)d$, which to lowest order in the coupling between Floquet sectors gives $\Gamma_D\simeq\sum_{u\neq0}J_u^2(\xi)\,\Gamma(\Delta_0-u\Omega)\{1-\cos[(k_u-k_0)d]\}$, with the sum running over the open sidebands. This expression explains the main features of Fig.~\ref{Fig_5:SinglePhoton_N2}(d). In the Markovian limit, $\Omega/J\rightarrow0$, the dark state is recovered as $\Gamma_D\simeq\Gamma(\xi\Omega d/4J)^2$, and $\Gamma_D$ then grows with $\Omega/J$, faster for larger separations, up to the order of $\Gamma$. At $\Omega=J$, the sidebands $u=\pm2$ become closed, which produces the abrupt change that is most visible for $d=2$; for these parameters, those of the light solid lines of Fig.~\ref{Fig_5:SinglePhoton_N2}(c), the dark resonance is so broad that it merges with the superradiant one. For $\Omega>J$, only the first sidebands remain open, and the dark state is recovered when their mismatch is a multiple of $2\pi$, i.e., at $\Omega=2J\sin(2\pi/d)$. 

For $\Omega>2J$ (not shown), all the sidebands of a photon near the band center are closed, and the finite bandwidth turns them into a resource: although their photons cannot propagate, the bound states that they form let the emitters interact coherently over the localization length $\lambda=1/\mathrm{arccosh}{[\Omega/(2J)]}$ of the first sidebands. For static emitters, which lie either inside or outside the band, this bound-state exchange~\cite{douglas2015quantum,shi2016bound,calajo2016atom} and the coupling to propagating photons exclude each other. However, time modulation combines both in the same emitter and tunes the exchange through $\Omega$ and the relative phase $\Delta\phi$. As we derive in Appendix~\ref{SecApp:RelativePhase}, the closed sidebands $u=\pm1$ contribute to the coupling between the elastic sectors of the two emitters with
\begin{equation}\label{Eq:Vbs_phase}
    V_{\rm bs}(\Delta\phi)=-\frac{2J_1^2(\xi)J\Gamma}{\sqrt{\Omega^2-4J^2}}\,e^{-d/\lambda}\times
    \begin{cases}
        \cos{(\Delta\phi)}, & d\ \text{odd},\\
        i\sin{(\Delta\phi)}, & d\ \text{even},
    \end{cases}
\end{equation}
which vanishes at $\Delta\phi=\pi/2$ for odd separations and at $\Delta\phi=0$ and $\pi$ for even ones. To show the effect of this coupling, we consider a Gaussian single-photon pulse centered at $\omega=\Delta_0$, with spectrum $\widetilde u(\omega)$ of width $\sigma_\omega=0.1\Gamma$ defined in Appendix~\ref{SecApp:Pulses}, and we plot in Fig.~\ref{Fig_5:SinglePhoton_N2}(e) the probability that the two emitters reflect it elastically,
\begin{equation}\label{Eq:R_pulse}
    \mathcal R=\int_{\mathcal B}\mathrm d\omega\,|r^{(0)}(\omega)|^2|\widetilde u(\omega)|^2,
\end{equation}
as a function of $\Delta\phi$, for the separations $d=1,2,$ and $3$ (see legend) and the modulation frequencies $\Omega=0.5J$ (dashed lines), $2.2J$ (solid lines), and $3J$ (dotted lines). For open sidebands, $\Omega=0.5J$, $\mathcal R$ changes smoothly with $\Delta\phi$. For closed sidebands, where the scattering is purely elastic, the situation is different. While a single emitter would perfectly reflect a resonant photon, for two emitters the reflection can turn into transmission depending on the relative Floquet phases, which modify the interaction of the emitters through the bound states. For $d=1$ and $\Omega=2.2J$, where the bound states extend over about two sites, the reflection is nearly complete at $\Delta\phi=\pi/2$, where the bound-state coupling vanishes, and drops to almost zero around $\Delta\phi\simeq\pi/5$. There, the bound-state coupling cancels the coherent exchange through the propagating photons at the incident frequency, so that the superpositions $(|g,e\rangle\mp i|e,g\rangle)/\sqrt2$ emit only to the right or only to the left and the pair transmits the resonant photon with a $\pi$ phase instead of reflecting it. For $d=2$ and $\Omega=2.2J$, the reflection is instead nearly complete at $\Delta\phi=0$ and $\pi$, as Eq.~\eqref{Eq:Vbs_phase} predicts, and is reduced in between. As $\Omega$ increases, the localization length shrinks, and at $\Omega=3J$ the bound states couple essentially only nearest neighbors, so that the reflection depends appreciably on $\Delta\phi$ only for $d=1$. The relative modulation phase thus switches the pair between a mirror and a chiral element, a mechanism that we exploit in Sec.~\ref{Sec:Implementations}.

\section{Floquet two-photon scattering}\label{Sec:TwoPhoton}
In this section, we first give the general form of the two-photon scattering matrix in Sec.~\ref{Sec:twophotonGen}, and then particularize it to the configurations with one and two emitters in Secs.~\ref{Sec:TwoPhoton_N1} and~\ref{Sec:TwoPhoton_N2}, respectively.

\subsection{Two-photon scattering matrix}~\label{Sec:twophotonGen}
We consider two photons of frequencies $\omega_1$ and $\omega_2$ that enter in the Floquet sector $0$, propagating in the directions $\nu_1,\nu_2\in\{R,L\}$, and leave with frequencies $\omega_1'$ and $\omega_2'$ in the directions $\nu_1'$ and $\nu_2'$. The output sector $n$ labels the net number of quanta that the pair exchanges with the modulation field, so that quasi-energy conservation reads $\omega_1'+\omega_2'+n\Omega=\omega_1+\omega_2$. As we derive in Appendix~\ref{SecApp:TwoPhoton_Scattering}, the two-photon scattering matrix splits into a linear and a non-linear contribution~\cite{shen2007strongly,fan2010input},
\begin{equation}\label{Eq:S_Two_Total}
    \langle\omega_1'\nu_1',\omega_2'\nu_2'|\mathcal{S}^{(n)}|\omega_1\nu_1,\omega_2\nu_2\rangle=\mathcal{S}^{(n)}_{\rm lin.}+\mathcal{S}^{(n)}_{\rm nl.}.
\end{equation}
The linear term describes two photons that scatter independently,
\begin{equation}\label{Eq:TwoPhoton_LinearScattering}
\begin{split}
    \mathcal{S}^{(n)}_{\rm lin.}=\sum_{n_1+n_2=n}\Big[&\langle\omega_1'\nu_1'|\mathcal{S}^{(n_1)}|\omega_1\nu_1\rangle\langle\omega_2'\nu_2'|\mathcal{S}^{(n_2)}|\omega_2\nu_2\rangle\\
    &+(\omega_1'\nu_1'\leftrightarrow\omega_2'\nu_2')\Big],
\end{split}
\end{equation}
i.e., the photons exchange $n_1$ and $n_2$ quanta, respectively, through the single-photon scattering matrices of Sec.~\ref{Sec:SinglePhoton}. The non-linear term emerges from the saturation of the emitters,
\begin{equation}\label{Eq:TwoPhoton_NonLinearScattering}
    \mathcal{S}^{(n)}_{\rm nl.}=2\pi i\delta(\varepsilon_f-\varepsilon_i)(\hat{\mathbf{F}}_{n,{\rm out}}^{\nu_1'\nu_2'})^{\rm T}[\hat{\mathbf{G}}^{(2)}]^{-1}(\varepsilon_i)\hat{\mathbf{F}}_{\rm in}^{\nu_1\nu_2},
\end{equation}
where $\varepsilon_i=\omega_1+\omega_2$ and $\varepsilon_f=\omega_1'+\omega_2'+n\Omega$ are the total quasi-energies. Here, $\hat{\mathbf{F}}_{\rm in}$ and $\hat{\mathbf{F}}_{n,{\rm out}}$ are the two-photon input and output coupling vectors, which bring both photons onto the same emitter and back, with the first photon dressed by the full single-excitation dynamics before the second one arrives, as we derive in Appendix~\ref{SubSecApp:TwoPhoton_NonLinear}. They are connected by the inverse of the two-photon Green's function $\hat{\mathbf{G}}^{(2)}(\varepsilon)$, which describes the propagation of two excitations on the same emitter and which we define below.

Both contributions determine the spectral amplitude of the outgoing photon pair, given by
\begin{equation}\label{Eq:TwoPhoton_output_wavepacket}
	\begin{split}
		\Phi_{\rm out}^{\nu_1'\nu_2'}(\omega_1',\omega_2')=&\sum_n \Phi^{\nu_1'\nu_2'}_{n}(\omega'_1,\omega'_2)\\
		=&\frac{1}{2}\sum_{n,\nu_1,\nu_2}\int\!\mathrm d\omega_1\mathrm d\omega_2\,
		\langle\omega_1'\nu_1',\omega_2'\nu_2'|\\
		&\mathcal{S}^{(n)}|\omega_1\nu_1,\omega_2\nu_2\rangle
		\Phi_{\rm in}^{\nu_1\nu_2}(\omega_1,\omega_2).
	\end{split}
\end{equation}
\noindent Here, $\Phi_{\rm in}^{\nu_1\nu_2}(\omega_1,\omega_2)$ is the normalized and symmetrized input amplitude defined in Appendix~\ref{SecApp:Pulses}, and $\Phi^{\nu_1'\nu_2'}_{n}(\omega'_1,\omega'_2)$ is the component of the output produced by $\mathcal{S}^{(n)}$, i.e., the amplitude of the pairs that exchange $n$ modulation quanta with the modulation. 

The linear and non-linear terms populate different regions of this output spectrum. For photons of well-defined input frequencies, $\mathcal{S}^{(n)}_{\rm lin.}$ shifts each photon by a multiple of the modulation frequency, $\omega_j'=\omega_j-n_j\Omega$, which gives a discrete grid of points in the plane $(\omega_1',\omega_2')$. The non-linear term, in contrast, fixes only the total frequency, $\omega_1'+\omega_2'=\omega_1+\omega_2-n\Omega$, so that its output spreads along one anti-diagonal line per value of $n$. A pair can thus change its total frequency by $n\Omega$ while distributing it between its two photons, e.g., $n\Omega/2$ each, which is impossible for independent photons.

As we show in Appendix~\ref{SecApp:FloquetWick}, a Floquet form of Wick's theorem expresses all the building blocks of Eq.~\eqref{Eq:TwoPhoton_NonLinearScattering}, i.e., the coupling vectors $\hat{\mathbf{F}}_{\rm in}$ and $\hat{\mathbf{F}}_{n,{\rm out}}$ and the two-photon Green's function $\hat{\mathbf{G}}^{(2)}$, through the single-excitation Green's function $\hat{\mathbf G}_1$ of Sec.~\ref{Sec:SinglePhoton}, as:
\begin{equation}\label{Eq:G2_Wick_main}
\begin{split}
    [\hat{\mathbf G}^{(2)}_{r'r}(\varepsilon)]_{l',l}=&\sum_u\frac{i}{2\pi}\int\mathrm d\omega\,[\hat{\mathbf G}_{1,r'r}(\omega)]_{l',u}\\
    &\times[\hat{\mathbf G}_{1,r'r}(\varepsilon-\omega+u\Omega)]_{u,l},
\end{split}
\end{equation}
where $r$ and $r'$ label the emitters that hold the two excitations and $l$ and $l'$ their total Floquet index. In the Markovian regime, $\hat{\mathbf G}^{(2)}$ is diagonal in this index, since the Floquet self-energy is itself diagonal, whereas in structured waveguides the off-diagonal elements of Eq.~\eqref{Eq:Self_energy_N1}, shown in Fig.~\ref{Fig2:Self_Energy_N1}(d), couple different values of $l$.

\begin{figure}[t]
	\centering
	\includegraphics[width=\linewidth]{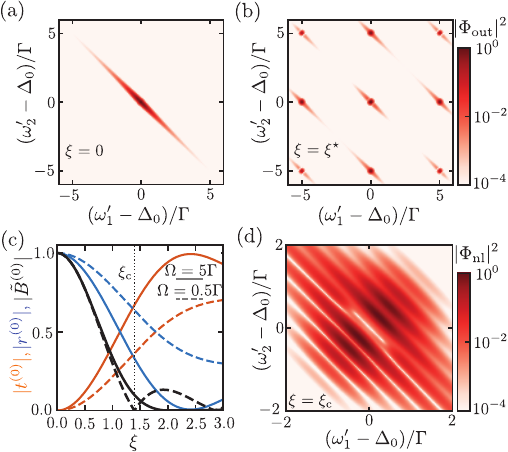}
	\caption{Two-photon scattering from one modulated emitter in a bidirectional Markovian waveguide, with both photons propagating to the right. (a),(b) Joint spectral intensity of the transmitted pair for $\Omega=5\Gamma$ and (a) $\xi=0$, (b) $\xi=\xi^\star\simeq1.13$, where $J_0^2(\xi^\star)=1/2$. (c) Modulus of the elastic transmission (orange) and reflection (blue) amplitudes of a resonant photon, and of the non-linear kernel of Eq.~\eqref{Eq:B0_main} normalized to its static value $\widetilde B^{(0)}$ (black), as a function of $\xi$, for $\Omega=5\Gamma$ (solid) and $0.5\Gamma$ (dashed). The dotted line marks $\xi_{\rm c}$, where the kernel vanishes for $\Omega=0.5\Gamma$. (d) Non-linear part of the joint spectral intensity of the transmitted pair for $\Omega=0.5\Gamma$ and $\xi=\xi_{\rm c}$. In (a), (b), and (d) $\sigma_\omega=0.1\Gamma$, and each panel is normalized to its maximum.}
	\label{Fig:TwoPhoton_Markov}
\end{figure}

\subsection{Single emitter}\label{Sec:TwoPhoton_N1}

Let us start by analyzing a single emitter in the Markovian regime, to connect with existing results in the literature~\cite{trivedi2020analytic,ilin2023frequency}. In that regime, $\hat{\mathbf G}_1$ is diagonal in the Floquet index, $[\hat{\mathbf G}_1(\varepsilon)]_{m,v}=\delta_{m,v}/[\varepsilon-(\Delta_0+m\Omega)+i\Gamma/2]$, so that each sideband acts as an independent resonance with the static decay rate $\Gamma$. Inserting this expression into Eq.~\eqref{Eq:G2_Wick_main} gives $[\hat{\mathbf G}^{(2)}(\varepsilon_i)]_{l',l}=\delta_{l',l}/(\varepsilon_i-2\Delta_0-l\Omega+i\Gamma)$, and the non-linear scattering matrix reads $\mathcal S^{(n)}_{\rm nl.}=\delta(\varepsilon_f-\varepsilon_i)B^{(n)}(\omega_1',\omega_2';\omega_1,\omega_2)$, with the non-linear kernel
\begin{equation}\label{Eq:B_main}
\begin{split}
    B^{(n)}=&-\frac{\Gamma^2}{4\pi}\sum_{l,m,s}\alpha^*_s\alpha^*_{l-n-s}\,\alpha_m\alpha_{l-m}\big[\Gamma-i(\varepsilon_i-2\Delta_0-l\Omega)\big]\\
    &\times L_s(\omega_1')L_{l-n-s}(\omega_2')L_m(\omega_1)L_{l-m}(\omega_2),
\end{split}
\end{equation}
where $L_m(\omega)=[\Gamma/2-i(\omega-\Delta_0-m\Omega)]^{-1}$ is the Lorentzian response of the sideband $m$. The kernel sums coherently over all the processes in which the pair can be absorbed, with its two photons entering through the sidebands $m$ and $l-m$, and re-emitted through the sidebands $s$ and $l-n-s$, so that it exchanges $n$ quanta with the modulation. The factor in square brackets in Eq.~\eqref{Eq:B_main} is proportional to the inverse of $\hat{\mathbf G}^{(2)}$, which reflects that a two-level emitter cannot hold two excitations. Finally, since the emitter couples equally to both directions, the kernel is the same for all input and output directions of the pair.

In Figs.~\ref{Fig:TwoPhoton_Markov}(a) and \ref{Fig:TwoPhoton_Markov}(b), we show the joint spectral intensity of the transmitted pair, $|\Phi_{\rm out}^{RR}(\omega_1',\omega_2')|^2$, i.e., the probability density that both photons leave to the right with frequencies $\omega_1'$ and $\omega_2'$, when both propagate to the right in Gaussian pulses centered at $\Delta_0$ and of width $\sigma_\omega=0.1\Gamma$, computed with the Markovian kernel of Eq.~\eqref{Eq:B_main}. Panel (a) corresponds to a static emitter and panel (b) to an emitter modulated at $\Omega=5\Gamma$ with $\xi^\star\simeq1.13$, where $J_0^2(\xi^\star)=1/2$, a value whose choice we justify below. For the static emitter, the linear transmission vanishes at $\Delta_0$, so that such narrow pulses are transmitted almost exclusively by the non-linear part. The pair then spreads over a range of order $\Gamma$, much larger than $\sigma_\omega$, along the anti-diagonal $\omega_1'+\omega_2'\approx 2\Delta_0$ that conserves its total frequency~\cite{shen2007strongly}. With the modulation, the output shows the two structures anticipated in Sec.~\ref{Sec:twophotonGen}: the linear part produces discrete peaks at $(\omega_1',\omega_2')\approx (\Delta_0-n_1\Omega,\Delta_0-n_2\Omega)$, whereas the non-linear part yields one anti-diagonal line per number $n$ of quanta given to the modulation, at $\omega_1'+\omega_2'\approx 2\Delta_0-n\Omega$.

To see how the modulation depth $\xi$ acts on the linear and non-linear responses, in Fig.~\ref{Fig:TwoPhoton_Markov}(c) we show as a function of $\xi$ the modulus of the elastic transmission (orange) and reflection (blue) amplitudes of a photon at $\Delta_0$, together with the modulus of the elastic part of the non-linear kernel $B^{(0)}$ with both incident and both outgoing frequencies at $\Delta_0$, normalized to its static value (black). Solid lines correspond to $\Omega=5\Gamma$, as in Figs.~\ref{Fig:TwoPhoton_Markov}(a) and \ref{Fig:TwoPhoton_Markov}(b), and dashed lines to $\Omega=0.5\Gamma$, which we discuss below. For $\Omega=5\Gamma$, the emitter is in the sideband-resolved regime, $\Omega\gg\Gamma$, introduced in Sec.~\ref{Sec:SinglePhoton_N1}, and a photon at $\Delta_0$ is resonant only with the central sideband, of weight $J_0^2(\xi)$. The elastic amplitudes are then $r^{(0)}(\Delta_0)\simeq-J_0^2(\xi)$ and $t^{(0)}(\Delta_0)\simeq1-J_0^2(\xi)$, while the kernel, which involves two absorption and two emission events, is proportional to $J_0^4(\xi)$. Increasing $\xi$ up to the first zero of $J_0(\xi)$ lowers $J_0^2(\xi)$, which reduces the elastic reflection and enhances the transmission, as seen in Fig.~\ref{Fig:TwoPhoton_Markov}(c). The normalized kernel thus equals the square of the elastic reflection, so that in this regime the modulation depth cannot change one without the other. At $\xi^\star$, the resonant elastic amplitudes are $t^{(0)}=-r^{(0)}=1/2$, so that the other output channels of the pair, $(R, L)$, $(L, R)$, and $(L, L)$, whose kernels coincide and whose elastic amplitudes have equal magnitudes, show the same structure as in Fig.~\ref{Fig:TwoPhoton_Markov}(b), which is why we chose this value. At the first zero of $J_0$, $\xi\simeq2.4$, by contrast, the emitter is transparent to resonant single photons and pairs alike.

Beyond the sideband-resolved regime, the sidebands overlap within the linewidth, and the linear and non-linear responses are no longer locked. With both incident and both outgoing frequencies at $\Delta_0$, Eq.~\eqref{Eq:B_main} becomes
\begin{equation}\label{Eq:B0_main}
    B^{(0)}(\Delta_0)=-\frac{\Gamma^2}{\pi}\sum_{l,m,s}\frac{\alpha_s^*\alpha_{l-s}^*\,\alpha_m\alpha_{l-m}}{(\Gamma+il\Omega)(\Gamma/2+is\Omega)(\Gamma/2+im\Omega)},
\end{equation}
in which the terms with $l\neq0$ are suppressed only for $\Omega\gg\Gamma$, so that for slow modulation the contributions of different $l$ interfere. The dashed lines of Fig.~\ref{Fig:TwoPhoton_Markov}(c) show the result for $\Omega=0.5\Gamma$. The elastic reflection decreases only slowly with $\xi$, because several sidebands lie within the linewidth and the emitter remains partially resonant with the incident photon for all $\xi$. The elastic part of the non-linear kernel, in contrast, vanishes at $\xi_{\rm c}\simeq1.39$ (dotted line), where the emitter still reflects a resonant photon elastically with amplitude $|r^{(0)}(\Delta_0)|\simeq0.64$. Slow modulation thus allows one to switch off the non-linear response at $\Delta_0$ while keeping the linear one, which neither a static emitter nor fast modulation can do. In Fig.~\ref{Fig:TwoPhoton_Markov}(d), we show the non-linear part of the joint spectral intensity of the transmitted pair at $\xi_{\rm c}$, for the same pulses as in Figs.~\ref{Fig:TwoPhoton_Markov}(a) and \ref{Fig:TwoPhoton_Markov}(b). The correlated pairs vanish around $\omega'_1=\omega'_2=\Delta_0$, where the elastic part of the kernel is zero, and appear away from this point on the elastic line $\omega'_1+\omega'_2\approx2\Delta_0$ and on the lines shifted by multiples of $\Omega$, where the pairs exchange quanta with the modulation.
\begin{figure}[t]
    \centering
    \includegraphics[width=1\linewidth]{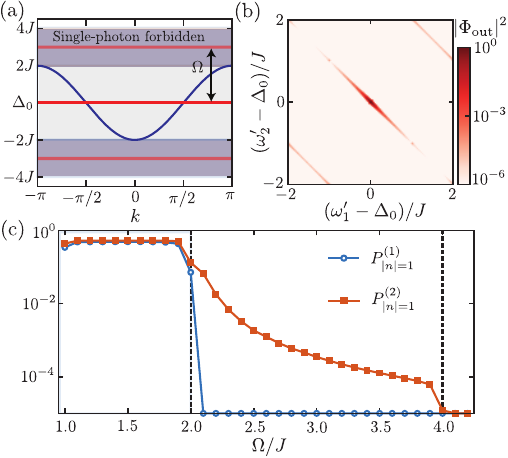}
    \caption{Photon-number-selective frequency conversion by one modulated emitter in a bidirectional CCA. (a) Dispersion relation $\omega_k=-2J\cos{(k)}$ of the CCA (blue), emitter frequency $\Delta_0$ (red), and sidebands $\Delta_0\pm\Omega$ (thin red) for $\Omega=3J$. In the shaded regions, $2J<|\omega|<4J$, single photons cannot propagate, whereas pairs with total frequency in $[-4J,4J]$ can. (b) Joint spectral intensity $|\Phi_{\rm out}^{RR}(\omega_1',\omega_2')|^2$ of the transmitted pair for $\Omega=3J$. (c) Probabilities that a single photon is converted to the first sidebands, $P^{(1)}_{|n|=1}$ of Eq.~\eqref{Eq:P1_main} (blue circles), and that a pair changes its total frequency by $\pm\Omega$, $P^{(2)}_{|n|=1}$ of Eq.~\eqref{Eq:P2_main} (orange squares), as a function of $\Omega/J$. Values below $10^{-5}$ are drawn on the lower axis. In all panels, $\Delta_0=0$, $J=5\Gamma$, $\xi=1$, and $\sigma_\omega=0.1\Gamma$.}
    \label{Fig:TwoPhoton_Omega}
\end{figure}

We now turn to structured waveguides, whose finite band restricts the frequency conversion by the modulated emitter differently for the linear and non-linear parts of the scattering matrix. Through the linear part, a photon of frequency $\omega$ can exchange $n$ quanta with the modulation only if its new frequency lies in the band, $|\omega-n\Omega|<2J$. Through the non-linear part, in contrast, the two photons share the change $n\Omega$ of their total frequency, and both can remain in the band as long as the new total frequency lies within the two-photon continuum, $|\omega_1+\omega_2-n\Omega|<4J$, which is twice as wide. For an emitter and photons at the band center, $\Delta_0=0$, the different widths of the two continua define a conversion window, $2J<\Omega<4J$, in which every inelastic sideband of a single photon is closed while the pair can still exchange one quantum, $n=\pm1$, and leave with total frequency $\mp\Omega$. In Fig.~\ref{Fig:TwoPhoton_Omega}(a), we illustrate this window for $\Omega=3J$ by plotting the dispersion relation of the waveguide (blue) together with the emitter frequency (red) and its first sidebands $\pm\Omega$ (thin red), which fall in the shaded regions $2J<|\omega|<4J$ where single photons cannot propagate but the total frequency of a pair still can lie. Inside the window, any frequency-converted output therefore requires $\mathcal{S}^{(\pm1)}_{\rm nl.}$, and the converted photons lie on the anti-diagonals $\omega_1'+\omega_2'=\mp\Omega$, restricted to the segments where both photons propagate, $|\omega_1'|,|\omega_2'|<2J$. In Fig.~\ref{Fig:TwoPhoton_Omega}(b), we show the joint spectral intensity of the transmitted pair, $|\Phi_{\rm out}^{RR}(\omega_1',\omega_2')|^2$, for the same $\Omega=3J$, with $J=5\Gamma$, $\xi=1$, and both photons propagating to the right with the Gaussian pulses of Sec.~\ref{Sec:SinglePhoton_N2}, centered at $\Delta_0$ and of width $\sigma_\omega=0.1\Gamma$. Besides the elastic output around $\omega_1'+\omega_2'=0$, the pairs that exchange one quantum with the modulation appear only on the in-band segments of the anti-diagonals $\omega_1'+\omega_2'=\mp3J$, as set by $\mathcal{S}^{(\pm1)}_{\rm nl.}$. The discrete peaks that the linear part produces in the Markovian case of Fig.~\ref{Fig:TwoPhoton_Markov}(b), which here would sit at $\omega_j'=\mp\Omega$, are absent, since these frequencies lie outside the band.

To quantify this photon-number-selective conversion, we send either one photon or a photon pair, with the same Gaussian pulses, and compute the probability that they exchange one quantum with the modulation. For a single photon, this is the probability that it leaves in the first sidebands, $n=\pm1$,
\begin{equation}\label{Eq:P1_main}
    P^{(1)}_{|n|=1}=\sum_{n=\pm1}\int_{\mathcal B}\mathrm d\omega\,\big[|t^{(n)}(\omega)|^2+|r^{(n)}(\omega)|^2\big]|\widetilde u(\omega)|^2,
\end{equation}
where the integrand vanishes whenever the outgoing frequency $\omega-n\Omega$ lies outside the band. For a pair, it is the probability that its total frequency changes by $\pm\Omega$,
\begin{equation}\label{Eq:P2_main}
P^{(2)}_{|n|=1}=\sum_{n=\pm1}\sum_{\nu_1'\nu_2'}\int_{\mathcal B}\mathrm d\omega_1'\int_{\mathcal B}\mathrm d\omega_2'\big|\Phi_n^{\nu_1'\nu_2'}(\omega_1',\omega_2')\big|^2,
\end{equation}
with $\Phi_n^{\nu_1'\nu_2'}(\omega_1',\omega_2')$ the $n$ term of the output wavepacket of Eq.~\eqref{Eq:TwoPhoton_output_wavepacket}. In Fig.~\ref{Fig:TwoPhoton_Omega}(c), we show $P^{(1)}_{|n|=1}$ (blue circles) and $P^{(2)}_{|n|=1}$ (orange squares) in logarithmic scale as a function of $\Omega/J$, for the parameters of Fig.~\ref{Fig:TwoPhoton_Omega}(b). Below $\Omega=2J$, single photons and pairs are converted with similar probabilities, close to $1/2$, since the pair is then converted mainly by the linear term, one photon at a time. Above $\Omega=2J$, $P^{(1)}_{|n|=1}$ vanishes, since a single photon can no longer exchange one quantum with the modulation and remain in the band, whereas $P^{(2)}_{|n|=1}$ remains finite up to $\Omega=4J$. In the conversion window, $2J<\Omega<4J$, the emitter thus converts photon pairs but not single photons. The pair conversion is largest just above $\Omega=2J$, where the closed sidebands lie just outside the band edges, and decreases by three orders of magnitude toward $\Omega=4J$, where the anti-diagonal no longer crosses the region in which both photons propagate. Only a small fraction of the pairs is therefore converted, and the remaining ones leave with their incident total frequency, $n=0$, since the sectors with $|n|\ge 2$ lie outside the two-photon continuum, $|n\Omega|>4J$.

\subsection{Two emitters}\label{Sec:TwoPhoton_N2}
Here, we study the two-photon scattering of two emitters separated by $d$ sites. In particular, we analyze how the relative modulation phase $\Delta\phi$, which already controlled the single-photon reflection in Fig.~\ref{Fig_5:SinglePhoton_N2}(e), also controls how many photon pairs are converted in the two-photon conversion window, $2J<\Omega<4J$, and in which directions they leave. We consider emitters resonant with the band center, $\Delta_0=0$, and take $\Omega=3J$ as in Fig.~\ref{Fig:TwoPhoton_Omega}(b), although we expect similar phenomena in any other configuration in which a converted pair can propagate in the band whereas a converted single photon cannot.

\begin{figure}[t]
	\centering
	\includegraphics[width=\linewidth]{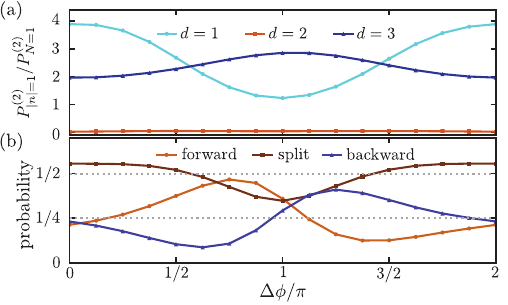}
	\caption{Control of the converted photon pairs by the relative modulation phase $\Delta\phi$ of two emitters. (a) Probability that a pair changes its total frequency by $\pm\Omega$, normalized to that of one emitter, for $d=1,2,3$. (b) Probability that a converted pair leaves forward, split, or backward, normalized to all converted pairs, for $d=1$, with the values $1/4$ and $1/2$ of one emitter (dotted). In both panels, $\Delta_0=0$, $\Omega=3J$, $J=5\Gamma$, $\xi=1$, and $\sigma_\omega=0.1\Gamma$.}
	\label{Fig:TwoPhoton_Collective}
\end{figure}

In the conversion window, the relative phase acts on single photons only through the bound-state coupling of Eq.~\eqref{Eq:Vbs_phase}, as we showed in Sec.~\ref{Sec:SinglePhoton_N2}. For pairs, it also sets the phase with which each emitter converts them, at any separation $d$. Since the sideband $m$ of emitter $j$ carries the factor $e^{im\phi_j}$, a pair that exchanges $n$ quanta with the modulation of the second emitter acquires the factor $e^{in\Delta\phi}$ relative to a pair that exchanges them with the first. Moreover, since a single photon cannot change its frequency in this window, a pair is converted only when both photons scatter off the same emitter, through the non-linear term of Eq.~\eqref{Eq:TwoPhoton_NonLinearScattering}. We then keep only the pairs converted once, since one emitter converts a small fraction of them [Fig.~\ref{Fig:TwoPhoton_Omega}(c)], and neglect the transfer of quanta between the emitters by the bound-state coupling. This is negligible for $d\geq2$ at $\Omega=3J$ and adds higher harmonics in $\Delta\phi$ for $d=1$ (see Appendix~\ref{SecApp:RelativePhase_pairs}). The converted output with $n=\pm1$ is then the sum of two components,
\begin{equation}\label{Eq:Phi_two_components}
	\Phi_{n}^{\nu_1'\nu_2'}\simeq\Phi_{n,1}^{\nu_1'\nu_2'}+e^{in\Delta\phi}\,\Phi_{n,2}^{\nu_1'\nu_2'},
\end{equation}
where $\Phi_{n,j}^{\nu_1'\nu_2'}$ does not depend on $\Delta\phi$, and corresponds to the output of a pair converted by emitter $j$ and scattered elastically by the other. Integrating over the output frequencies as in Eq.~\eqref{Eq:P2_main}, the probability that the pair exchanges $n$ quanta with the modulation and leaves in the directions $\nu_1'\nu_2'$ reads
\begin{equation}\label{Eq:P2_phase}
	P^{(2)}_{n,\nu_1'\nu_2'}(\Delta\phi)\simeq\mathcal P_1+\mathcal P_2+2|I_{12}|\cos{(n\Delta\phi+\zeta_{\nu_1'\nu_2'})}.
\end{equation}
Here,
\begin{equation}\label{Eq:P2_components}
	\begin{split}
		\mathcal P_j&=\int_{\mathcal B}\mathrm d\omega_1'\int_{\mathcal B}\mathrm d\omega_2'\,\big|\Phi_{n,j}^{\nu_1'\nu_2'}(\omega_1',\omega_2')\big|^2,\\
		I_{12}&=\int_{\mathcal B}\mathrm d\omega_1'\int_{\mathcal B}\mathrm d\omega_2'\,\big[\Phi_{n,1}^{\nu_1'\nu_2'}(\omega_1',\omega_2')\big]^*\Phi_{n,2}^{\nu_1'\nu_2'}(\omega_1',\omega_2'),
	\end{split}
\end{equation}
i.e., the probability that emitter $j$ converts the pair and the overlap of the two components, both of which depend on $n$ and on the output directions, and $\zeta_{\nu_1'\nu_2'}=\arg(I_{12})$. This phase contains the propagation phase of the converted pair between the emitters, so that it depends on the separation and on the output directions. In Fig.~\ref{Fig:TwoPhoton_Collective}(a), we show the exact probability that a pair changes its total frequency by $\pm\Omega$, $P^{(2)}_{|n|=1}=\sum_{n=\pm1}\sum_{\nu_1'\nu_2'}P^{(2)}_{n,\nu_1'\nu_2'}$, normalized to its value $P^{(2)}_{N=1}$ for one emitter, as a function of $\Delta\phi$ for $d=1$ (cyan circles), $d=2$ (orange squares), and $d=3$ (blue triangles), with the parameters of Fig.~\ref{Fig:TwoPhoton_Omega}(b). For $d=1$ and $\Delta\phi=0$, two emitters convert almost four times as many pairs as one, the value of two equal components in phase, whereas for $\Delta\phi=\pi$ they convert about as many as one. For $d=2$, the incident photons satisfy the Bragg condition of Sec.~\ref{Sec:SinglePhoton_N2}, so that they excite only the superradiant state of the two emitters, which absorbs and re-emits a resonant pair as a linear system would. The non-linear term, the only one that converts pairs, then nearly vanishes, and the conversion is small for every $\Delta\phi$, since the open sideband carries no modulation phase. For $d=3$, the bound-state coupling is negligible, but the conversion still depends on $\Delta\phi$ through the interference term of Eq.~\eqref{Eq:P2_phase}, and is now largest at $\Delta\phi=\pi$, which shows the dependence of $\zeta_{\nu_1'\nu_2'}$ on the separation.

In order to see where the converted pairs go, in Fig.~\ref{Fig:TwoPhoton_Collective}(b) we separate them by their output directions for $d=1$, and show, as a function of $\Delta\phi$, the fraction of the converted pairs that leave in each of them, $\sum_{n=\pm1}P^{(2)}_{n,\nu_1'\nu_2'}/P^{(2)}_{|n|=1}$. A converted pair can leave forward, with both photons to the right, $\nu_1'\nu_2'=RR$ (orange circles), split, with one photon in each direction, $RL$ and $LR$ (brown squares), or backward, with both photons to the left, $LL$ (blue triangles). The dotted lines are the values $1/4$, $1/2$, and $1/4$ of one emitter, which has the same kernel for the four output channels (Sec.~\ref{Sec:TwoPhoton_N1}) and thus sends the two photons in uncorrelated directions. For two emitters, the momenta of the converted photons enter the propagation phase between the emitters with opposite signs for forward and backward photons, so that the three cases have different phases $\zeta_{\nu_1'\nu_2'}$ in Eq.~\eqref{Eq:P2_phase} and the relative phase steers the converted pairs. They leave preferentially forward for $0<\Delta\phi<\pi$ and preferentially backward for $\pi<\Delta\phi<2\pi$. The relative phase also correlates the directions of the two photons, which tend to leave in opposite directions around $\Delta\phi=0$ and together around $\Delta\phi=\pi$. The fractions are not symmetric under $\Delta\phi\rightarrow-\Delta\phi$, because a mirror reflection of the waveguide, which exchanges the emitters and reverses the sign of $\Delta\phi$, also sends the pair from the right. For a right-propagating pair, $\Delta\phi$ and $-\Delta\phi$ therefore describe a modulation phase that advances along the waveguide with or against the pair, i.e., a traveling-wave modulation, as for the converted single photons of Ref.~\cite{redchenko2023tunable}. This control of the direction has no counterpart for single photons, which are not converted in this window, nor for one emitter, which leaves the two directions uncorrelated, and thus requires two emitters, the modulation, and the finite band.

\section{Applications}\label{Sec:Implementations}
In this section, we harness the understanding developed in Secs.~\ref{Sec:SinglePhoton} and~\ref{Sec:TwoPhoton} to design applications relevant for photonic quantum computing. We first explain in Sec.~\ref{Sec:multi} how the open sidebands of a single emitter modulated by several tones can act as multiple independent photonic channels, which we label as frequency rails, yielding an effective multi-mode waveguide QED scenario. Then, in Sec.~\ref{Sec:Chiral}, we explain how to control the direction in which the emitter decays into each of these channels, and in Sec.~\ref{Sec:Rails} how an emitter can transform a photon propagating in one frequency rail into an arbitrary superposition of two of them, behaving then effectively as a frequency multiplexer. Finally, in Sec.~\ref{Sec:CZ_Gates}, we combine these features to propose two implementations of passive controlled-phase gates between photons propagating in these channels, relaxing some of the hardware requirements of existing proposals~\cite{levy2025passive,levy2026engineering}.

\subsection{Multi-waveguide QED}\label{Sec:multi}

\begin{figure}[t]
	\centering
	\includegraphics[width=\columnwidth]{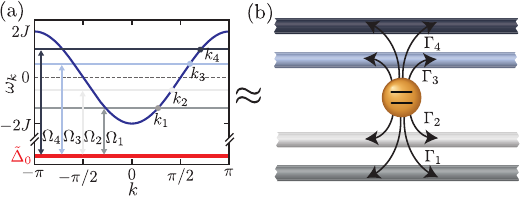}
	\caption{Reconfigurable multi-waveguide QED with frequency-modulated emitters. (a) Dispersion relation of the CCA and the emitter at frequency $\widetilde\Delta_0$ outside the band (red). Each frequency $\Omega_j$ of a modulation with several frequencies lifts one sideband into the band at momentum $k_j$. (b) Each open sideband acts as an independent waveguide, or frequency rail, into which the emitter decays with its own rate $\Gamma_j$.}
	\label{Fig:Multi_waveguides}
\end{figure}

To engineer a multi-waveguide QED configuration, the first ingredient is an emitter that couples to the waveguide only through its sidebands. To this end, we place the dressed emitter frequency $\widetilde\Delta_0=\Delta_0+\delta_{\rm L}$, outside the band, $|\widetilde\Delta_0|>2J$, where $\delta_{\rm L}$ is the Lamb shift induced by the closed sidebands from Eq.~\eqref{EqApp:Lamb_shift}. Without modulation, the emitter then does not decay, and the photons in the band propagate unperturbed. Turning on the modulation lifts some of its sidebands into the band and thus connects the emitter to the propagating photons. In Fig.~\ref{Fig:Multi_waveguides}(a), we sketch this configuration by plotting the dispersion relation of the waveguide (blue), the emitter frequency $\widetilde\Delta_0$ below the band (red), and four sidebands (horizontal lines), each lifted into the band by one frequency component $\Omega_j$ of the modulation, where it is resonant with the photons of momentum $k_j$. In Appendix~\ref{SecApp:Sideband}, we show that, when these sidebands are resolved, the modulated emitter behaves as an emitter coupled to several independent waveguides, one per open sideband, as we sketch in Fig.~\ref{Fig:Multi_waveguides}(b). Each of them has its own decay rate $\Gamma_j$ and momentum $k_j$, both of which the modulation sets in situ. We call these channels frequency rails, as in frequency-bin photonics~\cite{lukens2017frequency}, and note that a band of width $4J$ holds at most about $4J/\Omega+1$ of them for a modulation of fundamental frequency $\Omega$. One waveguide with modulated emitters can therefore provide a reconfigurable version of multi-waveguide QED~\cite{zhou2013quantum,cheng2016single,poudyal2020collective}.

\subsection{Chiral emission}\label{Sec:Chiral}

We now explain how to make the emission into one of these frequency rails chiral, i.e., directed to only one side of the waveguide~\cite{lodahl2017chiral}. We show two methods: emitters coupled to the waveguide at two points, as in superconducting circuits~\cite{kannan2023demand,joshi2023resonance,yang2026many}, which we discuss in Sec.~\ref{Sec:Chirality_Tone}, and pairs of local emitters coupled coherently through their closed sidebands, which we discuss in Sec.~\ref{Sec:Molecule}.

\subsubsection{Chirality from non-local couplings}\label{Sec:Chirality_Tone}
\begin{figure}[t]
	\centering
	\includegraphics[width=\columnwidth]{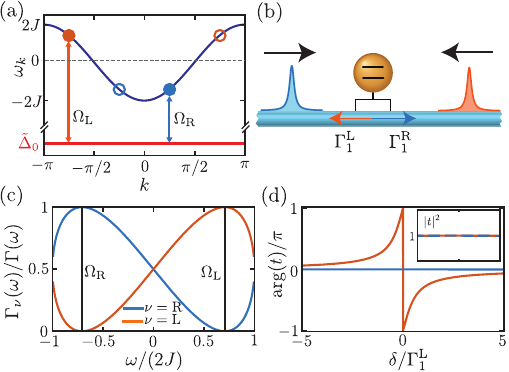}
	\caption{Modulation-controlled chirality of a two-leg giant emitter. (a) Dispersion relation $\omega_k$, emitter frequency $\widetilde\Delta_0$ (red), and modulation frequencies $\Omega_{\mathrm{R,L}}=5.5J \mp \sqrt{2}J$, which place the open sideband $m=1$ at $\omega=\mp \sqrt{2}J$. Filled circles mark the modes into which the emitter emits, to the right for $\Omega_{\rm R}$ (blue) and to the left for $\Omega_{\rm L}$ (orange), while open circles of the same color mark the dark modes in the opposite direction. (b) Two-leg giant emitter, which emits to the right for $\Omega_{\rm R}$ and to the left for $\Omega_{\rm L}$. (c) Fraction of the emission to the right (blue) and to the left (orange) as a function of the frequency of the open sideband, with the frequencies reached by $\Omega_{\mathrm{R, L}}$ (vertical lines). (d) Exact transmission phase for $\Omega_{\rm L}$ of a left-propagating photon (orange) and for a right-propagating photon (blue) as a function of its detuning $\delta$ from the sideband, in units of $\Gamma^{\rm L}_1$, with $|t|^2=1$ for both (inset). In all panels, $d_g=2$, $\phi_g=-\pi/2$, $\xi=1$, $\widetilde\Delta_0=-5.5J$, and $J=10\Gamma_0$.}
	\label{Fig:Tone_direction}
\end{figure}

To engineer chiral emission it is enough to consider emitters coupled to the CCA at two sites, $x_j\mp d_g/2$, with amplitudes $(g/\sqrt2)e^{\mp i\phi_g/2}$, so that $g(k)=\sqrt2g\cos{[(kd_g+\phi_g)/2]}$~\cite{kockum2014designing,ramos2016non,kockum2018decoherence,kannan2020waveguide,kockum2021quantum,wang2021tunable,soro2022chiral,yang2026many,levy2026engineering}. Since right- and left-propagating photons of frequency $\omega$ have opposite momenta, $\pm k(\omega)$, the decay rates of Eq.~\eqref{eq:Gamma_def} into the two directions differ,
\begin{equation}\label{Eq:GiantRates}
    \Gamma_{\rm R/L}(\omega)=\frac{\Gamma_{\rm loc}(\omega)}{2}\left\{1+\cos{[k(\omega)d_g\pm\phi_g]}\right\},
\end{equation}
where $\Gamma_{\rm loc}(\omega)$ is the total decay rate of a locally coupled emitter with the same $g$. An emitter whose only open sideband is $m=1$, at frequency $\omega_1=\widetilde\Delta_0+\Omega$ and momentum $k_1=k(\omega_1)$, then decays into each direction with rate $\Gamma^{\rm R/L}_1=J_1^2(\xi)\Gamma_{\rm R/L}(\omega_1)$, and emits only to the right or only to the left when, respectively, $k_1d_g\mp\phi_g=(2p+1)\pi$, with $p$ an integer. The direction of emission thus depends on the momentum of the open sideband, which the modulation frequency sets. In Fig.~\ref{Fig:Tone_direction}, we illustrate this control for $d_g=2$, $\phi_g=-\pi/2$, and $\widetilde\Delta_0=-5.5J$. In Fig.~\ref{Fig:Tone_direction}(a), we plot the dispersion relation together with the two modulation frequencies $\Omega_{\rm R/L}=5.5J\mp\sqrt2J$, which place the open sideband at $k_1=\pi/4$ and $3\pi/4$, which corresponds to the emitter only producing photons propagating to the right and to the left, respectively [see Fig.~\ref{Fig:Tone_direction}(b)]. In Fig.~\ref{Fig:Tone_direction}(c), we plot the fractions $\Gamma_{\nu}(\omega)/[\Gamma_{\rm R}(\omega)+\Gamma_{\rm L}(\omega)]$ emitted to the right (blue) and to the left (orange) as a function of the frequency $\omega$ of the open sideband, which reach one only at the two frequencies $\omega_1=\mp\sqrt2J$ selected by $\Omega_{\rm R/L}$ (vertical lines).

Since all its other sidebands are closed, the emitter in this case acts as a static emitter chirally coupled to the waveguide, with a direction chosen by the modulation frequency. In Fig.~\ref{Fig:Tone_direction}(d), we confirm this behavior with the exact scattering formalism of Sec.~\ref{Sec:SinglePhoton} for $\Omega_{\rm L}$, $\xi=1$, and $J=10\Gamma_0$. Here, we plot the phase of the elastic transmission amplitude, $\arg(t^{(0)})$, of a left-propagating photon (orange) and a right-propagating one (blue), as a function of its detuning from the open sideband, and the corresponding probabilities $|t^{(0)}|^2$ (inset). Consequently, a photon that travels in the emission direction is fully transmitted and acquires a phase $\pi$ on resonance, whereas a photon that travels in the opposite direction passes unaffected. With two modulation frequencies, the same emitter can be chiral on two frequency rails at once, as we show in Sec.~\ref{Sec:Rails}.

\begin{figure}[t]
	\centering
	\includegraphics[width=\columnwidth]{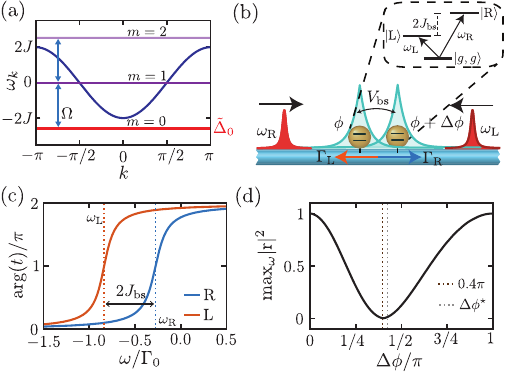}
	\caption{Chiral bound-state molecule from closed sidebands. (a) Sidebands of the emitters for $\widetilde \Delta_0\approx -\Omega$ (red), with the open sidebands $m=1$ at the band center and the closed sidebands $m=0$ and $m=2$ just outside the band. (b) Two locally coupled emitters with modulation phases $\phi$ and $\phi+\Delta\phi$ couple through the bound-state exchange of their closed sidebands, and at $\Delta\phi^\star$ the transition at $\omega_{\rm R}$ emits only to the right and that at $\omega_{\rm L}$ only to the left. (c) Exact transmission phase $\arg{(t)}$ as a function of the photon frequency at $\Delta\phi=0.4\pi$, R (blue) for a right-propagating photon and L (orange) for a left-propagating photon, with $\omega_{\rm R}$ and $\omega_{\rm L}$ (dotted lines). (d) Maximal elastic reflection probability over frequency, $\max_\omega|r|^2$, of a right-propagating photon as a function of $\Delta\phi$, with the phase $\Delta\phi = 0.4 \pi$ of (c) (brown dotted) and the lowest-order $\Delta\phi^\star$ of Eq.~\eqref{Eq:Chiral_phase} (gray dotted). In (c) and (d), $J=10\Gamma_0$, $\Omega=2.2J$, $\Delta_0=-\Omega$, $\xi=1$, and $d=1$.}
	\label{Fig:Chiral_molecule}
\end{figure}

\subsubsection{Chirality from closed sidebands}\label{Sec:Molecule}
We now show how to obtain chirality without non-local couplings, using two local emitters coupled through their closed sidebands. We take the two emitters of Sec.~\ref{Sec:SinglePhoton_N2} at neighboring sites, $d=1$, modulated at the same frequency with relative phase $\Delta\phi$, but now place them below the band, $\widetilde\Delta_0\simeq-\Omega$, with $\Omega$ slightly above $2J$. As we show in Fig.~\ref{Fig:Chiral_molecule}(a), the open sideband $m=1$ then lies at the band center, whereas the closed sidebands $m=0$ and $m=2$ lie just outside the band, at $\mp\Omega$. At the band center, the resonant momentum is $k(0)=\pi/2$, so that the two emitters lie a quarter of a wavelength apart, and their emission interferes constructively in one direction and destructively in the other. After absorbing the phase of the open sideband of the second emitter into its operator (see Appendix~\ref{SecApp:RelativePhase}), the state $|{\rm R}\rangle=(|g,e\rangle-i|e,g\rangle)/\sqrt{2}$ emits only to the right and $|{\rm L}\rangle=(|g,e\rangle+i|e,g\rangle)/\sqrt2$ only to the left, each with the rate $\Gamma_1=J_1^2(\xi)\Gamma_0$ of the open sideband. The same states appear for two static qubits connected by an additional coupler~\cite{kannan2023demand,joshi2023resonance}, whose role is played here by the closed sidebands.

The states $|{\rm R}\rangle$ and $|{\rm L}\rangle$ are eigenstates of the pair of emitters only if the coupling between the emitters, $H_{12}=\langle e,g|\hat{\mathbf{H}}_{\rm eff}|g,e\rangle$, is purely imaginary, since its real part mixes them and thus reflects the photon, whereas its imaginary part only shifts their energies in opposite directions. To lowest order in the closed sidebands, we obtain (see Appendix~\ref{SecApp:RelativePhase}),
\begin{equation}\label{Eq:H12_molecule}
	H_{12}=\frac{\Gamma_1}{2}-V_0J_0^2(\xi)e^{i\Delta\phi},
\end{equation}
with $V_0=J\Gamma_0e^{-1/\lambda}/\sqrt{\Omega^2-4J^2}$ and $\lambda$ the localization length of Sec.~\ref{Sec:SinglePhoton_N2}. The first term is the real coupling through the open sideband, as for odd separations in Sec.~\ref{Sec:SinglePhoton_N2}, and the second is the bound-state exchange through the closed sideband $m=0$, which has the largest weight. The bound-state exchange thus cancels the real part of $H_{12}$ at the relative phase
\begin{equation}\label{Eq:Chiral_phase}
	\cos{(\Delta\phi^\star)}=\frac{\Gamma_1}{2V_0J_0^2(\xi)},
\end{equation}
which exists only if $2V_0J_0^2(\xi)\geq\Gamma_1$, i.e., for $\Omega$ close enough to $2J$, since the bound states shrink as $\Omega$ grows. At $\Delta\phi^\star$, the imaginary part of $H_{12}$ splits the two states, $\omega_{\rm R}-\omega_{\rm L}\simeq2V_0J_0^2(\xi)\sin{(\Delta\phi^\star)}\equiv2J_{\rm bs}$. The pair thus forms a bound-state molecule, i.e., a chiral emitter made of local emitters only, with one transition per direction, as we sketch in Fig.~\ref{Fig:Chiral_molecule}(b). We confirm this picture with the exact scattering formalism for $J=10\Gamma_0$, $\Omega=2.2J$, and $\xi=1$. In Fig.~\ref{Fig:Chiral_molecule}(c), we plot the phase of the elastic transmission amplitude as a function of the photon frequency at $\Delta\phi=0.4\pi$, for a right- (blue) and left-propagating (orange) photon. Each phase winds by $2\pi$ through a single resonance, at $\omega_{\rm R}$ and $\omega_{\rm L}$ (dotted lines), respectively, as expected for a chiral emitter. In Fig.~\ref{Fig:Chiral_molecule}(d), we plot the largest elastic reflection probability over frequency, $\max_\omega|r^{(0)}|^2$, of a right-propagating photon as a function of $\Delta\phi$, which vanishes close to the lowest-order $\Delta\phi^\star\simeq0.42\pi$ of Eq.~\eqref{Eq:Chiral_phase} (dotted line).

The molecule also inherits a selection rule that we use in Sec.~\ref{Sec:CZ_counter}. A second photon traveling in the same direction as the first can reach the doubly excited state $|e,e\rangle$. For a photon traveling in the opposite direction, however, the two paths from $|{\rm R}\rangle$ to $|e,e\rangle$, through the excitation of either emitter, interfere destructively, $\langle e,e|S_{\rm L}^+|{\rm R}\rangle=0$ with $S^+_{\rm R/L}=(\sigma_2^+\mp i\sigma_1^+)/\sqrt2$, and likewise for $|{\rm L}\rangle$ and a photon traveling to the right. For counter-propagating photons, as depicted in Fig.~\ref{Fig:Chiral_molecule}(b), the molecule is thus a V system, i.e., a three-level emitter with a ground state and two excited states that cannot be occupied at the same time, as in the three-level emitters and transmon molecules of Refs.~\cite{schrinski2021passive,levy2026engineering}.

\begin{figure}[t]
	\centering
	\includegraphics[width=\linewidth]{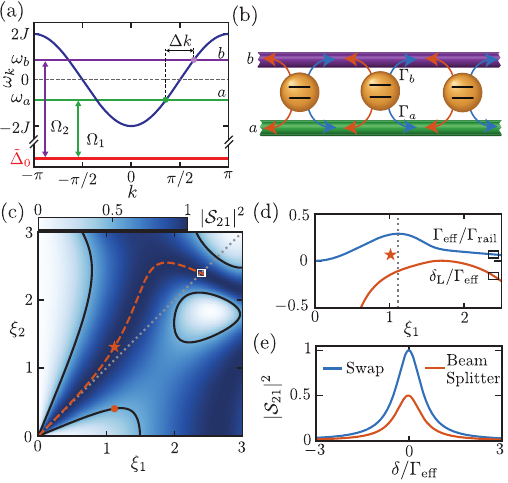}
	\caption{Frequency rails and multiplexer. (a) Two commensurate modulation frequencies, $\Omega_1$ (green) and $\Omega_2=2\Omega_1$ (purple), lift two sidebands of the emitter at $\widetilde\Delta_0$ into the band, rail $a$ at $\omega_a=-\omega_s$ and rail $b$ at $\omega_b=\omega_s$, whose right-propagating momenta differ by $\Delta k$. (b) In the sideband-resolved regime, the rails act as two independent waveguides, into which every emitter decays with rates $\Gamma_a$ and $\Gamma_b$, to the left (orange) and to the right (blue). (c) Exact conversion probability $|\mathcal S_{21}|^2$ from rail $a$ to rail $b$ of one giant emitter at the dressed resonance as a function of the modulation depths $\xi_1$ and $\xi_2$, with $|\mathcal S_{21}|^2=1/2$ (solid black), equal modulation depths (dotted gray), and the curve of complete swap, $|\mathcal S_{21}|^2=1$ (dashed orange). The star, circle, and square mark the working point of the CZ gate, its beam splitter, with $|\alpha_{m_2}|/|\alpha_{m_1}|=\sqrt2-1$, and the swap with equal modulation depths, respectively. (d) Rail fraction $\Gamma_{\rm eff}/\Gamma_{\rm rail}$ (blue) and closed-sideband Lamb shift $\delta_{\rm L}/\Gamma_{\rm eff}$ (orange), along the curve of complete swap, with the working point (star) and the swap with equal modulation depths (squares). (e) Conversion probability $|\mathcal S_{21}|^2$ at the working point (swap) and at the beam splitter as a function of the detuning $\delta$ from the dressed resonance. In (c)-(e), $d_g=3$, $\phi_g=-\pi/2$, $\omega_s=\sqrt3J$, $\Omega=2\omega_s$, $\widetilde\Delta_0=-3\omega_s$, and $J=10\Gamma_0$.}
	\label{Fig_sideband_multiplex}
\end{figure}

\subsection{Frequency multiplexing}\label{Sec:Rails}
We now show how a modulated emitter converts a photon propagating in one frequency rail into an arbitrary superposition of two rails, i.e., how it acts as a frequency multiplexer, which can also be used as single-qubit photonic gates in a dual-rail encoding. For that, the emitter needs two open sidebands, $m_1$ and $m_2$, which define the rails $a$ and $b$, with independently tunable couplings. A single-frequency modulation cannot provide them, since its modulation depth sets both weights at once, $|\alpha_{m_{1,2}}|=|J_{m_{1,2}}(\xi)|$. We therefore use a modulation with two frequencies that are multiples of a common one, $\Omega_{1,2}=\mu_{1,2}\Omega$, with $\mu_1$ and $\mu_2$ coprime positive integers~\cite{poertner2020validity},
\begin{equation}\label{Eq:twotone}
	f(t)=A_1\sin{(\Omega_1t+\phi_1)}+A_2\sin{(\Omega_2t+\phi_2)},
\end{equation}
where the indices now label the two modulation frequencies of one emitter, with depths $\xi_{1,2}=A_{1,2}/\Omega_{1,2}$. An emitter that exchanges $p_1$ quanta with the first frequency and $p_2$ with the second contributes to the sideband $m=\mu_1p_1+\mu_2p_2$ with amplitude $(-i)^{p_1+p_2}J_{p_1}(\xi_1)J_{p_2}(\xi_2)e^{i(p_1\phi_1+p_2\phi_2)}$, and all such processes add coherently to give $\alpha_m$. For the rails $m_1=\mu_1$ and $m_2=\mu_2$, the leading processes exchange one quantum with one of the two frequencies, so that
\begin{equation}\label{Eq:RailCoeffs}
	\alpha_{m_1}\simeq-iJ_1(\xi_1)J_0(\xi_2)e^{i\phi_1},\quad \alpha_{m_2}\simeq-iJ_1(\xi_2)J_0(\xi_1)e^{i\phi_2},
\end{equation}
i.e., each modulation frequency sets the weight and the phase of one rail. As we show in Fig.~\ref{Fig_sideband_multiplex}(a), we place the rails symmetrically about the band center, $\widetilde\Delta_0+\Omega_{1,2}=\omega_{a,b}=\mp\omega_s$, with all other sidebands closed. The two rails then have the same density of states, so that the emitter decays into them with rates $\Gamma_{a,b}=|\alpha_{m_{1,2}}|^2\Gamma_{\rm rail}$, with constant $\Gamma_{\rm rail}=\Gamma(\pm\omega_s)$ for both rails, and total rate $\Gamma_{\rm eff}=\Gamma_a+\Gamma_b$. If the rails are resolved, $\Omega\gg\Gamma_{\rm eff}$, they act as the two independent waveguides of Fig.~\ref{Fig_sideband_multiplex}(b) (Appendix~\ref{SecApp:Sideband}), and a photon resonant with rail $a$ excites the emitter, which can re-emit it into rail $b$.

A local emitter splits every re-emission between both directions, so that it converts at most half of the photon. Complete conversion requires an emitter that is chiral on both rails at once. The molecule of Sec.~\ref{Sec:Molecule} cannot provide it, since it is chiral only at the band center, so that we use the giant emitters of Sec.~\ref{Sec:Chirality_Tone}. There, each modulation frequency selected one direction, whereas here the emitter must emit to the right on both rails. The two rails have momenta $k_{a,b}=\pi/2\mp\Delta k/2$, with $\Delta k=2\arcsin{(\omega_s/2J)}$, and both satisfy the condition for emission to the right only if $\Delta k\,d_g$ is a multiple of $2\pi$ and $d_g$ is odd. Since $\Delta k<\pi$ is inside the band, legs on neighboring sites, $d_g=1$, are perfectly chiral on at most one rail~\cite{yang2026many}. We thus take $d_g=3$, with $\phi_g=-\pi/2$ and $(\mu_1,\mu_2)=(1,2)$, which gives $\Delta k=2\pi/3$, $\omega_s=\sqrt3J$, $\Omega=2\omega_s$, and $\widetilde\Delta_0=-3\omega_s$, so that the sidebands lie at $(2m-3)\omega_s$ and only $m=1,2$ are open. For such a lossless chiral emitter, the scattering matrix between the two rails at resonance, whose element $\mathcal S_{ji}$ corresponds to the amplitude for a photon incident in rail $i$ to leave in rail $j$, with $1\equiv a$ and $2\equiv b$, is
\begin{equation}\label{Eq:2x2Rotation}
	\mathcal S=\begin{pmatrix}\cos{(\vartheta/2)}&-e^{i\varphi}\sin{(\vartheta/2)}\\-e^{-i\varphi}\sin{(\vartheta/2)}&-\cos{(\vartheta/2)}\end{pmatrix},
\end{equation}
with $\cot{(\vartheta/4)}=|\alpha_{m_2}|/|\alpha_{m_1}|$ and $\varphi=\arg{(\alpha_{m_2})}-\arg{(\alpha_{m_1})}$. The modulation thus reconfigures the multiplexer in situ: the ratio of the two weights fixes the mixing angle $\vartheta$, their relative phase the conversion phase $\varphi$, and their sum the bandwidth $\Gamma_{\rm eff}$. Equal weights give a complete frequency swap, $\vartheta=\pi$, whereas $|\alpha_{m_2}|/|\alpha_{m_1}|=\sqrt2\pm1$ gives a balanced beam splitter.

To go beyond the lowest order of Eq.~\eqref{Eq:RailCoeffs}, we compute the probability that a right-propagating photon in rail $a$, with detuning $\delta$ from the rail frequency $\omega_a$, leaves to the right in rail $b$. We obtain it from the exact scattering matrix of Eq.~\eqref{Eq:Single_Scattering_n}, $|\mathcal S_{21}|^2=|\mathcal S^{(m_1-m_2)}_{RR}(\omega_a+\delta)|^2$, for $J=10\Gamma_0$ and $\phi_1=\phi_2=0$. In Fig.~\ref{Fig_sideband_multiplex}(c), we plot it at resonance, $\delta=0$, as a function of $\xi_1$ and $\xi_2$, together with the curves of complete swap, $|\mathcal S_{21}|^2=1$ (dashed orange), and of balanced splitting, $|\mathcal S_{21}|^2=1/2$ (black). To lowest order, the complete swap occurs for $\xi_1=\xi_2$ (dotted grey line), but higher-order processes bend its curve away from this diagonal. In Fig.~\ref{Fig_sideband_multiplex}(d), we plot, along the curve of complete swap, the fraction of the sideband weight that goes into the rails, $\Gamma_{\rm eff}/\Gamma_{\rm rail}=|\alpha_{m_1}|^2+|\alpha_{m_2}|^2$ (blue), and the Lamb shift of the closed sidebands in units of $\Gamma_{\rm eff}$ (orange). The rest of the weight sits in the closed sidebands, which emit no photons and only shift the emitter frequency by $\delta_{\rm L}$, so that no photon is lost and the rail fraction only sets the bandwidth. The rail fraction is largest at $(\xi_1,\xi_2)\simeq(1.12,1.31)$ (star), where it is about four times larger than at the swap with equal depths (square). We take this point as the swap of the gates of Sec.~\ref{Sec:CZ_Gates}, and obtain their beam splitter by lowering $\xi_2$ at the same $\xi_1$ (circle). In Fig.~\ref{Fig_sideband_multiplex}(e), we plot $|\mathcal S_{21}|^2$ as a function of $\delta$ at both points, which are Lorentzians of width $\Gamma_{\rm eff}$ that reach $1$ and $1/2$ at resonance. 

\subsection{Photonic CZ gates}\label{Sec:CZ_Gates}
Here, we combine the previous ingredients to build passive controlled-Z (CZ) gates between two photonic qubits, relaxing some of the hardware requirements of the proposals with static chiral emitters of Refs.~\cite{levy2025passive,levy2026engineering}. As in those proposals, each qubit is a propagating photonic mode, $a$ or $b$, that holds $n_{a,b}=0$ or $1$ photons, and the gate implements $|n_an_b\rangle\mapsto(-1)^{n_an_b}|n_an_b\rangle$, i.e., the photons acquire a phase $\pi$ only when both are present. Here, the two modes are either two propagation directions or two frequency rails. To implement the gate, we send the photons through an array of $N$ chirally coupled emitters, and denote the output by $|\psi^{(a)}_{\rm out}(N)\rangle$ or $|\psi^{(b)}_{\rm out}(N)\rangle$ for one photon in mode $a$ or $b$, and by $|\psi^{(ab)}_{\rm out}(N)\rangle$ for one photon in each mode. We compare them with the ideal outputs $|\psi^{(a)}_{\rm id}\rangle$ and $|\psi^{(b)}_{\rm id}\rangle$, i.e., the input wave packets with the transmission phase and the group delay of the array at their central frequency~\cite{levy2025passive}, and with their product $|\psi^{(ab)}_{\rm id}\rangle$, i.e., the output of two photons that do not interact. Therefore, an ideal gate gives $\langle\psi^{(ab)}_{\rm id}|\psi^{(ab)}_{\rm out}\rangle=-1$, i.e., a phase $\pi$ with respect to the product of the single-photon outputs, without inelastic scattering that would entangle the two photons spectrally. More generally, we can quantify the gate by the fidelity for an equal superposition of the four logical states,
\begin{equation}\label{Eq:FCZ}
	\begin{split}
		\mathcal F_{\rm CZ}(N)=\frac{1}{16}\big|1&+\langle\psi^{(a)}_{\rm id}|\psi^{(a)}_{\rm out}(N)\rangle+\langle\psi^{(b)}_{\rm id}|\psi^{(b)}_{\rm out}(N)\rangle\\
			&-\langle\psi^{(ab)}_{\rm id}|\psi^{(ab)}_{\rm out}(N)\rangle\big|^2,
	\end{split}
\end{equation}
which is $\mathcal F_{\rm CZ}=1$ for the ideal gate and $\mathcal F_{\rm CZ}=1/4$ if the photons do not interact.  In particular, we consider two implementations, for counter- and co-propagating photons discussed in Secs.~\ref{Sec:CZ_counter} and~\ref{Sec:coCZ}, respectively.

\begin{figure}[t]
	\centering
	\includegraphics[width=\linewidth]{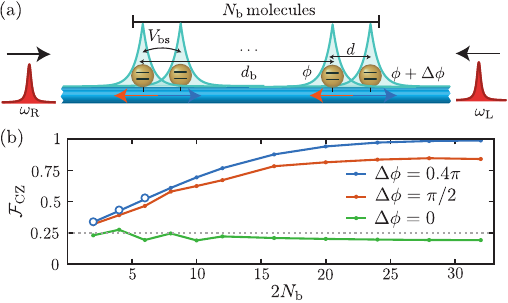}
	\caption{Counter-propagating passive CZ gate protocol. (a) Array of $N_{\rm b}$ molecules $d_{\rm b}$ sites apart, each made of two emitters $d$ sites apart with modulation phases $\phi$ and $\phi+\Delta\phi$, coupled through the bound-state exchange of their closed sidebands. At $\Delta\phi^\star$, the transition of each molecule at $\omega_{\rm R}$ emits only to the right and that at $\omega_{\rm L}$ only to the left. Right-propagating photons at $\omega_{\rm R}$ and left-propagating photons at $\omega_{\rm L}$ cross the array. (b) Fidelity $\mathcal F_{\rm CZ}$ as a function of the number of emitters $2N_{\rm b}$ in the sideband-resolved model for the chiral phase $\Delta\phi=0.4\pi$, close to $\Delta\phi^\star$ (blue), $\pi/2$ (orange), and $0$ (green), and from the exact Floquet scattering for $\Delta\phi=0.4\pi$ (open circles), with the value $1/4$ of a linear array (dotted). In all panels, $J=10\Gamma_0$, $\Omega=2.2J$, $\Delta_0=-\Omega$, $\xi=1$, $d=1$, $d_{\rm b}=12$, and Gaussian pulses of width $\sigma_\omega=0.05\Gamma_1$.}
	\label{Fig:CZ_counter}
\end{figure}

\subsubsection{Counter-propagating CZ gate}\label{Sec:CZ_counter}

The first implementation follows the proposal of Refs.~\cite{schrinski2021passive,levy2026engineering} for counter-propagating photons, i.e., one propagating to the right and the other to the left. It requires two ingredients. The first is an array of V systems in which each photon propagates chirally through its own transition, so that, alone, it crosses every emitter without reflection and acquires a phase $\pi$. The second is that a V system cannot absorb both photons at once, so that a pair that meets in the same emitter does not acquire the product of the single-photon phases. Since the photons travel in opposite directions, they pass through each other inside the array, and every part of one wave packet meets the whole of the other. This crossing gives the pair a conditional phase $\pi$ that is the same for all frequency components. Part of the photon pair, however, is scattered inelastically, and a long array is needed mainly to suppress this inelastic part. The bound-state molecule of Sec.~\ref{Sec:Molecule} provides both ingredients with local emitters only: its transitions at $\omega_{\rm R}$ and $\omega_{\rm L}$ are chiral in opposite directions at the relative phase $\Delta\phi^\star$, and its selection rule forbids the absorption of two counter-propagating photons. As we sketch in Fig.~\ref{Fig:CZ_counter}(a), we thus consider an array of $N_{\rm b}$ molecules, i.e., $N=2N_{\rm b}$ emitters, and send one pulse from the left at $\omega_{\rm R}$ and one from the right at $\omega_{\rm L}$, which enter the array at the same time. We take the parameters of Fig.~\ref{Fig:Chiral_molecule}, i.e., $J=10\Gamma_0$, $\Omega=2.2J$, $\xi=1$, and $\Delta\phi=0.4\pi$, close to $\Delta\phi^\star$, and Gaussian pulses much narrower than the transitions, $\sigma_\omega=0.05\Gamma_1$. We separate the molecules by $d_{\rm b}=12$ sites, for which the bound-state exchange between different molecules is negligible, so that each photon meets the molecules one after the other.

In Fig.~\ref{Fig:CZ_counter}(b), we plot the fidelity $\mathcal F_{\rm CZ}$ of Eq.~\eqref{Eq:FCZ} as a function of the number of emitters, $N=2N_{\rm b}$, obtained with the sideband-resolved model of Appendix~\ref{SecApp:Sideband} for $\Delta\phi=0.4\pi$ (blue), $\pi/2$ (orange), and $0$ (green), and with the exact two-photon Floquet scattering for $\Delta\phi=0.4\pi$ and up to $N_{\rm b}=3$ (open circles). The exact results agree with the sideband-resolved model where both are available. At $\Delta\phi=0.4\pi$, the fidelity increases monotonically with the length of the array, exceeds $0.94$ for $N=20$ emitters, and reaches $0.99$ for $N=32$. Away from the chiral phase, the fidelity drops, as expected. At $\Delta\phi=\pi/2$, where the bound-state exchange no longer cancels the real part of $H_{12}$ and the molecules reflect, $\mathcal F_{\rm CZ}$ saturates below $0.85$, and at $\Delta\phi=0$ it stays close to the value $1/4$ of non-interacting photons (gray dotted line).

\begin{figure}[t]
	\centering
	\includegraphics[width=\linewidth]{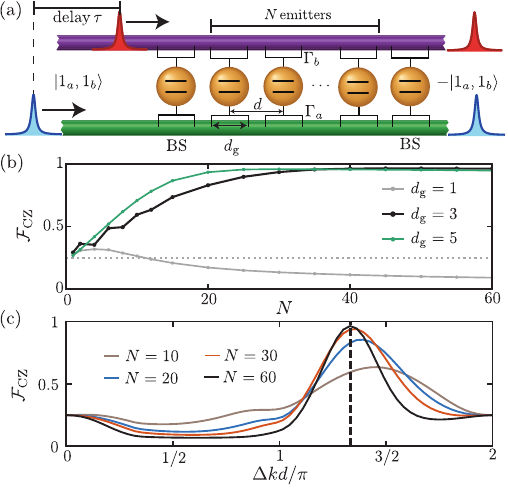}
	\caption{Co-propagating passive CZ gate protocol. (a) Sketch of the protocol with rails $a$ (green) and $b$ (purple). The photon in rail $a$ is delayed by $\tau$, and both photons cross a beam splitter (BS), an array of $N$ giant emitters with leg spacing $d_g$ and centers $d$ sites apart, and a second beam splitter. (b) Fidelity $\mathcal F_{\rm CZ}$ in the sideband-resolved model as a function of the array size for $d_g=3$ ($d=5$, $\omega_s=\sqrt3J$) and $d_g=5$ ($d=11$, $\omega_s=2J\sin{(\pi/5)}$), both perfectly chiral on the rails, to the right and to the left, respectively, and for $d_g=1$ ($d=12$, $\omega_s=2J\sin{(3\pi/16)}$), whose backward emission acts as a loss, with the value $1/4$ of a linear array (dotted). (c) Fidelity $\mathcal F_{\rm CZ}$ as a function of the rail phase $\Delta kd$, obtained by varying $\Delta k$ from $2\pi/5$ to $4\pi/5$ at fixed $d=5$, for $N=10$, $20$, $30$, and $60$, with the backward emission included as a loss and the working phase $4\pi/3$ (dashed). Unless stated otherwise, $d_g=3$, $\phi_g=-\pi/2$, $d=5$, $\omega_s=\sqrt3J$, Gaussian pulses of width $\sigma_\omega=0.05\Gamma_{\rm eff}$, $J=10\Gamma_0$, and the working point of Fig.~\ref{Fig_sideband_multiplex}, $(\xi_1,\xi_2)\simeq(1.12,1.31)$, with $\Gamma_{\rm eff}\simeq0.58\Gamma_0$.}
	\label{Fig:CZ_fidelity}
\end{figure}
\subsubsection{Co-propagating CZ gate}\label{Sec:coCZ}
The second implementation follows the proposal of Ref.~\cite{levy2025passive} for co-propagating photons. It requires an array of two-level emitters, $d$ sites apart, that couple chirally and with equal rates to two channels, $a$ and $b$, whose momenta differ by $\Delta k$. At resonance, such an array has two propagating modes, the symmetric and antisymmetric superpositions of the two channels, whose group velocities differ by an amount set by the multi-mode phase difference $\Delta kd$, defined modulo $2\pi$. The protocol, which we sketch in Fig.~\ref{Fig:CZ_fidelity}(a), then has three steps. First, the photon in channel $a$ is delayed, and a balanced beam splitter maps it onto the fast mode and the photon in channel $b$ onto the slow one. Second, the fast photon overtakes the slow one inside the array, where the saturation of the emitters, which cannot absorb both photons, imprints the conditional phase $\pi$. Third, a second beam splitter maps the two modes back onto the channels. For ideal chiral emitters, the gate works best in broad windows of $\Delta kd$ around $\pi/2$ and $3\pi/2$, where the difference between the group velocities of the two modes is maximal. For the latter $\Delta kd$, the fast and slow modes exchange their roles.

Here, every element of the protocol is the modulated giant emitter of Sec.~\ref{Sec:Rails}: the channels are its two frequency rails, the emitters of the array sit at the swap working point of Fig.~\ref{Fig_sideband_multiplex}, where they couple with equal rates to both rails, and the two beam splitters sit at its balanced point with $|\alpha_{m_2}|/|\alpha_{m_1}|=\sqrt2-1$, which maps the delayed photon in rail $a$ onto the fast mode. Three constraints fix the remaining parameters. First, perfect chirality on both rails requires $\Delta k=2\pi/d_g$ with odd $d_g$, so that the phase difference $\Delta kd$ is a multiple of $2\pi/d_g$ and never equals $\pi/2$ or $3\pi/2$ exactly. We thus give up the optimal phases of Ref.~\cite{levy2025passive} to keep perfect chirality. For non-perfect chirality, the left-propagating modes act as a decay channel and thus as a source of imperfection of the gate that grows with the array length~\cite{levy2025passive}. Second, unlike two physical waveguides, the closed sidebands also couple the emitters coherently through their bound states, so that the legs of neighboring emitters must neither interleave, $d>d_g$, nor sit on neighboring sites. For $d_g=3$, we take $d=5$, which leaves one empty site between them and gives $\Delta kd=10\pi/3\equiv4\pi/3$, within the window around $3\pi/2$. Third, the beam splitters and the emitters of the array have different Lamb shifts, as we show in Fig.~\ref{Fig_sideband_multiplex}(d), so that their bare frequencies must be tuned to a common dressed resonance.

In Fig.~\ref{Fig:CZ_fidelity}(b), we plot the fidelity $\mathcal F_{\rm CZ}$ of Eq.~\eqref{Eq:FCZ} as a function of the number of emitters $N$, obtained with the sideband-resolved model of Appendix~\ref{SecApp:Sideband} for Gaussian pulses of width $\sigma_\omega=0.05\Gamma_{\rm eff}$ and three geometries, $d_g=3$ (black), $d_g=5$ (green), and $d_g=1$ (gray). For the working geometry, $d_g=3$, the fidelity grows with the array size, exceeds $0.9$ for $N\gtrsim26$, and saturates at $0.97$. The geometry with $d_g=5$ and $d=11$, which is also perfectly chiral on both rails, behaves similarly and saturates at $0.96$. Emitters with legs on neighboring sites, $d_g=1$, in contrast, cannot be chiral on both rails at once, and their emission to the left removes photons from the rails at every emitter. Their fidelity never exceeds $1/3$ and falls below the value $1/4$ of non-interacting photons (dotted line) for longer arrays, even at the optimal phase difference $\pi/2$, obtained for $d=12$ and $\omega_s=2J\sin{(3\pi/16)}$. Perfect chirality therefore matters much more than the optimal phase difference. In Fig.~\ref{Fig:CZ_fidelity}(c), we show how far the modulation alone can tune the gate at fixed geometry, $d_g=3$ and $d=5$, by plotting $\mathcal F_{\rm CZ}$ as a function of $\Delta kd$ for $N=10$, $20$, $30$, and $60$. Tuning $\Omega=2\omega_s$ and $\widetilde\Delta_0=-3\omega_s$ together moves the rails along the band and changes $\Delta k=2\arcsin{(\omega_s/2J)}$, but each rail then keeps only a fraction $\sin^2{(3\Delta k/4)}$ of its emission to the right, and we include the rest as a loss. The fidelity is appreciable only in the window between $\pi$ and $2\pi$, where its maximum moves from near $3\pi/2$ for short arrays to the working value $4\pi/3$ (dashed line), at which the emitters are perfectly chiral, for long arrays. For $\Delta kd\lesssim\pi$, it stays at or below the non-interacting value, since the window around $\pi/2$ requires $\Delta k\simeq\pi/2$, where the emitters emit a sizable fraction to the left.

\section{Conclusion and outlook}\label{Sec:Outlook}
In this work, we have developed a theory of single- and two-photon scattering of periodically modulated emitters in structured waveguides, and shown that the modulation turns the finite band into a resource. The sidebands of an emitter probe the band at different frequencies: the open ones exchange propagating photons, while the closed ones dress the emitter with bound states that those photons can now access. As a result, a single emitter becomes a tunable narrowband mirror, two emitters switch between a mirror and a chiral pair with their relative modulation phase, and photon pairs change their frequency, in a direction set by that phase, where single photons cannot. The same control can make the emission chiral, either with giant emitters or with a bound-state molecule of two local emitters, which allowed us to propose a reconfigurable frequency multiplexer and two implementations of the passive CZ gates of Refs.~\cite{levy2025passive,levy2026engineering} with simpler hardware. Within the sideband-resolved model, these gates exceed a fidelity of $0.9$ with about $N=20$ local emitters for counter-propagating photons and $N=26$ for co-propagating photons.

Our theory applies directly to platforms that combine time modulation with structured photonic bands. Currently, the most advanced are superconducting coupled-cavity arrays and metamaterial waveguides~\cite{scigliuzzo2022controlling,kim2021quantum,ferreira2021collapse}, in which modulated qubits already couple chirally to a sideband selected by the band~\cite{yang2026many}, the modulation already controls the coupling between distant qubits~\cite{huang2026collective}, and synthetic frequency lattices of microwave photons have been realized~\cite{xie2026synthetic}. Both ingredients are also available with matter-wave emitters~\cite{stewart2020dynamics,kim2025super}. Magnons coupled to a microwave photonic-crystal waveguide form bound states in the band gap~\cite{run2026intra}, so that modulating their frequency would give access to the physics of the closed sidebands. Our results also suggest several extensions. Beyond scattering, switching the modulation on and off in time could load a propagating photon into a bound or subradiant state through an open sideband, store it there, and release it on demand~\cite{douglas2015quantum,gonzalez2015subwavelength,shi2016bound,paulisch2016universal}. One could also modulate the waveguide instead of the emitters, as demonstrated in waveguides~\cite{lira2012electrically,tzuang2014non}, coupled resonators~\cite{zhang2019electronically,wang2025versatile}, and nanophotonic and optomechanical circuits~\cite{jiang2020nanobenders,balram2017acousto}, and studied theoretically for emitters in modulated band-gap environments and topological lattices~\cite{calajo2017control,chen2025photon} and with time-modulated media~\cite{galiffi2022photonics,huidobro2019fresnel,globosits2024pseudounitary,allard2026broadband}. Finally, the formalism applies as it stands to waveguides with several bands or with flat bands, where more sidebands can be closed at once, and can be extended to environments that do not conserve the number of excitations.

\section*{Acknowledgments}
We acknowledge useful discussions with M. Mirhosseini's group, which triggered the initial idea for the project. JA, AGL and AGT acknowledge support from the QuantERA project MOLAR (PCI2024-153449), funded by MICIU/AEI/10.13039/501100011033 and the European Union, and from the CSIC Research Platform on Quantum Technologies PTI-001. TLY acknowledges funding from the
Ministry of Science, Innovation and Universities of Spain
FPU22/02005. AGT also acknowledges support from project PID2024-162384NB-I00, funded by MICIU/AEI/10.13039/501100011033 and FEDER, EU, and from the Programa Fundamentos FBBVA through grant EIC24-1-17304. AGL acknowledges support by MICIU/AEI/10.13039/501100011033 and by ERDF/EU to project PID2023-146531NA-I00. VRC acknowledges support from the Danish National Research Foundation through the Center of Excellence for Complex Quantum Systems (Grant agreement No. DNRF 152). TR acknowledges funding from the Generación de Conocimientos project PID2023146531NA-I00 and the Ramón y Cajal program RYC2021-032473-I, financed by MCIN/AEI/10.13039/ 501100011033 and the European Union NextGenerationEU/PRTR.

\section*{Data availability}
The codes to reproduce the results of this article are openly available in Ref.~\cite{agusti2026codes}.

\appendix

\section{Floquet-Sambe Hamiltonian}\label{SecApp:Sambe}
In this appendix, we derive the Floquet-Sambe Hamiltonian of Eq.~\eqref{Eq:Floquet_Hamiltonian} from the time-periodic Hamiltonian of Eq.~\eqref{Eq:Hamiltonian_mod_frame}, following Refs.~\cite{shirley1965solution,sambe1973steady, grifoni1998driven}. We write the latter as a Fourier series, $H(t)=\sum_mH^{(m)}e^{im\Omega t}$, with operators $H^{(m)}$ that act on the physical Hilbert space $\mathcal{H}_{\rm phys}$. By the Floquet theorem, the solutions of the Schr\"odinger equation, $i\partial_t|\psi(t)\rangle=H(t)|\psi(t)\rangle$, can be written as $|\psi(t)\rangle=e^{-i\varepsilon t}|\chi(t)\rangle$, with a quasi-energy $\varepsilon$ defined modulo $\Omega$ and a periodic part $|\chi(t+T)\rangle=|\chi(t)\rangle$~\cite{goldman2014periodically,eckardt2015frequency,silveri2017quantum}. Substituting this form and expanding $|\chi(t)\rangle=\sum_ne^{in\Omega t}|\chi_n\rangle$ gives the time-independent set of equations
\begin{equation}\label{EqApp:Floquet_components}
    \sum_mH^{(m)}|\chi_{n-m}\rangle+n\Omega|\chi_n\rangle=\varepsilon|\chi_n\rangle.
\end{equation}
This set is the eigenvalue problem $H^{\rm F}|\chi\rangle=\varepsilon|\chi\rangle$ for the vector $|\chi\rangle=\sum_n|\chi_n\rangle\otimes|n\rangle_{\rm F}$ of the enlarged space $\mathcal{H}_{\rm phys}\otimes\mathcal{H}_{\rm F}$, with the Floquet Hamiltonian
\begin{equation}\label{EqApp:Floquet_Hamiltonian}
    H^{\rm F}=\sum_mH^{(m)}\otimes\mathcal{T}^{(m)}+\mathbb{I}_{\rm phys}\otimes\Omega\mathcal{N},
\end{equation}
where $\mathcal{N}=\sum_nn\,|n\rangle_{\rm F}\langle n|$ and $\mathcal{T}^{(m)}=\sum_n|n+m\rangle_{\rm F}\langle n|$ raises the Floquet index by $m$. In Eq.~\eqref{Eq:Hamiltonian_mod_frame}, the static terms contribute to $H^{(0)}$, and each interaction term $\mathcal{G}_{j,m}(k)\sigma_j^+a_ke^{im\Omega t}$ and its Hermitian conjugate contribute to $H^{(m)}$ and $H^{(-m)}$, respectively, so that Eq.~\eqref{EqApp:Floquet_Hamiltonian} becomes Eq.~\eqref{Eq:Floquet_Hamiltonian}.

\section{General Floquet scattering theory}\label{SecApp:Scattering}
In this appendix, we derive the scattering matrix of Eq.~\eqref{Eq:Scattering_Operator_n} and collect the two Lippmann-Schwinger identities that we use in Appendices~\ref{SecApp:SinglePhoton_Scattering} and~\ref{SecApp:TwoPhoton_Scattering} to evaluate it. We split the Floquet Hamiltonian of Eq.~\eqref{Eq:Floquet_Hamiltonian} into its bare and light-matter interaction parts, $H^{\rm F}=H_0^{\rm F}+H_{\rm int}^{\rm F}$. Since $H^{\rm F}$ is time independent, the scattering operator between eigenstates of $H_0^{\rm F}$ with quasi-energies $\varepsilon_i$ and $\varepsilon_f$ takes the same form as for a static problem~\cite{taylor2012scattering,pletyukhov2017scattering},
\begin{equation}\label{EqApp:Scattering_Operator}
    \mathcal{S}(\varepsilon_i)=\mathbb{I}-2\pi i\delta(\varepsilon_f-\varepsilon_i)T(\varepsilon_i),
\end{equation}
with $T(\varepsilon_i)=H_{\rm int}^{\rm F}+H_{\rm int}^{\rm F}G(\varepsilon_i)H_{\rm int}^{\rm F}$ and the retarded Green's function $G(\varepsilon)=(\varepsilon-H^{\rm F}+i\eta)^{-1}$, $\eta\rightarrow0^+$. Projecting Eq.~\eqref{EqApp:Scattering_Operator} between an input state in Floquet sector $0$ and an output state in sector $n$, i.e., taking $\langle n|_{\rm F}\cdots|0\rangle_{\rm F}$, gives Eq.~\eqref{Eq:Scattering_Operator_n}. With $\varepsilon_i=E_i$ and $\varepsilon_f=E_f+n\Omega$, where $E_i$ and $E_f$ are the total photon energies of the input and output states, the delta function imposes $E_i=E_f+n\Omega$.

To evaluate $G$, we use two identities. The first relates it to the bare Green's function $G_0(\varepsilon)=(\varepsilon-H_0^{\rm F}+i\eta)^{-1}$~\cite{economou2006green},
\begin{equation}\label{EqApp:Lippmann-Schwinger_Bare}
    G(\varepsilon)=G_0(\varepsilon)+G(\varepsilon)H_{\rm int}^{\rm F}G_0(\varepsilon)=G_0(\varepsilon)+G_0(\varepsilon)H_{\rm int}^{\rm F}G(\varepsilon),
\end{equation}
and suffices in the single-excitation sector, where the saturation of the emitters plays no role. For two photons, we isolate the saturation by representing each emitter as a bosonic mode, $\sigma_j^-\rightarrow c_j$ with $[c_j,c_{j'}^\dagger]=\delta_{j,j'}$, with an on-site interaction~\cite{shi2015multiphoton,levy2026engineering},
\begin{equation}\label{EqApp:Kerr}
    H_V^{\rm F}=\frac{U}{2}\sum_{j=1}^N c_j^\dagger c_j^\dagger c_j c_j\otimes\mathbb{I}_{\rm F},
\end{equation}
which recovers the two-level emitters in the hard-core limit $U\rightarrow\infty$. The Floquet Hamiltonian then splits as $H^{\rm F}=H_{\rm lin}^{\rm F}+H_V^{\rm F}$, where $H_{\rm lin}^{\rm F}$ is quadratic in the bosonic operators, and the second identity relates $G$ to the linear Green's function $G_{\rm lin}(\varepsilon)=(\varepsilon-H_{\rm lin}^{\rm F}+i\eta)^{-1}$~\cite{levy2025passive},
\begin{equation}\label{EqApp:Lippmann-Schwinger_NonLinear}
    G(\varepsilon)=G_{\rm lin}(\varepsilon)+G(\varepsilon)H_V^{\rm F}G_{\rm lin}(\varepsilon).
\end{equation}

\section{Floquet single-photon scattering}\label{SecApp:SinglePhoton_Scattering}
In this appendix, we first derive the single-photon scattering matrix of Eq.~\eqref{Eq:Single_Scattering_n}, the effective Hamiltonian of Eq.~\eqref{Eq:Heff_main}, and the propagators that we need for calculating the two-photon scattering matrix in Appendix~\ref{SecApp:TwoPhoton_Scattering}. Then, we obtain the Markovian limit and the dark-state decay rates used in Secs.~\ref{Sec:SinglePhoton_N1} and~\ref{Sec:SinglePhoton_N2}.

\subsection{Scattering matrix and Floquet self-energy}\label{SecApp:SinglePhoton_Derivation}
We denote by $|k;n\rangle\equiv a_k^\dagger|G;0\rangle\otimes|n\rangle_{\rm F}$ a photon of momentum $k$ in Floquet sector $n$, and by $|e_j;m\rangle$ emitter $j$ excited in sector $m$, as in the main text. On these states, the interaction of Eq.~\eqref{Eq:Floquet_Hamiltonian} acts as
\begin{subequations}\label{EqApp:Single_Projection_Floquet}
    \begin{align}
        H^{\rm F}_{\rm int}|k;n\rangle&=\sum_{j,m}\mathcal{G}_{j,m}(k)|e_j;n+m\rangle,\\
        H^{\rm F}_{\rm int}|e_j;n\rangle&=\sum_m\int_{-\pi}^{\pi}\mathrm{d}p\,\mathcal{G}^*_{j,m}(p)|p;n-m\rangle.
    \end{align}
\end{subequations}
For an input $|k;0\rangle$ and an output $|k';n\rangle$, with $\varepsilon_i=\omega_k$ and $\varepsilon_f=\omega_{k'}+n\Omega$, Eq.~\eqref{Eq:Scattering_Operator_n} reads $\langle k';n|\mathcal{S}|k;0\rangle=\delta(k'-k)\delta_{n,0}-2\pi i\delta(\varepsilon_f-\varepsilon_i)\langle k';n|T|k;0\rangle$. Since $H^{\rm F}_{\rm int}$ maps a photon onto an excited emitter, only the second term of the transition operator contributes, and Eq.~\eqref{EqApp:Single_Projection_Floquet} gives
\begin{equation}\label{EqApp:T_factorized}
\begin{split}
    \langle k';n|T|k;0\rangle&=\sum_{j,j'}\sum_{m,m'}\mathcal{G}^*_{j',m'-n}(k')\,[\hat{\mathbf{G}}_{1,j'j}(\varepsilon_i)]_{m'm}\,\mathcal{G}_{j,m}(k)\\
    &=\hat{\boldsymbol{\mathcal{G}}}^\dagger_n(k')\hat{\mathbf{G}}_1(\varepsilon_i)\hat{\boldsymbol{\mathcal{G}}}(k),
\end{split}
\end{equation}
with $[\hat{\mathbf G}_{1,j'j}(\varepsilon)]_{m'm}=\langle e_{j'};m'|G(\varepsilon)|e_j;m\rangle$ and the coupling vectors $[\hat{\boldsymbol{\mathcal{G}}}(k)]_{j,m}=\mathcal{G}_{j,m}(k)$ and $[\hat{\boldsymbol{\mathcal{G}}}_n(k')]_{j,m}=\mathcal{G}_{j,m-n}(k')$.

To obtain $\hat{\mathbf{G}}_1$, we note that, in the single-excitation sector, $H^{\rm F}_{\rm int}$ only connects the emitter states with the photon states, on which $H_0^{\rm F}$ is diagonal. Eliminating the photon states from $(\varepsilon-H^{\rm F})G(\varepsilon)=\mathbb{I}$ then gives
\begin{equation}\label{EqApp:G_solution}
    \hat{\mathbf{G}}_1(\varepsilon)=\big[\varepsilon-\hat{\mathbf H}_{\rm eff}(\varepsilon)\big]^{-1},
\end{equation}
with $\langle e_j;m|\hat{\mathbf H}_{\rm eff}(\varepsilon)|e_l;v\rangle=(\Delta_0+m\Omega)\delta_{jl}\delta_{mv}+\langle e_j;m|H^{\rm F}_{\rm int}G_0(\varepsilon)H^{\rm F}_{\rm int}|e_l;v\rangle$. Using Eq.~\eqref{EqApp:Single_Projection_Floquet} and $G_0(\varepsilon)|p;u\rangle=(\varepsilon-\omega_p-u\Omega+i\eta)^{-1}|p;u\rangle$, the second term is the Floquet self-energy of Eq.~\eqref{Eq:Heff_main}. In terms of the elements used in the main text,
\begin{equation}\label{EqApp:Self_Energy_momentum}
\begin{split}
    \Sigma^{m,v}_{j,l}(\varepsilon)&=\sum_u\int_{-\pi}^{\pi}\mathrm{d}p\,\frac{\mathcal{G}_{j,m-u}^*(p)\mathcal{G}_{l,v-u}(p)}{\varepsilon-\omega_p-u\Omega+i\eta}\\
    &=\sum_u\alpha^*_{j,m-u}\alpha_{l,v-u}\int_{-\pi}^{\pi}\frac{\mathrm{d}p}{2\pi}\frac{|g(p)|^2e^{ip(x_l-x_j)}}{\varepsilon-\omega_p-u\Omega+i\eta},
\end{split}
\end{equation}
it reads $\langle e_j;m|\hat{\mathbf{\Sigma}}(\varepsilon)|e_l;v\rangle=\Sigma^{v,m}_{l,j}(\varepsilon)$, i.e., $\Sigma^{m,v}_{j,l}$ is the amplitude to go from emitter $j$ in sector $m$ to emitter $l$ in sector $v$. The order of the indices matters, because the self-energy is in general not symmetric. Changing variables from momentum to frequency, $\int_{-\pi}^{\pi}\mathrm{d}p\rightarrow\sum_\nu\int_{\mathcal{B}}\mathrm{d}\omega\,\rho_\nu(\omega)$, turns Eq.~\eqref{EqApp:Self_Energy_momentum} into Eqs.~\eqref{Eq:Floquet_self_energy_N2} and~\eqref{Eq:Kernel_N2}. With $\lim_{\eta\rightarrow0^+}(x+i\eta)^{-1}=\mathcal{P}(1/x)-i\pi\delta(x)$, the kernel separates into its dispersive and dissipative parts, $\mathcal K^{(u)}_{jl}(\varepsilon)=\Lambda_{jl}(\varepsilon-u\Omega)-i\Gamma_{jl}(\varepsilon-u\Omega)/2$, with
\begin{align}
    \Lambda_{jl}(\varepsilon)&=\mathcal{P}\int_{\mathcal{B}}\mathrm{d}\omega\frac{\sum_{\nu}\mathcal{J}_{\nu}(\omega)e^{ik_{\nu}(\omega)(x_l-x_j)}}{\varepsilon-\omega},\label{EqApp:Lamb_shift}\\
    \Gamma_{jl}(\varepsilon)&=2\pi\sum_{\nu}\mathcal{J}_\nu(\varepsilon)e^{ik_{\nu}(\varepsilon)(x_l-x_j)},\label{EqApp:Decay_rate}
\end{align}
which reduce for $j=l$ to the Lamb shift $\Lambda(\varepsilon)$ and the decay rate $\Gamma(\varepsilon)$ of Sec.~\ref{Sec:SinglePhoton_N1}. Since $\Gamma_{jl}$ vanishes outside the band, the closed sidebands contribute only through $\Lambda_{jl}$.

Finally, we change to the frequency-direction basis, $|\omega,\nu\rangle=\sqrt{\rho_\nu(\omega)}\,|k_\nu(\omega)\rangle$, in which $\langle\omega',\nu';n|\mathcal{S}|\omega,\nu;0\rangle=\delta(\omega'+n\Omega-\omega)\mathcal{S}^{(n)}_{\nu'\nu}(\omega)$. Inserting Eq.~\eqref{EqApp:T_factorized}, with $\hat{\boldsymbol{\mathcal{G}}}_\nu(\omega)\equiv\hat{\boldsymbol{\mathcal{G}}}[k_\nu(\omega)]$ and $\hat{\boldsymbol{\mathcal{G}}}_{n,\nu'}(\omega')\equiv\hat{\boldsymbol{\mathcal{G}}}_n[k_{\nu'}(\omega')]$, gives Eq.~\eqref{Eq:Single_Scattering_n}, in which the closed sidebands drop out of the output through $\rho_{\nu'}(\omega-n\Omega)=0$.

For the two-photon scattering, we also need the propagators between an emitter and a photon state, $[\mathcal{A}_{j}(\varepsilon,p)]_{m'm}=\langle p;m'|G(\varepsilon)|e_j;m\rangle$ and $[\widetilde{\mathcal{A}}_{j}(\varepsilon,p)]_{m'm}=\langle e_{j};m'|G(\varepsilon)|p;m\rangle$. The two forms of Eq.~\eqref{EqApp:Lippmann-Schwinger_Bare}, together with Eq.~\eqref{EqApp:Single_Projection_Floquet}, give
\begin{align}
    [\mathcal{A}_{j}(\varepsilon,p)]_{m'm}&=\sum_{l,v}\frac{\mathcal{G}^*_{l,v-m'}(p)}{\varepsilon-\omega_p-m'\Omega+i\eta}[\hat{\mathbf{G}}_{1,lj}(\varepsilon)]_{vm},\label{EqApp:Qubit-Photon_Propagator}\\
    [\widetilde{\mathcal{A}}_{j}(\varepsilon,p)]_{m'm}&=\sum_{l,v}[\hat{\mathbf{G}}_{1,jl}(\varepsilon)]_{m'v}\frac{\mathcal{G}_{l,v-m}(p)}{\varepsilon-\omega_p-m\Omega+i\eta}.\label{EqApp:Photon-Qubit_Propagator}
\end{align}

\subsection{Markovian regime and dark-state decay rates}\label{SecApp:Markov}
The Markovian regime requires that all the sidebands with appreciable weight are open and see the same spectral density. For a single-tone modulation in the CCA, whose weights $J_m^2(\xi)$ are negligible for $|m|\gtrsim\xi+1$, this requires $|\Delta_0|+(\xi+1)\Omega\ll2J$ and $\Gamma\ll J$. The static self-energy is then constant over the relevant sidebands, $\Sigma(\varepsilon-u\Omega)\simeq-i\Gamma/2$, where we absorb the Lamb shift into $\Delta_0$, and Eq.~\eqref{Eq:Self_energy_N1}, with the Parseval identity of Sec.~\ref{sec:model_H}, gives $\Sigma^{m,v}=-i(\Gamma/2)\delta_{m,v}$. The Green's function of Eq.~\eqref{EqApp:G_solution} is thus diagonal in the Floquet index, $[\hat{\mathbf G}_1(\omega)]_{m,v}=\delta_{m,v}/[\omega-(\Delta_0+m\Omega)+i\Gamma/2]$, and Eq.~\eqref{Eq:Single_Scattering_n} gives, for a bidirectional emitter at $x_1=0$,
\begin{equation}\label{Eq:r_markov_bi}
    r^{(n)}(\omega)=-i\frac{\Gamma}{2}\sum_m\frac{\alpha^*_{m-n}\alpha_m}{\omega-(\Delta_0+m\Omega)+i\Gamma/2},
\end{equation}
and $t^{(n)}=\delta_{n,0}+r^{(n)}$, since the emitter emits equally in both directions. In the sideband-resolved regime, $\Omega\gg\Gamma$, a photon close to $\Delta_0+m\Omega$ selects one term of this sum, which is Eq.~\eqref{Eq:r_SR}.

For several emitters, Eq.~\eqref{Eq:Floquet_self_energy_N2} reduces in the same regime to
\begin{equation}\label{Eq:sigma_N2_markov}
    \Sigma^{m,v}_{j,l}=-i\frac{\Gamma}{2}\Big[\delta_{jl}\delta_{mv}+(1-\delta_{jl})e^{ik_0|x_l-x_j|}c_{jl}(v-m)\Big],
\end{equation}
with $k_0=k(\Delta_0)$ and the overlaps of the two modulations $c_{jl}(m)=\sum_w\alpha^*_{j,w}\alpha_{l,w+m}$. For single-tone modulations, $c_{jl}(m)=(-i)^mJ_m(\xi_{jl})e^{im\phi_{jl}}$, where $\xi_{jl}e^{i\phi_{jl}}=\xi_le^{i\phi_l}-\xi_je^{i\phi_j}$ is the modulation mismatch of Sec.~\ref{Sec:SinglePhoton_N2}. For two identically modulated emitters $d$ sites apart, $c_{12}(m)=\delta_{m,0}$, so that every Floquet sector has the eigenvalues $-i(\Gamma/2)(1\pm e^{ik_0d})$. For $d=1$ and $k_0=\pi/2$, the two collective states are shifted by $\pm\Gamma/2$ and keep the decay rate $\Gamma$, whereas at the Bragg condition, $k_0d=p\pi$, the states $(|e_1\rangle\pm(-1)^p|e_2\rangle)/\sqrt2$ are superradiant and dark, with decay rates $2\Gamma$ and zero. With different modulations, the coupling between the elastic sectors of the two emitters is reduced to $-i(\Gamma/2)(-1)^pJ_0(\xi_{12})$. In the sideband-resolved regime, in which we neglect the coupling to the other sectors, the same two states then have the decay rates $\Gamma[1\pm J_0(\xi_{12})]$, which gives Eq.~\eqref{Eq:Dark_Width}.

In a structured waveguide, the dark state decays even for identical modulations. Neglecting the coupling between Floquet sectors again, the elastic block of Eq.~\eqref{Eq:Floquet_self_energy_N2} has the diagonal elements $\sum_u|\alpha_u|^2\Sigma(\Delta_0-u\Omega)$ and the off-diagonal ones $\sum_u|\alpha_u|^2\mathcal K^{(u)}_{12}(\Delta_0)$. Each open sideband contributes to the latter with $-i[\Gamma(\Delta_0-u\Omega)/2]e^{ik_ud}$, with $k_u=k(\Delta_0-u\Omega)$, whereas the closed sidebands only shift the frequencies. The dissipative part of the eigenvalue of the state that is dark at the Bragg condition is therefore
\begin{equation}\label{EqApp:Dark_structured}
    \Gamma_D\simeq\sum_{u\neq0}J_u^2(\xi)\,\Gamma(\Delta_0-u\Omega)\{1-\cos[(k_u-k_0)d]\},
\end{equation}
where the sum runs over the open sidebands. For $\Omega\ll J$ and $\Delta_0=0$, $k_u-k_0\simeq-u\Omega/2J$ and $\sum_uu^2J_u^2(\xi)=\xi^2/2$, which gives $\Gamma_D\simeq\Gamma(\xi\Omega d/4J)^2$.

\section{Floquet two-photon scattering}\label{SecApp:TwoPhoton_Scattering}
In this appendix, we derive the two-photon scattering matrix of Eq.~\eqref{Eq:S_Two_Total}. We first set up the problem and obtain its linear part, Eq.~\eqref{Eq:TwoPhoton_LinearScattering}. Then, we derive the non-linear part, Eq.~\eqref{Eq:TwoPhoton_NonLinearScattering}, prove the Floquet form of Wick's theorem on which both parts rely, and finally obtain the Markovian limit of the non-linear part for a single emitter, Eq.~\eqref{Eq:B_main}.

\subsection{Transition matrix and linear contribution}\label{SubSecApp:TwoPhoton_Linear}
We use the bosonic representation of the emitters of Eq.~\eqref{EqApp:Kerr} and label their states by the occupations of the modes $c_j$, so that $|1_j\rangle$ corresponds to $|e_j\rangle$ and the doubly occupied state $|2_j\rangle=(c_j^\dagger)^2|0_j\rangle/\sqrt2$ is removed in the hard-core limit, $U\rightarrow \infty$. The input and output states are $|k,q;0\rangle$ and $|k',q';n\rangle$, with $|k,q;n\rangle\equiv a_k^\dagger a_q^\dagger|G;0\rangle\otimes|n\rangle_{\rm F}$ and total quasi-energies $\varepsilon_i=\omega_k+\omega_q$ and $\varepsilon_f=\omega_{k'}+\omega_{q'}+n\Omega$, so that Eq.~\eqref{Eq:Scattering_Operator_n} reads
\begin{equation}\label{EqApp:TwoPhoton_S_momentum}
\begin{split}
    \langle k',q';n|\mathcal{S}|k,q;0\rangle=&\big[\delta(k'-k)\delta(q'-q)+(k\leftrightarrow q)\big]\delta_{n,0}\\
    &-2\pi i\delta(\varepsilon_f-\varepsilon_i)\langle k',q';n|T|k,q;0\rangle.
\end{split}
\end{equation}
The interaction maps the two-photon states onto the states $|1_j;p;m\rangle\equiv c_j^\dagger a_p^\dagger|G;0\rangle\otimes|m\rangle_{\rm F}$, with one excited emitter and one photon,
\begin{equation}\label{EqApp:TwoPhoton_Projection}
\begin{split}
    H^{\rm F}_{\rm int}|k,q;n\rangle=\sum_{j,m}\big[&\mathcal{G}_{j,m}(k)|1_j;q;n+m\rangle\\
    &+\mathcal{G}_{j,m}(q)|1_j;k;n+m\rangle\big],
\end{split}
\end{equation}
so that only the second term of the transition operator contributes,
\begin{equation}\label{EqApp:TwoPhoton_T_Matrix}
\begin{split}
    \langle k',q';n|T|k,q;0\rangle=&\sum_{j,j'}\sum_{m,m'}\sum_{p,p'}\mathcal{G}^*_{j',m'}(\bar{p}')\mathcal{G}_{j,m}(\bar{p})\\
    &\times\langle 1_{j'};p';n+m'|G(\varepsilon_i)|1_j;p;m\rangle.
\end{split}
\end{equation}
Here, $p\in\{k,q\}$ and $p'\in\{k',q'\}$ run over the input and output momenta, and $\bar p$ and $\bar p'$ denote the other momentum of each pair, so that the four terms account for the two possible orders of absorption and of emission.

According to Eq.~\eqref{EqApp:Lippmann-Schwinger_NonLinear}, the Green's function in Eq.~\eqref{EqApp:TwoPhoton_T_Matrix} is the sum of the linear one, $G_{\rm lin}$, and a term generated by the on-site interaction $H_V^{\rm F}$, which gives the two contributions of Eq.~\eqref{Eq:S_Two_Total}. For the linear contribution, $H_{\rm lin}^{\rm F}$ is quadratic, so that the Floquet form of Wick's theorem of Sec.~\ref{SecApp:FloquetWick} factorizes its two-excitation propagator into the two pairings of the incoming with the outgoing photons. Each pairing is a product of two single-photon amplitudes and, together with the first term of Eq.~\eqref{EqApp:TwoPhoton_S_momentum}, gives the product of single-photon scattering matrices of Eq.~\eqref{Eq:TwoPhoton_LinearScattering} in the frequency-direction basis of Appendix~\ref{SecApp:SinglePhoton_Scattering}.

\subsection{Non-linear contribution}\label{SubSecApp:TwoPhoton_NonLinear}
In the two-excitation sector, the on-site interaction of Eq.~\eqref{EqApp:Kerr} acts only on the doubly occupied states, $H^{\rm F}_V=U\sum_{r}|2_r\rangle\langle2_r|\otimes\mathbb{I}_{\rm F}$. With $|2_r;l\rangle\equiv|2_r\rangle\otimes|l\rangle_{\rm F}$, we define the matrices
\begin{align}
    [\hat{\mathbf{X}}_{jr}(p)]_{m,l}&=\langle 1_{j};p;m|G(\varepsilon_i)|2_r;l\rangle,\nonumber\\
    [\hat{\mathbf{Y}}_{jr}(p)]_{m,l}&=\langle 1_{j};p;m|G_{\rm lin}(\varepsilon_i)|2_r;l\rangle,\nonumber\\
    [\hat{\mathbf{C}}_{rj}(p)]_{l,m}&=\langle 2_r;l|G_{\rm lin}(\varepsilon_i)|1_j;p;m\rangle,\nonumber\\
    [\hat{\mathbf{G}}^{(2)}_{r'r}(\varepsilon_i)]_{l',l}&=\langle 2_{r'};l'|G_{\rm lin}(\varepsilon_i)|2_r;l\rangle,\label{EqApp:XYCG_def}
\end{align}
whose rows (columns) refer to the output (input) state, as in Appendix~\ref{SecApp:SinglePhoton_Scattering}. Applying Eq.~\eqref{EqApp:Lippmann-Schwinger_NonLinear} to the matrix element of Eq.~\eqref{EqApp:TwoPhoton_T_Matrix}, and again to $\hat{\mathbf X}$, gives
\begin{equation}\label{EqApp:Omega_MatrixEq}
\begin{split}
    \langle 1_{j'};p';m'|G|1_j;p;m\rangle=&\,\langle 1_{j'};p';m'|G_{\rm lin}|1_j;p;m\rangle\\
    &+U\big[(\hat{\mathbf{X}}(p')\hat{\mathbf{C}}(p))_{j'j}\big]_{m'm},\\
    \hat{\mathbf{X}}=&\,\hat{\mathbf{Y}}+U\hat{\mathbf{X}}\hat{\mathbf{G}}^{(2)}.
\end{split}
\end{equation}
The second relation gives $U\hat{\mathbf{X}}=\hat{\mathbf{Y}}[\mathbb{I}/U-\hat{\mathbf{G}}^{(2)}]^{-1}$, which tends to $-\hat{\mathbf{Y}}[\hat{\mathbf{G}}^{(2)}]^{-1}$ in the hard-core limit $U\rightarrow\infty$ of two-level emitters. The interaction thus adds to the linear propagator the term
\begin{equation}\label{EqApp:HardCore}
    -\big[(\hat{\mathbf{Y}}(p')[\hat{\mathbf{G}}^{(2)}]^{-1}\hat{\mathbf{C}}(p))_{j'j}\big]_{m'm}.
\end{equation}
Inserting it into Eq.~\eqref{EqApp:TwoPhoton_T_Matrix}, the non-linear part of the transition matrix becomes $-\hat{\mathbf{F}}^{\rm T}_{n,\mathrm{out}}(k',q')[\hat{\mathbf{G}}^{(2)}]^{-1}\hat{\mathbf{F}}_{\rm in}(k,q)$, with the two-photon coupling vectors
\begin{align}
    [\hat{\mathbf{F}}_{\rm in}(k,q)]_{r,l}=&\sum_{j,m}[\hat{\mathbf{C}}_{rj}(q)]_{l,m}\,\mathcal{G}_{j,m}(k)+(k\leftrightarrow q),\label{EqApp:Fin_def}\\
    [\hat{\mathbf{F}}_{n,\mathrm{out}}(k',q')]_{r,l}=&\sum_{j,m}\mathcal{G}^*_{j,m}(q')[\hat{\mathbf{Y}}_{jr}(k')]_{n+m,l}\nonumber\\
    &+(k'\leftrightarrow q').\label{EqApp:Fout_def}
\end{align}
The input vector is the amplitude for the linear system to bring both photons onto emitter $r$: one photon is absorbed directly, through $\mathcal{G}_{j,m}$, and the other one through $\hat{\mathbf{C}}$, which contains the full single-excitation dynamics, and the term $(k\leftrightarrow q)$ exchanges their roles. The output vector is its counterpart for the emission, at the Floquet indices shifted by $n$. In the frequency-direction basis, the densities of states are absorbed into these vectors, $\hat{\mathbf{F}}_{\rm in}^{\nu_1\nu_2}(\omega_1,\omega_2)=\sqrt{\rho_{\nu_1}(\omega_1)\rho_{\nu_2}(\omega_2)}\,\hat{\mathbf{F}}_{\rm in}[k_{\nu_1}(\omega_1),k_{\nu_2}(\omega_2)]$, and analogously for $\hat{\mathbf{F}}_{n,\mathrm{out}}^{\nu_1'\nu_2'}$, which gives Eq.~\eqref{Eq:TwoPhoton_NonLinearScattering}.

Since $\hat{\mathbf{G}}^{(2)}$, $\hat{\mathbf{Y}}$, and $\hat{\mathbf{C}}$ are matrix elements of $G_{\rm lin}$, the Floquet form of Wick's theorem of Sec.~\ref{SecApp:FloquetWick} expresses them through single-excitation propagators,
\begin{align}
    [\hat{\mathbf{G}}^{(2)}_{r'r}]_{l',l}=&\sum_u[\hat{\mathbf{G}}_{1,r'r}(\omega)]_{l',u}\nonumber\\
    &*[\hat{\mathbf{G}}_{1,r'r}(\omega+u\Omega)]_{u,l},\label{EqApp:G2_Wick}\\
    [\hat{\mathbf{Y}}_{jr}(p)]_{m,l}=&\sqrt{2}\sum_u[\hat{\mathbf{G}}_{1,jr}(\omega)]_{m,u}\nonumber\\
    &*[\mathcal{A}_{r}(\omega+u\Omega,p)]_{u,l},\label{EqApp:wl_Wick}\\
    [\hat{\mathbf{C}}_{rj}(p)]_{l,m}=&\sqrt{2}\sum_u[\hat{\mathbf{G}}_{1,rj}(\omega)]_{l,u}\nonumber\\
    &*[\widetilde{\mathcal{A}}_{r}(\omega+u\Omega,p)]_{u,m},\label{EqApp:c_Wick}
\end{align}
with the convolution $f(\omega)*g(\omega)\equiv\frac{i}{2\pi}\int\mathrm{d}\omega'f(\omega')g(\varepsilon_i-\omega')$ and the propagators $\mathcal{A}$ and $\widetilde{\mathcal{A}}$ of Eqs.~\eqref{EqApp:Qubit-Photon_Propagator} and~\eqref{EqApp:Photon-Qubit_Propagator}. Equation~\eqref{EqApp:G2_Wick} is Eq.~\eqref{Eq:G2_Wick_main} of the main text. In structured waveguides, these convolutions require the full frequency dependence of $\hat{\mathbf G}_1$, including its branch cuts at the band edges, and we evaluate them numerically.

\subsection{Floquet form of Wick's theorem}\label{SecApp:FloquetWick}
Here, we derive the factorization of the two-excitation matrix elements of $G_{\rm lin}$ used above. All of them have the form
\begin{equation}\label{Eq:Wick_W}
    \mathcal W=\langle 0;s'|a_1a_2\,G_{\rm lin}(\varepsilon_i)\,a_3^\dagger a_4^\dagger|0;s\rangle,
\end{equation}
where $|0;s\rangle\equiv|G;0\rangle\otimes|s\rangle_{\rm F}$ is the vacuum in Floquet sector $s$ and each $a_i$ stands for an emitter operator $c_j$ or a photon operator $a_p$. We write the Green's function as $G_{\rm lin}(\varepsilon_i)=-i\int_0^\infty\mathrm{d}\tau\,e^{i(\varepsilon_i+i\eta)\tau}e^{-iH^{\rm F}_{\rm lin}\tau}$ and use that $H^{\rm F}_{\rm lin}$ conserves the number of excitations, so that the vacuum is an eigenstate in every sector, $H^{\rm F}_{\rm lin}|0;s\rangle=s\Omega|0;s\rangle$. Then,
\begin{equation}\label{Eq:Wick_G4}
\begin{split}
    &\langle 0;s'|a_1a_2\,e^{-iH_{\rm lin}^{\rm F}\tau}a^\dagger_3a^\dagger_4|0;s\rangle\\
    &=e^{-is'\Omega\tau}\langle 0;s'|a_1(\tau)a_2(\tau)a^\dagger_3a^\dagger_4|0;s\rangle,
\end{split}
\end{equation}
with $a_i(\tau)=e^{iH^{\rm F}_{\rm lin}\tau}a_ie^{-iH^{\rm F}_{\rm lin}\tau}$. Since $H^{\rm F}_{\rm lin}$ is quadratic, $a_i(\tau)$ is linear in the operators $a_j$, with coefficients $[\mathbf{g}_1(\tau)]_{ij}=[a_i(\tau),a^\dagger_j]$ that are operators on $\mathcal{H}_{\rm F}$. Moving both annihilation operators to the right, where they annihilate the vacuum, leaves the two pairings
\begin{equation}\label{EqApp:Wick_ordering}
    e^{-is'\Omega\tau}\langle s'|\big([\mathbf{g}_1]_{13}[\mathbf{g}_1]_{24}+[\mathbf{g}_1]_{14}[\mathbf{g}_1]_{23}\big)|s\rangle,
\end{equation}
in which the products correspond to operator products in the Floquet index. Each factor is a single-excitation propagator, $\langle v|[\mathbf{g}_1(\tau)]_{ij}|w\rangle=e^{iv\Omega\tau}\frac{i}{2\pi}\int\mathrm{d}\omega\,e^{-i\omega\tau}[\hat{\mathbf{G}}_{1,ij}(\omega)]_{v,w}$, where, for a photon label, $\hat{\mathbf{G}}_{1,ij}$ stands for the propagators $\mathcal{A}$ and $\widetilde{\mathcal{A}}$ of Eqs.~\eqref{EqApp:Qubit-Photon_Propagator} and~\eqref{EqApp:Photon-Qubit_Propagator}. Inserting $\mathbb{I}_{\rm F}=\sum_u|u\rangle_{\rm F}\langle u|$ between the two factors, the phase of the left one cancels $e^{-is'\Omega\tau}$ and that of the right one leaves $e^{iu\Omega\tau}$, so that the integral over $\tau$ gives
\begin{equation}\label{EqApp:Wick_general}
\begin{split}
    \mathcal W=\sum_u\Big(&[\hat{\mathbf{G}}_{1,13}(\omega)]_{s',u}*[\hat{\mathbf{G}}_{1,24}(\omega+u\Omega)]_{u,s}\\
    &+[\hat{\mathbf{G}}_{1,14}(\omega)]_{s',u}*[\hat{\mathbf{G}}_{1,23}(\omega+u\Omega)]_{u,s}\Big),
\end{split}
\end{equation}
with the convolution defined below Eq.~\eqref{EqApp:c_Wick}. Applying Eq.~\eqref{EqApp:Wick_general} to the matrix elements of Eq.~\eqref{EqApp:XYCG_def}, with the normalization $1/\sqrt2$ of the doubly occupied states, gives Eqs.~\eqref{EqApp:G2_Wick}--\eqref{EqApp:c_Wick}.

This factorization only requires $H_{\rm lin}^{\rm F}$ to be quadratic and to conserve the number of excitations. It therefore also holds for number-conserving modulations of the waveguide, such as modulated cavity frequencies or hoppings, although the photon propagator is then itself a matrix in the Floquet index. Terms that do not conserve the number of excitations, such as the counter-rotating terms of the light-matter coupling, make the vacuum nonstationary, as in the dynamical Casimir effect~\cite{wilson2011observation,nation2012colloquium,vyatkin2023resonant}. Wick's theorem then applies with respect to the corresponding Gaussian state~\cite{gaudin1960demonstration,weedbrook2012gaussian} and includes anomalous pairings, so that the scattering problem no longer closes within a sector of fixed excitation number.

\subsection{Markovian limit for a single emitter}\label{SubSecApp:TwoPhoton_Markov}
For a single bidirectional emitter at $x_1=0$ in the Markovian regime, $[\hat{\mathbf{G}}_1(\varepsilon)]_{m,v}=\delta_{m,v}/[\varepsilon-(\Delta_0+m\Omega)+i\Gamma/2]$ (Appendix~\ref{SecApp:Markov}), and every convolution of Eqs.~\eqref{EqApp:G2_Wick}--\eqref{EqApp:c_Wick} is a contour integral of two simple poles, one in each half plane. Equation~\eqref{EqApp:G2_Wick} then gives the diagonal $\hat{\mathbf{G}}^{(2)}$ of Sec.~\ref{Sec:TwoPhoton_N1}, with poles at $\varepsilon_i=2\Delta_0+l\Omega-i\Gamma$. The same integration turns each component $l$ of the coupling vectors of Eqs.~\eqref{EqApp:Fin_def} and~\eqref{EqApp:Fout_def} into that pole times a sum over the sideband $m$ through which one photon is absorbed. Since $\alpha_m\alpha_{l-m}$ is symmetric under $m\rightarrow l-m$, the two orders of absorption combine into
\begin{equation}\label{Eq:TwoPhoton_Ladders_factor}
\begin{split}
    &\sum_m\alpha_m\alpha_{l-m}\big[L_m(\omega_1)+L_m(\omega_2)\big]\\
    &=\big[\Gamma-i(\varepsilon_i-2\Delta_0-l\Omega)\big]\\
    &\quad\times\sum_m\alpha_m\alpha_{l-m}L_m(\omega_1)L_{l-m}(\omega_2),
\end{split}
\end{equation}
with the Lorentzians $L_m$ of Sec.~\ref{Sec:TwoPhoton_N1} and $\varepsilon_i=\omega_1+\omega_2$, and analogously for the emission. The factor in square brackets is proportional to $[\hat{\mathbf G}^{(2)}]^{-1}_{l,l}$. It appears once in each coupling vector, and one of the two cancels against the pole of $\hat{\mathbf{G}}^{(2)}$, which leaves the single factor of Eq.~\eqref{Eq:B_main}. The kernel is therefore resonant only when each photon is resonant with a sideband, and, as for a static two-level emitter, it has no resonance of its own at the two-excitation energies. Finally, the densities of states combine with the couplings into $\sqrt{\Gamma_{\nu_1}\Gamma_{\nu_2}\Gamma_{\nu_1'}\Gamma_{\nu_2'}}=\Gamma^2/4$ for all input and output directions, which gives the prefactor of Eq.~\eqref{Eq:B_main}. With all four frequencies at $\Delta_0$, the kernel reduces to Eq.~\eqref{Eq:B0_main}, and for $\Omega\gg\Gamma$ only $l=m=s=0$ contributes, so that $B^{(0)}(\Delta_0)\simeq-4J_0^4(\xi)/(\pi\Gamma)$, the scaling used in Sec.~\ref{Sec:TwoPhoton_N1}.

\section{Effective models for edge and closed sidebands}\label{SecApp:Closed_sidebands}
In this appendix, we derive the lowest-order expressions of the main text for sidebands that lie at or outside the band edges. We first obtain the Lamb shift and the bound-state exchange of a closed sideband. Then, we use them to derive the Fano model of Sec.~\ref{Sec:SinglePhoton_N1}, Eqs.~\eqref{Eq:Fano_transparency} and~\eqref{Eq:Fano_linewidth}, the dependence of the bound-state coupling on the relative modulation phase, Eqs.~\eqref{Eq:Vbs_phase} and~\eqref{Eq:H12_molecule}, and the dependence on that phase of the converted photon pairs, Eq.~\eqref{Eq:Phi_two_components}.

\subsection{Lamb shift and bound-state exchange}\label{SecApp:BS_exchange}
For a closed sideband, the kernel of Eq.~\eqref{Eq:Kernel_N2} has no dissipative part and reduces to $\Lambda_{jl}(\omega)$ of Eq.~\eqref{EqApp:Lamb_shift}, evaluated at the sideband frequency $\omega=\varepsilon-u\Omega$ with $|\omega|>2J$. For local emitters $d=|x_l-x_j|$ sites apart in the CCA, Eq.~\eqref{EqApp:Self_Energy_momentum} gives
\begin{equation}\label{EqApp:Vsym_k}
	\Lambda_{jl}(\omega)=\frac{|g|^2}{2\pi}\int_{-\pi}^{\pi}\mathrm{d}k\,\frac{e^{ikd}}{\omega+2J\cos{(k)}}.
\end{equation}
With $z=e^{ik}$, the integral runs over the unit circle and has a single pole inside it, at $z=-{\rm sgn}(\omega)\,e^{-1/\lambda(\omega)}$, with the localization length
\begin{equation}\label{EqApp:lambda}
	\lambda(\omega)=\frac{1}{\mathrm{arccosh}{(|\omega|/2J)}},
\end{equation}
which decreases as $\omega$ moves away from the band. With $|g|^2=J\Gamma_0$, its residue gives
\begin{equation}\label{EqApp:H_exchange_bs}
	\Lambda_{jl}(\omega)=\frac{J\Gamma_0\,{\rm sgn}(\omega)}{\sqrt{\omega^2-4J^2}}\,[-{\rm sgn}(\omega)]^{d}\,e^{-d/\lambda(\omega)}.
\end{equation}
For $d=0$, this is the Lamb shift of an emitter outside the band, positive above it and negative below it, which diverges at the band edges. For $d\neq0$, it is the bound-state exchange, i.e., the coupling between two emitters through the photon localized around them, which decays over $\lambda$ and, unlike the Lamb shift, cannot be absorbed into the emitter frequency. In the Floquet self-energy of Eq.~\eqref{Eq:Floquet_self_energy_N2}, each closed sideband $u$ contributes these terms with the weight of its coefficients $\alpha_{j,m}$. For an emitter at the band center, $\Delta_0=0$, and a modulation with $|\alpha_m|=|\alpha_{-m}|$, the closed sidebands come in pairs at $\pm m\Omega$ with equal weights. Since Eq.~\eqref{EqApp:H_exchange_bs} changes sign with $\omega$ for even $d$ and not for odd $d$, their Lamb shifts cancel, and their bound-state exchange cancels for even separations and adds up for odd ones.

\subsection{Fano resonance of a single emitter}\label{SecApp:Fano}
We consider a single emitter at the band center, $\Delta_0=0$, with $\Omega$ close to $2J$. The sectors $|m|\geq2$ then carry small weight and lie far from the band edges, so that we keep the three sectors $m,v\in\{0,\pm1\}$ of Eq.~\eqref{EqApp:G_solution},
\begin{equation}\label{App_Eq:Fano_three_sector}
	\big[\hat{\mathbf G}_1^{-1}(\omega)\big]_{m,v}=(\omega-m\Omega)\delta_{m,v}-\Sigma^{v,m}(\omega),
\end{equation}
with $\Sigma^{m,v}(\omega)$ of Eq.~\eqref{Eq:Self_energy_N1}, which gives the dotted lines of Fig.~\ref{Fig4:SinglePhoton_Structured}(c). The elastic reflection is governed by $[\hat{\mathbf{G}}_1]_{0,0}=[\omega-\Sigma_{\rm Fano}(\omega)]^{-1}$. Eliminating the sectors $m=\pm1$ and neglecting their mutual coupling, which is of higher order in $|\alpha_1|^2=J_1^2(\xi)$, we obtain
\begin{equation}\label{eq:Heff_Fano}
    \Sigma_{\rm Fano}(\omega)=\Sigma^{0,0}(\omega)+\sum_{m=\pm1}\frac{\Sigma^{m,0}(\omega)\Sigma^{0,m}(\omega)}{D_m(\omega)},
\end{equation}
with $D_m(\omega)=\omega-m\Omega-\Sigma^{m,m}(\omega)$, and, to the same order, $\Sigma^{0,0}(\omega)=|\alpha_0|^2\Sigma(\omega)+|\alpha_1|^2[\Sigma(\omega-\Omega)+\Sigma(\omega+\Omega)]$, $\Sigma^{\pm1,\pm1}(\omega)\simeq|\alpha_0|^2\Sigma(\omega\mp\Omega)$, and $\Sigma^{0,\pm1}(\omega)=\alpha^*_0\alpha_{\pm1}\Sigma(\omega)+\alpha^*_{\mp1}\alpha_0\Sigma(\omega\mp\Omega)$, with $\Sigma^{\pm1,0}$ obtained by exchanging the indices of the coefficients.

The transparency points are the bound states of the sectors $m=\pm1$, i.e., the zeros of $D_{\pm1}$, at which $\Sigma_{\rm Fano}$ diverges and $[\hat{\mathbf{G}}_1]_{0,0}$ vanishes. For $\Omega=2J+\delta$ with $|\delta|\ll J$, the frequency $\omega+\Omega$ lies just above the upper band edge for $\omega>-\delta$, where Eq.~\eqref{EqApp:H_exchange_bs} with $d=0$ gives the real and divergent self-energy $\Sigma(\omega+\Omega)\simeq S_+(\omega)$, with $S_\pm(\omega)=J\Gamma/\sqrt{4J(\delta\pm\omega)}$, and, likewise, $\Sigma(\omega-\Omega)\simeq-S_-(\omega)$ for $\omega<\delta$. Then, $D_{\mp1}\simeq\pm(2J-|\alpha_0|^2S_\pm)$ vanishes at $\omega=\pm(\omega_b-\delta)$, with
\begin{equation}\label{EqApp:omega_b}
    \omega_b=\frac{J_0^4(\xi)\Gamma^2}{16J},
\end{equation}
which is Eq.~\eqref{Eq:Fano_transparency}. Beyond this order, the reflection amplitude also contains the elements $[\hat{\mathbf G}_1]_{0,\pm1}$ and $[\hat{\mathbf G}_1]_{\pm1,\pm1}$, which grow near the bound states and shift its zeros.

For the linewidth of the narrow reflection peak, we take $\delta>0$ and $|\omega|<\delta$, so that both first sidebands are closed. Keeping the divergent terms of Eq.~\eqref{eq:Heff_Fano} and $\Sigma(\omega)\simeq-i\Gamma/2$, the Fano self-energy $\Sigma_{\rm Fano}(\omega)$ becomes
\begin{equation}\label{EqApp:Sigma_Fano_delta}
\begin{split}
	\Sigma_{\rm Fano}(\omega)\simeq&-i|\alpha_0|^2\frac{\Gamma}{2}+|\alpha_1|^2\\
    &\times\left[\frac{S_+}{1-|\alpha_0|^2S_+/2J}-\frac{S_-}{1-|\alpha_0|^2S_-/2J}\right].
\end{split}
\end{equation}
At the band center, $S_+=S_-$, so that the real part vanishes and the emitter reflects the photon completely, $r^{(0)}(0)\simeq-1$. Its slope does not vanish and sets the width of the peak: with $|\alpha_0|^2S_\pm(0)/2J=\sqrt{\omega_b/\delta}$, expanding to first order gives $\omega-\Sigma_{\rm Fano}(\omega)\simeq Z\omega+i|\alpha_0|^2\Gamma/2$, with
\begin{equation}\label{EqApp:Fano_Z}
	Z=1+J_1^2(\xi)\frac{\sqrt{J}\,\Gamma}{2\delta^{3/2}\big(1-\sqrt{\omega_b/\delta}\big)^2}.
\end{equation}
The elastic reflection near the band center is thus a Lorentzian of width $\Gamma_c=J_0^2(\xi)\Gamma/Z\leq J_0^2(\xi)\Gamma$, which gives Eq.~\eqref{Eq:Fano_linewidth} for $Z\gg1$ and vanishes as $\delta\rightarrow\omega_b$, where the two transparency points merge. The expansion requires $\Gamma_c\ll |\delta-\omega_b|$. These expressions agree with the exact results for weak modulation and large $J/\Gamma$. 

\subsection{Relative modulation phase}\label{SecApp:RelativePhase}
For single-tone modulations with phases $\phi_j$, the coefficients are $\alpha_{j,m}=\alpha^{(0)}_{j,m}e^{im\phi_j}$, with $\alpha^{(0)}_{j,m}=(-i)^mJ_m(\xi_j)$, and Eq.~\eqref{Eq:Floquet_self_energy_N2} becomes
\begin{equation}\label{EqApp:Sigma_phase}
	\begin{split}
		\Sigma^{m,v}_{j,l}(\varepsilon)=&\,e^{-im\phi_j}e^{iv\phi_l}\sum_u\alpha^{(0)*}_{j,m-u}\alpha^{(0)}_{l,v-u}\\
		&\times e^{iu(\phi_j-\phi_l)}\mathcal K^{(u)}_{jl}(\varepsilon).
	\end{split}
\end{equation}
The phases thus enter in two inequivalent ways. The prefactor is removed by redefining the Floquet basis of each emitter, $|e_j;m\rangle\rightarrow e^{im\phi_j}|e_j;m\rangle$, which shifts the time origin of its modulation and leaves only a factor $e^{in\phi_j}$ on the emission by emitter $j$ into the output sector $n$. The factor $e^{iu(\phi_j-\phi_l)}$ of the kernels between different emitters, in contrast, cannot be removed, since it compares their time origins.

For the elastic scattering of a photon at the band center with $\Omega>2J$, the emission carries no phase, and every sideband $u\neq0$ is closed. The relative phase $\Delta\phi=\phi_2-\phi_1$ then enters only through the bound-state exchange of Eq.~\eqref{EqApp:H_exchange_bs}. To lowest order, we keep the sidebands $u=\pm1$, at $\mp\Omega$, in the coupling between the elastic sectors of two emitters, $\langle e_1;0|\hat{\mathbf H}_{\rm eff}|e_2;0\rangle=\Sigma^{0,0}_{2,1}$. Both have the weight $J_1^2(\xi)$ and the localization length $\lambda=\lambda(\pm\Omega)$, and they carry the phases $e^{\pm i\Delta\phi}$ and the sign factors $-1$ and $(-1)^d$ of Eq.~\eqref{EqApp:H_exchange_bs}, respectively, so that
\begin{equation}\label{EqApp:Vbs_phase_derivation}
	V_{\rm bs}=\frac{J_1^2(\xi)J\Gamma}{\sqrt{\Omega^2-4J^2}}\,e^{-d/\lambda}\left[(-1)^de^{-i\Delta\phi}-e^{i\Delta\phi}\right],
\end{equation}
which is Eq.~\eqref{Eq:Vbs_phase}. The sidebands $u=\pm2$ add terms in $e^{\pm2i\Delta\phi}$ with the weight $J_2^2(\xi)$ and a shorter localization length.

For the molecule of Sec.~\ref{Sec:Molecule}, the emitters lie at $\Delta_0=-\Omega$, so that a photon at the band center, $\varepsilon\simeq0$, couples to their sectors $m=v=1$. After the redefinition of the Floquet basis, Eq.~\eqref{EqApp:Sigma_phase} gives
\begin{equation}\label{EqApp:H12_molecule_derivation}
	H_{12}=\Sigma^{1,1}_{2,1}=\sum_uJ_{1-u}^2(\xi)\,e^{iu\Delta\phi}\mathcal K^{(u)}_{21}(\varepsilon).
\end{equation}
The open sideband $u=0$, with weight $J_1^2(\xi)$ and $k\simeq\pi/2$, gives $-i(\Gamma_1/2)e^{ikd}\simeq\Gamma_1/2$ for $d=1$, as in Eq.~\eqref{Eq:sigma_N2_markov}. The closed sideband $u=1$, at $-\Omega$, with weight $J_0^2(\xi)$, gives the bound-state exchange $-V_0J_0^2(\xi)e^{i\Delta\phi}$, with $V_0=J\Gamma_0e^{-1/\lambda}/\sqrt{\Omega^2-4J^2}$. These two terms are Eq.~\eqref{Eq:H12_molecule}. The other closed sidebands, $u=-1$ at $+\Omega$ with weight $J_2^2(\xi)$ and $u=2$ at $-2\Omega$ with weight $J_1^2(\xi)$, change $H_{12}$ by a few percent for the parameters of Fig.~\ref{Fig:Chiral_molecule}.

\subsection{Relative modulation phase for photon pairs}\label{SecApp:RelativePhase_pairs}
After the redefinition of the Floquet basis, $\Delta\phi$ enters every amplitude only through the factors $e^{\pm iu\Delta\phi}$ of the kernels between the emitters and the factor $e^{in\Delta\phi}$ of the emission by the second emitter. Each term of an expansion in these kernels therefore carries a factor $e^{iq\Delta\phi}$, where $q$ is the number of quanta given to the modulation of the second emitter and $n-q$ is the number given to the first. Since the two-photon scattering matrix of Appendix~\ref{SecApp:TwoPhoton_Scattering} is built from the same Green's function and coupling vectors, the output $\Phi^{\nu_1'\nu_2'}_{n}$ of Eq.~\eqref{Eq:TwoPhoton_output_wavepacket} is a Fourier series in $\Delta\phi$ with harmonics $q$.

In the conversion window, $2J<\Omega<4J$, a single photon cannot change its frequency, so that the total frequency of the pair changes only when both photons scatter off the same emitter. The probability of such a conversion is of the order of $P^{(2)}_{|n|=1}$ of Fig.~\ref{Fig:TwoPhoton_Omega}(c), which is small throughout the window. To lowest order, a pair that leaves with $n=\pm1$ has thus been converted once, either by the first emitter, $q=0$, or by the second, $q=n$, whereas any other harmonic requires at least two conversions. Keeping these two harmonics gives Eq.~\eqref{Eq:Phi_two_components}, in which $\Phi^{\nu_1'\nu_2'}_{n,1}$ and $\Phi^{\nu_1'\nu_2'}_{n,2}$ are the outputs of a pair converted by one emitter and scattered elastically by the other. Integrating $|\Phi^{\nu_1'\nu_2'}_{n}|^2$ over the output frequencies gives Eq.~\eqref{Eq:P2_phase}. Since $|I_{12}|\leq\sqrt{\mathcal P_1\mathcal P_2}$, the interference is complete only when the two components have the same joint spectrum up to a constant factor.

The bound-state coupling does not convert the pair, but it transfers quanta between the emitters and thus changes $q$, with the phases of Eq.~\eqref{EqApp:Vbs_phase_derivation}. For $\Omega$ close to $2J$, where the bound states extend over several sites, it adds further harmonics to the single one of Eq.~\eqref{Eq:P2_phase}. Elastic pairs, $n=0$, are not converted to lowest order, and depend on $\Delta\phi$ mainly through the bound-state coupling, as single photons do.

\section{Sideband-resolved model}\label{SecApp:Sideband}
In this appendix, we derive the model used in Sec.~\ref{Sec:Implementations}, in which each open sideband of a modulated emitter acts as an independent waveguide. We first obtain the input-output relations of the sidebands in the sideband-resolved regime, $\Omega\gg\Gamma_m$, and the resulting single- and two-photon scattering matrices of one emitter. Then, we apply them to the frequency rails of Sec.~\ref{Sec:Rails}, and finally benchmark the model against the exact Floquet scattering.

\subsection{Input-output relations of the sidebands}\label{SecApp:Sideband_IO}
In the frequency-direction basis of Appendix~\ref{SecApp:SinglePhoton_Scattering}, with $[a_\nu(\omega),a^\dagger_{\nu'}(\omega')]=\delta_{\nu\nu'}\delta(\omega-\omega')$, the interaction of Eq.~\eqref{Eq:InteractionHamiltonian_RWA} reads
\begin{equation}\label{EqApp:H_Hamiltonian}
\begin{split}
    H_{\rm int}(t)=\sum_{\nu,m,j}\int_{\mathcal{B}}\mathrm{d}\omega\,&\alpha_{j,m}\sqrt{\frac{\Gamma_\nu(\omega)}{2\pi}}\,e^{i\theta_\nu(\omega)}e^{ik_\nu(\omega)x_j}\\
    &\times a_\nu(\omega)\sigma^+_je^{im\Omega t}+\text{h.c.},
\end{split}
\end{equation}
with the rates $\Gamma_\nu(\omega)$ of Eq.~\eqref{eq:Gamma_def} and $\theta_\nu(\omega)=\arg[g_\nu(\omega)]$. Integrating the Heisenberg equation of $a_\nu(\omega)$ and inserting the result into that of the emitters separates the field into a free part and a part radiated by the emitters~\cite{gardiner2004quantum}, in which the absorption through sideband $m$ and the emission through sideband $m'$ carry the phase $e^{i(m-m')\Omega t}$. For each sideband and direction, we define the field
\begin{equation}\label{EqApp:H_sideband_field}
    b^\nu_m(x,t)=\frac{1}{\sqrt{2\pi}}\int_{\mathcal{B}}\mathrm{d}\omega\,a_\nu(\omega,t)e^{ik_\nu(\omega)x}e^{im\Omega t},
\end{equation}
where the factor $e^{im\Omega t}$ brings every sideband to the frame of the emitter frequency. In the sideband-resolved regime, the phases $e^{i(m-m')\Omega t}$ with $m\neq m'$ average out over the emitter timescale $\Gamma_m^{-1}$, and the free fields satisfy
\begin{equation}\label{EqApp:H_commutator}
    [b^\nu_{m}(x,t),b^{\nu'\dagger}_{m'}(x,t')]\simeq\delta_{\nu\nu'}\delta_{m,m'}\delta(t-t'),
\end{equation}
provided that none of the relevant sidebands lies at a band edge. The field thus splits into independent channels, one per open sideband and direction. This approximation neglects the off-diagonal elements $\Sigma^{m,v}$, $m\neq v$, of Eq.~\eqref{Eq:Self_energy_N1}, which connect sectors detuned by $\Omega$ and whose effect is therefore of order $\Gamma_m/\Omega$. It is independent of the Markov approximation: in a Markovian waveguide the Floquet self-energy is exactly diagonal for any $\Omega/\Gamma$, whereas here each channel keeps the spectral density at its own frequency.

Evaluating the radiated part at the frequency of each sideband, $\omega_m=\widetilde\Delta_0+m\Omega$, gives a decay rate and a frequency shift per sideband. An emitter with coupling $g(k)$ emits into sideband $m$ to the right and to the left with the rates $\Gamma^{R/L}_m=|\alpha_m|^2\Gamma_{R/L}(\omega_m)$, with total rate $\Gamma_m=\Gamma^R_m+\Gamma^L_m$, which vanishes for the closed sidebands. The closed sidebands instead shift the emitter frequency by the Lamb shift of Eq.~\eqref{EqApp:Lamb_shift} at $\omega_m$, weighted by $|\alpha_m|^2$. For the CCA, Eq.~\eqref{EqApp:H_exchange_bs} with $d=0$ gives the dressed frequency
\begin{equation}\label{EqApp:H_shift_CCA}
    \widetilde\Delta_0=\Delta_0+\sum_{m:\,|\omega_m|>2J}|\alpha_m|^2\,\frac{\mathrm{sgn}(\omega_m)\,J\,\Gamma_0}{\sqrt{\omega_m^2-4J^2}},
\end{equation}
which must be solved self-consistently, since $\omega_m$ depends on $\widetilde\Delta_0$. Since $\widetilde\Delta_0$ depends on the modulation depths, the placement of the rails of Sec.~\ref{Sec:Rails} is imposed on the dressed frequency by tuning $\Delta_0$ or the modulation frequencies, and all the rates and momenta below are evaluated at the dressed frequencies. Between different emitters, the closed sidebands add the bound-state exchange of Eq.~\eqref{EqApp:H_exchange_bs} as a coherent coupling, which we include for the molecules of Sec.~\ref{Sec:CZ_counter}.

To relate the fields at different points, we linearize the dispersion around each sideband, $k(\omega)\simeq k_m+(\omega-\omega_m)/v^{(m)}_g$, with $k_m=k(\omega_m)$ and the group velocity $v^{(m)}_g$ at $\omega_m$, so that each sideband propagates with its own velocity. The fields that reach and leave an emitter in direction $\nu$ then satisfy
\begin{equation}\label{EqApp:H_input_output}
    b^\nu_{{\rm out},m}(t)=b^\nu_{{\rm in},m}(t)-i(\kappa^\nu_m)^*\sigma^-(t),
\end{equation}
with the couplings
\begin{equation}\label{EqApp:H_kappa}
    \kappa^{R/L}_m=\alpha_m\,g(\pm k_m)\sqrt{\rho(\omega_m)},
\end{equation}
such that $|\kappa^\nu_m|^2=\Gamma^\nu_m$, as in the input-output relations of Ref.~\cite{yang2026many}. For emitters with different modulations, such as the beam splitters and the array of Sec.~\ref{Sec:coCZ} or the two emitters of a molecule, emitter $j$ couples to channel $m$ with its own coefficient $\alpha_{j,m}$. The linearization requires the group-velocity dispersion to be negligible over the linewidth and the propagation distance,
\begin{equation}\label{EqApp:H_validity}
    \Gamma_m^2\left|\frac{\partial^2 k}{\partial\omega^2}\right|_{\omega_m}|x_j-x_{l}|\ll1,
\end{equation}
which fails for sidebands at the band edges. The Fano physics of Sec.~\ref{Sec:SinglePhoton_N1} therefore lies outside this model, and the rails of Sec.~\ref{Sec:Rails} must not lie at the band edges. For the two-leg giant emitters of Sec.~\ref{Sec:Chirality_Tone}, Eq.~\eqref{EqApp:H_kappa} gives the rates of Eq.~\eqref{Eq:GiantRates}. For $\phi_g=\pm\pi/2$, their total rate $\Gamma_m$ and their Lamb shifts equal those of a local emitter with the same $\Gamma_0$, since the cross terms between the legs are proportional to $\cos{(\phi_g)}$.

\subsection{Single- and two-photon scattering}\label{SecApp:Sideband_SingleEmitter}
We now consider one emitter coupled to $N_{\rm ch}$ channels, labeled by $a$, each an open sideband $m_a$ and a direction $\nu_a$, with $\kappa_a\equiv\kappa^{\nu_a}_{m_a}$. We measure all frequencies in the frame of the emitter, so that a photon of frequency $\bar\omega$ in channel $a$ has the physical frequency $\bar\omega+m_a\Omega$. A pair that enters in the sidebands $(m_a,m_b)$ and leaves in $(m_{a'},m_{b'})$ has thus given $n=m_a+m_b-m_{a'}-m_{b'}$ quanta to the modulation. The equations of motion read
\begin{equation}\label{EqApp:H_Langevin_sigma}
\begin{split}
    \dot\sigma^-&=-\Big(i\widetilde\Delta_0+\frac{\Gamma_{\rm eff}}{2}\Big)\sigma^-+i\sum_a\kappa_a\sigma_z\,b_{{\rm in},a},\\
    b_{{\rm out},a}&=b_{{\rm in},a}-i\kappa^*_a\sigma^-,
\end{split}
\end{equation}
with $\Gamma_{\rm eff}=\sum_a|\kappa_a|^2$. The emitter couples only to one combination of the channels, $\sum_av^*_ab_{{\rm in},a}$ with $v_a=\kappa^*_a/\sqrt{\Gamma_{\rm eff}}$, and thus obeys the equations of a two-level emitter chirally coupled to a single waveguide with decay rate $\Gamma_{\rm eff}$, whose single- and two-photon scattering matrices are known exactly~\cite{fan2010input}. For a single photon, $b_{{\rm out},a}=\sum_b\mathcal{S}_{ab}b_{{\rm in},b}$ with
\begin{equation}\label{EqApp:H_Smatrix}
    \mathcal{S}_{ab}(\bar\omega)=\delta_{ab}-\frac{\kappa^*_a\kappa_b}{\Gamma_{\rm eff}/2-i(\bar\omega-\widetilde\Delta_0)},
\end{equation}
which is unitary and converts a photon from sideband $m_b$ into sideband $m_a$ with the phase $\arg{(\alpha_{m_b})}-\arg{(\alpha_{m_a})}$. For a single open sideband, the two directions form the channels: a local emitter reflects a resonant photon completely, whereas on a chiral sideband $\mathcal S$ is diagonal, so that a photon traveling in the direction of emission is transmitted with the amplitude $t_{\rm br}(\bar\omega)=-[\Gamma_{\rm eff}/2+i(\bar\omega-\widetilde\Delta_0)]/[\Gamma_{\rm eff}/2-i(\bar\omega-\widetilde\Delta_0)]$, equal to $-1$ at resonance, and a photon traveling against it passes unaffected.

For two photons with input frequencies $\bar\omega_{1,2}$ in channels $a,b$ and output frequencies $\bar\omega'_{1,2}$ in channels $a',b'$, the scattering matrix reads~\cite{fan2010input}
\begin{equation}\label{EqApp:H_S2}
\begin{split}
    &\langle\bar\omega'_1a',\bar\omega'_2b'|\mathcal{S}|\bar\omega_1a,\bar\omega_2b\rangle\\
    &=\mathcal{S}_{a'a}(\bar\omega_1)\mathcal S_{b'b}(\bar\omega_2)\delta(\bar\omega'_1-\bar\omega_1)\delta(\bar\omega'_2-\bar\omega_2)\\
    &+\mathcal S_{a'b}(\bar\omega_2)\mathcal S_{b'a}(\bar\omega_1)\delta(\bar\omega'_1-\bar\omega_2)\delta(\bar\omega'_2-\bar\omega_1)\\
    &+v_{a'}v_{b'}v^*_av^*_b\,\frac{i\sqrt{\Gamma_{\rm eff}}}{\pi}\,s(\bar\omega'_1)s(\bar\omega'_2)\\
    &\quad\times\big[s(\bar\omega_1)+s(\bar\omega_2)\big]\delta(\bar\omega'_1+\bar\omega'_2-\bar\omega_1-\bar\omega_2),
\end{split}
\end{equation}
with $s(\bar\omega)=\sqrt{\Gamma_{\rm eff}}/(\bar\omega-\widetilde\Delta_0+i\Gamma_{\rm eff}/2)$. The last term, which conserves only the total frequency of the pair, is the only source of interaction between the photons, and it contains all the outputs $n=0,\pm1$ that enter the fidelities of Sec.~\ref{Sec:CZ_Gates}.

\subsection{Frequency rails}\label{SecApp:FrequencyRails}
For the modulation of Eq.~\eqref{Eq:twotone}, the product of the Jacobi-Anger expansions of the two tones gives
\begin{equation}\label{EqApp:alpha_twotone}
\begin{split}
 \alpha_m=\sum_{\mu_1p_1+\mu_2p_2=m}&(-i)^{p_1+p_2}J_{p_1}(\xi_1)J_{p_2}(\xi_2)\\
 &\times e^{i(p_1\phi_1+p_2\phi_2)},
\end{split}
\end{equation}
whose lowest-order terms for $m_1=\mu_1$ and $m_2=\mu_2$ are Eq.~\eqref{Eq:RailCoeffs}. Placing these two sidebands at $\mp\omega_s$ requires $\omega_s=(\mu_2-\mu_1)\Omega/2$ and $\widetilde\Delta_0=-(\mu_1+\mu_2)\Omega/2$. The two-rail description holds when every other open sideband has negligible weight and $\Omega\gg\Gamma_{\rm eff}$. If the emitter is chiral on both rails, $N_{\rm ch}=2$, and Eq.~\eqref{EqApp:H_Smatrix} gives
\begin{subequations}\label{Eq:S2x2}
\begin{align}
 \mathcal S_{11}(\bar\omega)=-\mathcal S_{22}^*(\bar\omega)\frac{D^*(\bar\omega)}{D(\bar\omega)}&=\frac{\Gamma_b-\Gamma_a-2i(\bar\omega-\widetilde\Delta_0)}{D(\bar\omega)},\\
 \mathcal S_{12}(\bar\omega)=\mathcal S_{21}(\bar\omega)e^{2i\varphi}&=\frac{-2\sqrt{\Gamma_a\Gamma_b}\,e^{i\varphi}}{D(\bar\omega)},
\end{align}
\end{subequations}
with $D(\bar\omega)=\Gamma_{\rm eff}-2i(\bar\omega-\widetilde\Delta_0)$, $\Gamma_{\rm eff}=\Gamma_a+\Gamma_b$, and $\varphi=\arg{(\alpha_{m_2})}-\arg{(\alpha_{m_1})}$, which reduces to Eq.~\eqref{Eq:2x2Rotation} at resonance. The conversion probability $|\mathcal S_{21}|^2$ is thus a Lorentzian of width $\Gamma_{\rm eff}$. To lowest order, $\varphi\simeq\phi_2-\phi_1$, and each tone sets the weight and the phase of one rail. Beyond this order, every pair $(p_1,p_2)$ with the same $m$ contributes to $\alpha_m$ in Eq.~\eqref{EqApp:alpha_twotone}, so that, for $(\mu_1,\mu_2)=(1,2)$, the weights $|\alpha_{m_{1,2}}|$ also depend on the phases through the combination $\phi_2-2\phi_1$. A common time shift of the modulation, which changes $\phi_1$ and $\phi_2$ at fixed $\phi_2-2\phi_1$, then tunes the conversion phase $\varphi$ without changing the mixing angle.

\subsection{Benchmark against the exact Floquet scattering}\label{SecApp:SR_Benchmark}
\begin{figure}[t]
    \centering
    \includegraphics[width=\linewidth]{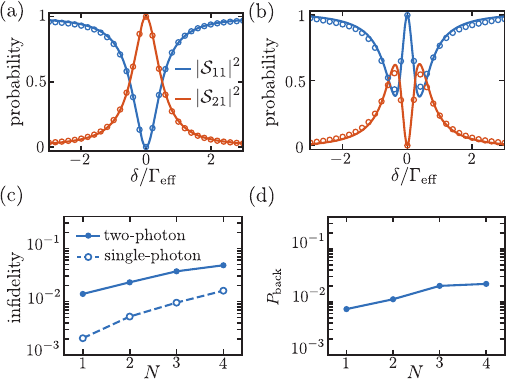}
    \caption{Benchmark of the sideband-resolved model of the giant-emitter rails against the exact Floquet scattering. (a),(b) Probabilities that a photon incident on rail $a$ stays on rail $a$ (blue) or is converted to rail $b$ (orange) as a function of its detuning $\delta$ from the dressed resonance, in the sideband-resolved model (lines) and the exact calculation (circles), for (a) one and (b) four giant emitters. (c) Infidelity of the output state, $1-|\langle\psi_{\rm SR}|\psi_{\rm exact}\rangle|^2$, as a function of the number of emitters $N$, for one photon on each rail (filled) and for a single photon (open), with Gaussian pulses of width $\sigma_\omega=0.5\Gamma_{\rm eff}$. (d) Probability that the pair leaves backward in the exact calculation. In all panels, $d_g=3$, $\phi_g=-\pi/2$, $d=5$, $\omega_s=\sqrt3J$, $J=10\Gamma_0$, $\phi_1=\phi_2=0$, and the working point of Fig.~\ref{Fig_sideband_multiplex}.}
    \label{Fig:14}
\end{figure}
We compare the model with the exact Floquet scattering of Secs.~\ref{Sec:SinglePhoton} and~\ref{Sec:TwoPhoton} for an array of the giant emitters of Sec.~\ref{Sec:Rails}, the building block of the co-propagating gate of Sec.~\ref{Sec:coCZ}, with the parameters of Fig.~\ref{Fig:CZ_fidelity}. In the exact calculation, each leg couples locally to the CCA, and the emitters have the bare frequency $\Delta_0$, which the closed sidebands dress through the Floquet self-energy. In the model, we compose the single-emitter matrices of Eqs.~\eqref{EqApp:H_Smatrix} and~\eqref{EqApp:H_S2} emitter by emitter, as for cascaded chiral systems~\cite{gardiner1993driving,carmichael1993quantum,mahmoodian2018strongly}.

In Figs.~\ref{Fig:14}(a) and~\ref{Fig:14}(b), we plot the probabilities that a photon incident on rail $a$ stays on it (blue) or is converted to rail $b$ (orange) as a function of its detuning from the dressed resonance, for one and four emitters, in the model (lines) and in the exact calculation (circles). Both agree closely, and the exact conversion of one emitter is complete at the dressed resonance of Eq.~\eqref{EqApp:H_shift_CCA}, which confirms that the dressed frequency sets the working points of Sec.~\ref{Sec:Rails}. To quantify the difference, we use the infidelity $1-|\langle\psi_{\rm SR}|\psi_{\rm exact}\rangle|^2$ between the outputs of the model and of the exact calculation for Gaussian pulses of width $\sigma_\omega=0.5\Gamma_{\rm eff}$, with the overlap of the forward-propagating output amplitudes of Eqs.~\eqref{EqApp:Pulse_sideband_output} and~\eqref{Eq:TwoPhoton_output_wavepacket},
\begin{equation}\label{EqApp:SR_overlap}
\begin{split}
    \langle\psi_{\rm SR}|\psi_{\rm exact}\rangle=\sum_{n}\iint&\mathrm d\omega_1'\,\mathrm d\omega_2'\,\big[\Phi^{RR}_{n,{\rm SR}}(\omega_1',\omega_2')\big]^*\\
    &\times\Phi^{RR}_{n,{\rm exact}}(\omega_1',\omega_2'),
\end{split}
\end{equation}
for two photons, and analogously for one. Since the exact output is not renormalized, its backward emission, absent in the model, also counts as infidelity. In Fig.~\ref{Fig:14}(c), we plot both infidelities as a function of the number of emitters, up to $N=4$. The two-photon infidelity (filled circles) grows from $1.4\%$ for one emitter to $4.9\%$ for four, and the single-photon one (open circles) is about an order of magnitude smaller. In Fig.~\ref{Fig:14}(d), we plot the probability that the pair leaves backward in the exact calculation, which follows the same trend. The difference between the two descriptions thus stems mainly from the fact that the giant emitters are perfectly chiral only at the rail frequencies $\pm\omega_s$, so that across the pulse spectrum they emit a small fraction backward, which decreases for larger $J/\Gamma_0$ and for narrower pulses, such as those of Sec.~\ref{Sec:CZ_Gates}, where $\sigma_\omega=0.05\Gamma_{\rm eff}$.

\section{Input pulses and time-domain cross-check}\label{SecApp:Numerics}
In this appendix, we first define the input pulses and the output spectra used throughout the main text. Then, we cross-check the Floquet formalism of Secs.~\ref{Sec:SinglePhoton} and~\ref{Sec:TwoPhoton} against the numerical solution of the time-dependent Schrödinger equation.

\subsection{Input pulses and output spectra}\label{SecApp:Pulses}
We use the normalized Gaussian spectral envelope centered at $\omega_{\rm in}$,
\begin{equation}\label{EqApp:Gaussian_pulse}
	\widetilde u(\omega)=\frac{e^{-(\omega-\omega_{\rm in})^2/(2\sigma_\omega^2)}e^{i\omega t_0}}{\pi^{1/4}\sqrt{\sigma_\omega}},
\end{equation}
with $\int\mathrm d\omega\,|\widetilde u(\omega)|^2=1$, which in time is a Gaussian of width $1/\sigma_\omega$ centered at $t_0$, $u(t)=\frac{1}{\sqrt{2\pi}}\int\mathrm d\omega\,\widetilde{u}(\omega)e^{-i\omega t}$. For two photons with envelopes $\widetilde u_1$ and $\widetilde u_2$, the normalized and symmetrized input is
\begin{equation}\label{EqApp:Symmetric_input}
	\Phi_{\rm in}(\omega_1,\omega_2)=\frac{\widetilde u_1(\omega_1)\widetilde u_2(\omega_2)+\widetilde u_2(\omega_1)\widetilde u_1(\omega_2)}{\sqrt{2[1+|\langle \widetilde u_1|\widetilde u_2\rangle|^2]}},
\end{equation}
where $\langle \widetilde u_1|\widetilde u_2\rangle=\int\mathrm d\omega\,\widetilde u_1^*(\omega)\widetilde u_2(\omega)$, and we write $\Phi_{\rm in}^{\nu_1\nu_2}$ for photons incident in the directions $\nu_1$ and $\nu_2$. For a single photon incident in direction $\nu$, the component of the pulse at frequency $\omega$ leaves in direction $\nu'$ at frequency $\omega-n\Omega$ with amplitude $\mathcal{S}^{(n)}_{\nu'\nu}(\omega)\widetilde u(\omega)$, so that the output is the coherent sum
\begin{equation}\label{EqApp:Pulse_sideband_output}
	\Phi_{\rm out}^{\nu'}(\omega')=\sum_n \mathcal{S}^{(n)}_{\nu'\nu}(\omega'+n\Omega)\,\widetilde u(\omega'+n\Omega),
\end{equation}
and for two photons it is given by Eq.~\eqref{Eq:TwoPhoton_output_wavepacket}. For pulses much narrower than $\Omega$, the terms with different $n$ do not overlap in frequency, so that the probability of exchanging $n$ quanta with the modulation is the integral of the squared modulus of each term over the band, as in Eqs.~\eqref{Eq:P1_main} and~\eqref{Eq:P2_main}.

\subsection{Comparison with the time-dependent Schrödinger equation}\label{SecApp:TDSE}
\begin{figure}[t]
	\centering
	\includegraphics[width=\linewidth]{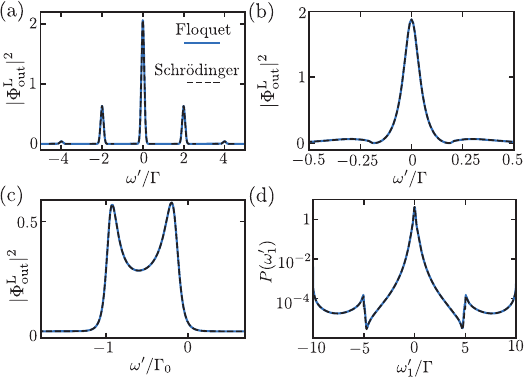}
	\caption{Comparison of the Floquet scattering (blue solid) against the time-dependent Schrödinger equation (black dashed) in a bidirectional CCA. (a) Reflected spectrum $|\Phi^L_{\rm out}(\omega')|^2$ of one emitter with open sidebands, for $\Omega=2\Gamma$ and $\sigma_\omega=0.1\Gamma$. (b) Reflected spectrum near the sideband-edge condition, $\Omega=2J+0.2\Gamma$, with the Fano mirror at the band center and its two transparency points, for $\sigma_\omega=0.3\Gamma$. (c) Reflected spectrum of the bound-state molecule of Sec.~\ref{Sec:Molecule} for $\Delta\phi=\pi$, with $J=10\Gamma_0$, $\Omega=2.2J$, $\Delta_0=-\Omega$, and $\sigma_\omega=0.4\Gamma_0$. (d) Frequency distribution of one photon of a pair scattered by one emitter, $P(\omega_1')=\sum_{\nu_1'\nu_2'}\int\mathrm d\omega_2'\,|\Phi_{\rm out}^{\nu_1'\nu_2'}(\omega_1',\omega_2')|^2$, for $\Omega=3J$ and $\sigma_\omega=0.1\Gamma$. In (a), (b), and (d), $J=5\Gamma$ and $\Delta_0=0$. In (a)-(c), $N_k=8000$, and in (d), $N_k=2000$. In all panels, $\xi=1$.}
	\label{Fig15}
\end{figure}
As an independent check, we solve the Schrödinger equation $i\partial_t|\psi(t)\rangle=[H_{\rm wg}+H_{\rm e}(t)+H_{\rm int}]|\psi(t)\rangle$ with the Hamiltonians of Eqs.~\eqref{Eq:Hwg_momentum}, \eqref{Eq:Qubits_TimeDependent_Hamiltonian}, and~\eqref{Eq:InteractionHamiltonian_Lab}, i.e., with the explicit time dependence of the modulation, without the modulation frame or the Floquet-Sambe representation, and with the full dispersion of the CCA. Since this Hamiltonian conserves the number of excitations, we solve it on a finite set of $N_k$ momenta within the sectors of one and two excitations. The former is spanned by the states with one excited emitter or one photon, and the latter by those with two excited emitters, one excited emitter and one photon, or two photons in the symmetrized states $a_{k_p}^\dagger a_{k_{p'}}^\dagger|G;0\rangle/\sqrt{1+\delta_{pp'}}$. We propagate the pulses of Eqs.~\eqref{EqApp:Gaussian_pulse} and~\eqref{EqApp:Symmetric_input} and obtain the output spectra from the photon amplitudes of the final state. This calculation thus tests the truncation of the Floquet space, the frequency grids, and the treatment of the band edges in the Floquet Green's functions. Its cost grows with $J/\Gamma$, since a wider band requires more modes at a fixed frequency resolution, so that we use it only in the non-Markovian regimes, where no analytical results are available.

In Fig.~\ref{Fig15}, we compare the output spectra of the Floquet scattering (blue solid lines) with those of the Schrödinger equation (black dashed lines) in four cases that cover the non-Markovian features of the main text. In Figs.~\ref{Fig15}(a)--\ref{Fig15}(c), we plot the reflected single-photon spectrum $|\Phi^L_{\rm out}(\omega')|^2$ for one emitter with open sidebands, for one emitter near the sideband-edge condition, $\Omega=2J+0.2\Gamma$, with the Fano mirror of Sec.~\ref{Sec:SinglePhoton_N1} and its two transparency points, and for the bound-state molecule of Sec.~\ref{Sec:Molecule}, whose reflection doublet comes from the bound-state exchange of the closed sidebands. In Fig.~\ref{Fig15}(d), we plot the frequency distribution $P(\omega_1')$ of one photon of a pair scattered by one emitter in the conversion window of Sec.~\ref{Sec:TwoPhoton_N1}, $\Omega=3J$, which includes the pairs converted by $\pm\Omega$ where a single photon cannot be converted. The two calculations agree in all four cases.

\bibliography{bibliography}

\end{document}